\documentclass[a4paper,11pt]{article}
\usepackage{jheppub}
\usepackage{mathtools}
\usepackage[T1]{fontenc} 
\usepackage{cases}
\usepackage{amssymb}
\usepackage{upgreek}
\usepackage{slashed}
\usepackage{subcaption}
\usepackage{multirow}
\usepackage{tabularx}
\usepackage{pifont}

\newcolumntype{Y}{>{\centering\arraybackslash}X} 

\definecolor{SCGPblue}{rgb}{0.2196, 0.3255, 0.6431}
\definecolor{LITPred}{rgb}{0.498039,0.0705882, 0.00392157}

\hypersetup{colorlinks=true, urlcolor=LITPred,linkcolor=SCGPblue,citecolor=LITPred}

\newcommand{\sgn}[1]{\text{sgn}\left(#1\right)}

\newcommand{\tr}[1]{\mathrm{tr}\big(#1\big)}
\newcommand{\vol}[1]{\mathrm{vol}\big(#1\big)}
\newcommand{\pFq}[5]{{}_{#1}F_{#2}\!\left(\genfrac..{0pt}{}{#3}{#4}\;\middle|\;#5\right)}
\newcommand{\bmpsi}{\boldsymbol{\psi}}
\newcommand{\twolines}[2]{{\renewcommand{\arraystretch}{1}\begin{tabular}{@{}c@{}}#1\\#2\end{tabular}}}
\newcommand{\cmark}{\ding{51}} 
\newcommand{\xmark}{\ding{55}} 

\AtBeginDocument{
  \addtocontents{toc}{\protect\hypersetup{linkcolor=LITPred}}}
\let\oldappendix\appendix
\renewcommand\appendix{
  \oldappendix
  \addtocontents{toc}{\protect\hypersetup{linkcolor=SCGPblue}}}

\newlength{\motivationskip}
\makeatletter
\renewcommand\paragraph{\@startsection{paragraph}{4}{\z@}%
  {\motivationskip}{-1em}{\normalfont\normalsize\bfseries}}
\makeatother

\newcommand\disclosure{\section*{AI statement}}

\subheader{\phantom{placeholder}}
\makeatletter
\gdef\@fpheader{}
\makeatother

\title{Chiral Twist Defects in Quantum Electrodynamics}

\author{Siwei Zhong}

\affiliation{Leinweber Institute for Theoretical Physics, University of Chicago,\\
Chicago, IL 60637, USA}

\emailAdd{swzhong@uchicago.edu}

\abstract{We study (1+1)d chiral defects embedded in (3+1)d massless QED, where they arise as boundaries of non-invertible chiral symmetry operators. Upon winding around these defects in space, the Dirac fermion picks up an axial Aharonov--Bohm phase. For almost every Aharonov--Bohm phase, we construct two chiral defects, stable and paired, whose gravitational anomalies satisfy $|k_{\mathrm{g}}|\leq 1$. Charge conjugation symmetry emerges at long distances on the stable defects. On each paired defect, we find a relevant perturbation that breaks charge conjugation. We argue that the resulting defect RG flow ends at the stable defect with the same gravitational anomaly. We also compute the axial current and vacuum energy density induced by these defects far from their locations.}

\begin{document} 
\maketitle
\flushbottom

\section{Introduction and summary}

Quantum electrodynamics (QED), namely a (3+1)d Dirac fermion coupled to the Maxwell field, is one of the best-tested theories in modern physics, with applications ranging from hydrogen spectroscopy \cite{Lamb:1947zz, Bethe:1947id} to lepton magnetic moments \cite{Schwinger:1948iu, Kusch:1948mvb}. Simple as it may seem, QED exhibits remarkable quantum properties, including the Adler--Bell--Jackiw (ABJ) anomaly \cite{Adler:1969gk, Bell:1969ts}. It has recently been shown that massless QED is endowed with non-invertible chiral symmetries \cite{Cordova:2022ieu, Choi:2022jqy}, opening a new window into the theory with a renowned history.

\begin{figure}[t!]
    \centering
  \includegraphics[width=\linewidth]{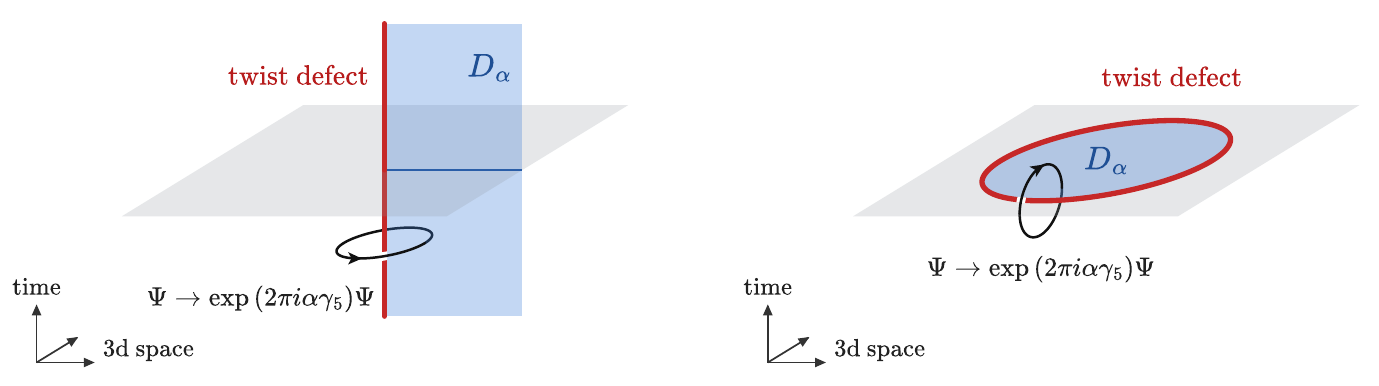}
    \caption{Twist defects as boundaries of symmetry operators. We study codimension-2 defects that arise as boundaries of the non-invertible chiral symmetry operator $D_{\alpha}$. Left: the twist defect extends in time and is a string-like object in 3d space. Right: the twist defect is placed at a fixed time. In both panels, we omit one spatial direction along which the twist defect extends.}
    \label{pic_intro}
\end{figure}

In this paper, we study twist defects\footnote{In the literature, twist defects are also known as monodromy defects, vortex defects \cite{Kapustin:2012iw, Cuomo:2026kuo}, or disorder operators \cite{Zhao:2020vdn, Wang:2021lmb}. In (1+1)d spacetime, they are commonly referred to as twist fields or twisted-sector operators.} in massless QED. When extended in time, they are heavy string-like objects in 3d space, off which photons and electrons scatter. Twist defects are ubiquitous in many-body physics; see \cite{Billo:2013jda, Gaiotto:2013nva, Soderberg:2017oaa, Bianchi:2021snj, Giombi:2021uae, Shao:2025qvf, Copetti:2026ncv, BoyleSmith:2026eac} for a necessarily incomplete list of references. In systems with a $U(1)$ global symmetry, twist defects represent infinitely thin magnetic solenoids, around which charged particles pick up an Aharonov--Bohm phase. More generally, twist defects are defined as codimension-2 loci around which charged operators undergo a global symmetry transformation. In massless QED, we focus on such surface defects associated with an axial monodromy of the Dirac fermion $\Psi$:
\begin{equation}
\label{eq_intro monodromy}
    \Psi \to \exp{(2\pi i \alpha \gamma_5)}\Psi~,
\end{equation}
where $\gamma_5$ is the (3+1)d chirality matrix; see also Figure \ref{pic_intro}. For rational $\alpha$, this transformation is implemented by a chiral symmetry operator~\cite{Choi:2022jqy,Cordova:2022ieu}, which is non-invertible unless $\alpha$ is a half-integer.

Our motivation for studying these defects is threefold:

\paragraph{Boundaries of symmetry operators.} Twist defects can be equivalently defined as boundaries of the codimension-1 symmetry operators. When placed at a fixed time, a symmetry operator ending on a twist defect acts on the Hilbert space as a partial symmetry transformation in the bounded region \cite{Wang:2021lmb, Chen:2022upe}, as illustrated in Figure \ref{pic_intro}. In systems with a $U(1)$ global symmetry, the expectation values of such partial transformations encode the probability distribution of the charge in the corresponding region, providing a non-local probe of quantum entanglement~\cite{Klich:2006iww, Song:2011gv, Islam:2015mom, Goldstein:2017bua, Lukin:2019tkq}. It is natural to ask whether similar probes can be defined in QED and what physical information they reveal.

\paragraph[What comes out of monopole--fermion scattering?]{What comes out of monopole--fermion scattering?\footnote{We borrow this title from \cite{Tong:2026apr}.}}In massless QED, sending the wavepacket of a chiral fermion toward a static magnetic monopole poses a long-standing puzzle \cite{Rubakov:1982fp, Callan:1982ac}. For example, consider a monopole with magnetic charge $n\geq 3$ and the ingoing wavepacket of a left-handed Weyl fermion with axial charge $-1$. The $\mathbb{Z}_n$ axial symmetry preserved by the monopole requires the outgoing wavepacket to carry axial charge $-1\bmod n$, contradicting the naive answer of a right-handed Weyl fermion with axial charge $+1$. In \cite{vanBeest:2023dbu, vanBeest:2023mbs}, it is proposed that the outgoing wavepacket is attached to the worldvolume of a non-invertible chiral symmetry operator; see \cite{Tachikawa:2026cxd, Cordova:2026dtw, Tong:2026apr} for recent developments. In this picture, objects attached to chiral symmetry operators are crucial in understanding the exotic monopole--fermion scattering, and the twist defects studied in this paper describe the limit in which these objects become infinitely heavy.

\paragraph{Vacuum polarization of a long string.} One compelling solution to the strong CP problem postulates that the QCD vacuum angle is a dynamical pseudo-Nambu--Goldstone boson, namely the axion \cite{Peccei:1977hh, Peccei:1977ur, Wilczek:1977pj, Weinberg:1977ma}. The axion field can wind around closed loops in space, creating topologically protected macroscopic strings. A massless Dirac fermion couples to the axion through the axial current and sees such a string as a chiral twist defect, up to corrections from the axion dynamics suppressed by its large decay constant; see \cite{Hook:2026grn}. Embedding axion strings in QED is subtler, as mapping them to twist defects generally requires a fractional axion--photon coupling~\cite{Choi:2023pdp}. Nevertheless, this motivates us to consider long twist defects, and in particular how they polarize the vacuum far from their cores.
\vspace{\motivationskip}

Using methods from defect conformal field theory (DCFT)~\cite{McAvity:1993ue, McAvity:1995zd, Liendo:2012hy, Billo:2016cpy, Drukker:2022pxk}, we analyze the (1+1)d twist defects and compute physical observables perturbatively in the QED gauge coupling. Below, we summarize our main findings.

\begin{table}[h]
  \centering
  \renewcommand{\arraystretch}{1.4}
  \setlength{\tabcolsep}{10pt}
  \begin{tabular}{c|c|c|c|c}
    twist defects & \twolines{transverse}{rotation symm.} & \twolines{non-invertible}{chiral symm.} & \twolines{time reversal}{symm.} & \twolines{charge conj.}{symm.} \\[3pt]
    \hline
    stable ($\alpha \neq 0$)& \cmark & \cmark & \xmark & IR-emergent\\
    \hline
    paired ($\alpha\neq \frac{1}{2}$) & \xmark & \xmark &\xmark & UV-exact\\
    \hline
    paired ($\alpha=\frac{1}{2}$) & \cmark & \xmark &\cmark & UV-exact
  \end{tabular}
  \caption{Symmetries of the chiral twist defects. The stable twist defect at $\alpha=0$ reduces to the trivial defect, which we omit from the table.}
  \label{tab_intro}
\end{table}

We define two types of (1+1)d chiral defects with the monodromy~\eqref{eq_intro monodromy} in massless QED, namely the \emph{stable} and the \emph{paired} twist defects. The worldsheet gravitational anomalies of these defects satisfy $|k_{\mathrm{g}}|\leq 1$, where
\begin{equation}
\label{eq_stable paired def}
\begin{aligned}
    \text{stable twist defect}~:&~~k_{\mathrm{g}}=2\alpha~,&&\text{for}~-\frac{1}{2}\leq \alpha \leq \frac{1}{2}~;\\
    \text{paired twist defect}~:&~~k_{\mathrm{g}}=2\alpha-1~,&&\text{for}~0< \alpha <1~.
\end{aligned}
\end{equation}
In Table \ref{tab_intro}, we collect the symmetry properties of these defects. Among operators localized on the (1+1)d defects, the component of the magnetic field parallel to the spatial direction of the defects plays an important role. For stable twist defects, we show that the magnetic field operator is the lightest non-trivial defect scalar and that 1-loop corrections render it irrelevant; see Eq.~\eqref{eq_stable mag op dim}. The stable twist defects therefore admit charge conjugation as an IR emergent symmetry. For paired twist defects, the magnetic field operator mixes with defect fermion bilinears and becomes relevant when 1-loop corrections are included; see Eq.~\eqref{eq_paired mag op dim}. The paired twist defects are unstable unless charge conjugation is an exact symmetry in the UV. Based on the $b$-theorem \cite{Jensen:2015swa, Wang:2020xkc, Shachar:2024ubf}, we conjecture that each paired twist defect flows to the stable twist defect with the same gravitational anomaly under this relevant deformation.

We now comment on the dynamics of each type of defect. For stable twist defects, the definition~\eqref{eq_stable paired def} extends to the range $|\alpha|<1$. We show that there is a critical value $\alpha_{\mathrm{c}}\approx 1/\sqrt{3}$ such that the magnetic field operator becomes relevant and destabilizes the stable twist defects for $|\alpha|>\alpha_{\mathrm{c}}$. For each paired twist defect in~\eqref{eq_stable paired def}, we show that it supports a defect conformal manifold. Such conformal manifolds are consequences of the broken transverse rotation symmetry, except for $\alpha=1/2$, where they are instead implied by the discrete non-invertible chiral symmetry under mild assumptions.

For both types of chiral twist defects, we compute the induced vacuum polarization, namely the expectation values of the axial current and the stress-energy tensor at points away from the defect. Though the ABJ anomaly violates the conservation of the axial current, we show that its vacuum expectation value remains divergence-free to all loop orders. When the monodromy $\exp{(2\pi i \alpha \gamma_5)}= -1$, each of the two stable twist defects induces an axial current that circulates around it and decays as a power law, signaling that these defects break time-reversal symmetry. The axial current induced by the paired twist defect with the same monodromy, on the other hand, vanishes. Interestingly, when $\exp{(2\pi i \alpha  \gamma_5)}= -1$, the stable twist defects induce a slightly higher vacuum energy density than the paired twist defect, a difference that first appears at one loop.

The rest of this paper is organized as follows. Section \ref{sec_free theory} discusses the twist defects associated with the axial symmetry in the (3+1)d free Dirac fermion theory. Results for these free-theory defects, including their anomalies and conformal manifolds, can be carried over to our analysis of the corresponding defects in QED. In Section \ref{sec_coupling to U(1)}, we review the non-invertible chiral symmetry of massless QED and define the twist defects in \eqref{eq_stable paired def}. We specify our assumptions and point out the regime in which the DCFT formalism is applicable. Finally, in Section \ref{sec_chiral twist defects in QED}, we study the renormalization group (RG) flows on the stable and the paired twist defects, compute the vacuum polarizations, and conclude with open questions.

\section{$U(1)_{\mathrm{a}}$ twist defects in free Dirac fermion theory}
\label{sec_free theory}

As a warm-up, we review and classify the twist defects associated with the axial symmetry in the free Dirac fermion theory. On a 4d Euclidean manifold $M_4$, the action for a free massless Dirac spinor $\Psi$ is given by\footnote{In Euclidean signature, the conjugate spinor $\bar\Psi$ is defined by a continuous Wick rotation of its Lorentzian counterpart~\cite{vanNieuwenhuizen:1996tv}. Below, $\star$ denotes the Wick-rotated Hodge star, which satisfies $\star^2=-1$ on 0- and 2-forms.}
\begin{equation}
\label{eq_Dirac action}
    S_{\mathrm{Dirac}} = \int d^4x \sqrt{g}\, \bar\Psi \slashed{\nabla}_{M_4} \Psi~,
\end{equation}
where $x_\mu$ denotes the local coordinates, $g\equiv \det{(g_{\mu\nu})}$ is the metric determinant, and $\slashed{\nabla}_{M_4}$ is the Dirac operator on $M_4$. This theory has a continuous global symmetry $U(1)_{\mathrm v}\times U(1)_{\mathrm a}$, with the corresponding vector and axial currents
\begin{equation}
\label{eq_U(1) global symm}
\begin{aligned}
   U(1)_{\mathrm v}~:&~~ J_{\mathrm{v}}\equiv i\bar{\Psi} \gamma_\mu \Psi dx^\mu ~;\\
   U(1)_{\mathrm a}~:&~~ J_{\mathrm{a}}\equiv -i\bar{\Psi} \gamma_5\gamma_\mu \Psi dx^\mu~.
\end{aligned}
\end{equation}
Here, $\gamma_\mu$ are the gamma matrices. The currents $J_{\mathrm{v}}$ and $J_{\mathrm{a}}$ couple to $U(1)$ background connections $A_{\mathrm{v}}$ and $A_{\mathrm{a}}$, respectively. Consistency of such couplings requires that we accompany \eqref{eq_Dirac action} with a 5-dimensional inflow action, so that the Dirac fermion lives at the boundary $M_4 =\partial M_5$. This inflow action takes the form \cite{Bardeen:1969md, Callan:1984sa}
\begin{equation}
\label{eq_inflow action}
    S_{\mathrm{inflow}}
    =\frac{i}{4\pi^2}\int_{M_5}A_{\mathrm{a}}\wedge\Big( dA_{\mathrm v}\wedge dA_{\mathrm v}+\frac{1}{3} dA_{\mathrm a}\wedge dA_{\mathrm a}+\frac{1}{24}d\,\tr{\omega \wedge d\omega+\frac{2}{3}\omega\wedge \omega\wedge\omega}\Big)~,
\end{equation}
where $\omega$ is the Levi-Civita spin-connection 1-form on $M_5$. The three terms in \eqref{eq_inflow action} encode the 't Hooft anomalies of the free Dirac fermion theory: the mixed anomaly between $U(1)_{\mathrm v}$ and $U(1)_{\mathrm a}$, the anomaly of $U(1)_{\mathrm a}$ itself, and the mixed gravitational anomaly.

There are two equivalent ways of implementing the $U(1)_{\mathrm a}$ twist defect in the free Dirac fermion theory. We can consider the $U(1)_{\mathrm a}$ symmetry operator on a codimension-1 manifold $M_3\subset M_4$ with boundary $M_2=\partial M_3$ :
\begin{equation}
\label{eq_topo operator}
    U_{\alpha}\equiv \exp \Big(2\pi i \alpha \int_{M_3} \star J_{\mathrm{a}} \Big)~,
\end{equation}
so that the operator $ U_{\alpha}$ is bounded by the codimension-2 manifold $M_2$, which supports the twist defect. With the insertion of the $U_{\alpha}$ operator, the Dirac spinor fields across the two sides of $M_3$ differ by a $U(1)_{\mathrm{ a}}$ phase $\exp (2\pi i \alpha \gamma_5)$, while the stress-energy tensor remains conserved. The worldvolume of $U_{\alpha}$ is therefore topological, but its boundary is generally not. For non-integer values of $\alpha$, \eqref{eq_topo operator} defines the nontrivial monodromy $\exp (2\pi i \alpha \gamma_5)$ around the twist defect on $M_2$.

Alternatively, we can consider a background connection $A_{\mathrm{a}}$ that has flux localized on the codimension-2 submanifold $M_2\subset M_4$ and is flat elsewhere: 
\begin{equation}
\label{eq_local mag field}
    F_{\mathrm a}= 2\pi \alpha \,\delta_{M_2}~,
\end{equation}
where $\delta_{M_2}$ is the current of integration over $M_2$, defined by $\int_{M_4}\delta_{M_2}\wedge \Omega=\int_{M_2}\Omega$ for any 2-form $\Omega$. The Dirac spinor $\Psi$ picks up an Aharonov--Bohm phase $\exp(2\pi i \alpha \gamma_5)$ upon parallel transport along a contour that links $M_2$ once. Both \eqref{eq_topo operator} and \eqref{eq_local mag field} define a twist defect on $M_2$ around which the Dirac spinor $\Psi$ has the same monodromy, $\exp(2\pi  i \alpha \gamma_5)$. The construction in \eqref{eq_topo operator} generalizes to the non-invertible axial symmetry of massless QED, as we discuss in Section~\ref{sec_coupling to U(1)}.

In the rest of this paper, we work in flat Euclidean space $M_4=\mathbb{R}^4$ and place the twist defect on a plane $M_2=\mathbb{R}^2$. We use coordinates adapted to the defect, in which the metric reads
\begin{equation}
\label{eq_R4 metric}
    (ds)^2=dzd{\bar{z}}+(d\rho)^2+\rho^2(d\theta)^2~.
\end{equation}
Here, $z$ and $\bar{z}$ are the complex coordinates along the defect plane~\footnote{We define $z$ and $\bar z$ by a continuous Wick rotation of the lightcone coordinates. Thus $z=0$ does not imply $\bar z=0$.}; $\rho\geq 0$ and $\theta\sim \theta+2\pi$ are the polar coordinates in the transverse plane, with the twist defect sitting at $\rho=0$. Notably, the Cartesian and polar components of the spinor are related by $\Psi_{\mathrm{Cartesian}}=\mathcal{S}(\theta)\Psi_{\mathrm{polar}}$, where $\mathcal{S}(\theta)$ is the spin rotation operator in the transverse plane. Since $\mathcal{S}(2\pi)=-1$, the monodromy of the spinor field defined by \eqref{eq_topo operator} or \eqref{eq_local mag field} becomes, in the polar frame,
\begin{equation}
\label{eq_monodromy condition}
    \Psi(z, \bar{z},\rho,\theta+2\pi)=-e^{2\pi i \alpha \gamma_5}\Psi(z, \bar{z},\rho,\theta)~.
\end{equation}
In both the massless free Dirac fermion theory and massless QED, we can map the system onto $H^3 \times S^1$ using a Weyl transformation \cite{Giombi:2021uae}~\footnote{Conformal field theories, such as the massless free fermion, are invariant under Weyl transformations. Massless QED is only classically Weyl invariant. For QED in the perturbative regime, the results of the mode expansion in $\mathbb{R}^4$ agree with those from the mode expansion on $H^3\times S^1$.}. The metric on $H^3 \times S^1$ reads
\begin{equation}
\label{eq_H3S1 metric}
    (ds)^2=\frac{(d\rho)^2+dzd{\bar{z}}}{\rho^2}+(d\theta)^2~.
\end{equation}
Under this map, the defect modes become the Kaluza--Klein modes of the reduction on $S^1$, which are fields on $H^3$. The twist defect itself is mapped to the boundary $\partial H^3$ of hyperbolic space, with each boundary condition specifying a DCFT. We elaborate on this technique in Appendix~\ref{sec_QED on H3xS1}.

\subsection{Stacking invertible TQFTs}
\label{sec_stacking invertible TQFT}

Before turning to their dynamics, we address an ambiguity concerning the twist defects \cite{Callan:1984sa, Antinucci:2024izg, Copetti:2026ncv}. Substituting the localized flux in \eqref{eq_local mag field} into the inflow action \eqref{eq_inflow action}, we find
\begin{equation}
    S_{\text{inflow}}(\alpha)=\frac{\alpha i}{2\pi}\int_{M_3}\Big(A_{\mathrm v}\wedge d A_{\mathrm v}+\frac{1}{24}\tr{\omega \wedge d\omega+\frac{2}{3}\omega\wedge \omega\wedge\omega}\Big)~,
\end{equation}
where $M_3\subset M_5$ is a 3d submanifold ending on the twist defect (i.e., $\partial M_3=M_2$). This defect inflow action encodes the $U(1)_{\mathrm v}$ 't Hooft anomaly and the gravitational anomaly of the twist defect. Note that although $\alpha$ and $\alpha+1$ define the same monodromy \eqref{eq_monodromy condition} for the Dirac spinor field, $S_{\text{inflow}}(\alpha)$ and $S_{\text{inflow}}(\alpha+1)$ are different. In particular, continuously increasing $\alpha$ to $\alpha+1$ pumps an invertible TQFT $[U(1)_{+1}]^2$ onto $M_3$ :
\begin{equation}
\label{eq_defect inflow action}
    \delta S_{\text{inflow}}=\frac{ i}{2\pi}\int_{M_3}\Big(A_{\mathrm v}\wedge d A_{\mathrm v}+\frac{1}{24}\tr{\omega \wedge d\omega+\frac{2}{3}\omega\wedge \omega\wedge\omega}\Big)~.
\end{equation}
This TQFT has no local degrees of freedom and manifestly decouples from the Dirac spinor field $\Psi$ in the interior of its support $M_3$. It is therefore invisible to the
bulk dynamics, consistent with $\alpha$ and $\alpha+1$ imposing the same monodromy
\eqref{eq_monodromy condition}. 

Though invisible to the Dirac spinor $\Psi$ away from the twist defect, the stacked TQFT $[U(1)_{+1}]^2$ in \eqref{eq_defect inflow action} supports chiral edge modes localized on $M_2=\partial M_3$ \cite{Witten:1988hf, Elitzur:1989nr}. These edge modes can be represented by two co-propagating chiral Weyl spinors $\chi_+$ and $\tilde \chi_+$. For concreteness, we now consider planar twist defects defined in \eqref{eq_R4 metric} and \eqref{eq_monodromy condition}, where $M_2=\mathbb{R}^2$ is located at $\rho=0$. In this case, the edge-mode action reads
\begin{equation}
\label{eq_chiral modes action}
  S_{\mathrm{edge}}=\int_{\rho=0} dzd\bar{z}\,\big(\chi^\dagger_+\partial_{\bar z}\chi_++\tilde\chi^\dagger_+\partial_{\bar z}\tilde\chi_+\big)~.
\end{equation}
The chiral Weyl spinors have scaling dimension $\Delta(\chi_+)=\Delta(\tilde\chi_+)=\frac12$.
Each spinor contributes one unit of gravitational anomaly and together they carry
\begin{equation}
    \delta k_{\mathrm{g}}=2~,
\end{equation}
matching that of the TQFT \eqref{eq_defect inflow action}.

The ambiguity comes from couplings between the chiral modes \eqref{eq_chiral modes action} of the stacked TQFT and the twist defect operators of the Dirac spinor $\Psi$. To see this, let us consider the Kaluza--Klein expansion of the right-handed Weyl component $\Psi_{\mathrm{R}}$
of the spinor field $\Psi$ on $H^3\times S^1$ \eqref{eq_H3S1 metric}. We schematically write $\Psi_{\mathrm{R}}\sim e^{im\theta} \psi$,  where $\psi$ is a Dirac spinor mode on $H^3$ governed by the action
\begin{equation}
\label{eq_KK example action}
    S_{\mathrm{KK}}=\int \frac{d\rho\, dz d\Bar{z}}{\rho^3} \, \Bar{\psi} (\slashed{\nabla}_{H^3}+m)\psi~.
\end{equation}
The monodromy condition \eqref{eq_monodromy condition} imposes selection rules on the wave number $m$, which is the mass of the Dirac fermion on $H^3$ in \eqref{eq_KK example action}. For simplicity, we take $0<m<\frac{1}{2}$, which can be achieved by a suitable choice of $\alpha$; see also \eqref{eq_QED action dim reg}. The field $\psi$ on $H^3$ admits two conformal boundary conditions, known as the standard and alternative quantizations \cite{Mueck:1998iz, Kawano:1999au}. They give rise, respectively, to boundary Weyl spinors $\hat{\psi}_{-}$ and $\hat{\psi}_{+}$ of opposite chirality, with the near-boundary expansions
\begin{subequations}
\begin{align}
   \text{standard quantization:}{}&~~\psi(\rho,z,\bar z)
=
\sqrt{\frac{1+2m}{2\pi}}\,
\rho^{1+m}
\begin{pmatrix}
0 \\
\hat\psi_-(z,\bar z)
\end{pmatrix}
+O(\rho^{2+m})~;\label{eq_std quantization}\\
\text{alternative quantization:}{}&~~\psi(\rho,z,\bar z)
=
\sqrt{\frac{1-2m}{2\pi}}\,
\rho^{1-m}
\begin{pmatrix}
\hat\psi_+(z,\bar z) \\0
\end{pmatrix}
+O(\rho^{2-m})~.\label{eq_alt quantization}
\end{align}
\end{subequations}
For a given $\alpha \bmod 1$, the boundary conditions \eqref{eq_std quantization} and \eqref{eq_alt quantization} correspond to two distinct DCFTs, both of which are stable against Lorentz-invariant local perturbations built from the defect operators of the Dirac spinor $\Psi$. Both DCFTs are, however, unstable against couplings to the chiral edge modes pumped onto the defect by the shift $\alpha\to\alpha\pm1$.

For example, we couple the spinor field $\psi$ obeying the standard boundary condition \eqref{eq_std quantization} to the chiral edge modes \eqref{eq_chiral modes action} of the stacked TQFT through
\begin{equation}
\label{eq_amb coupling}
    S_{\mathrm{coupling}}=h\int_{\rho=0} dz\,d\bar{z}\, \left(\hat{\psi}_-^\dagger\chi_+ + \chi_+^\dagger\hat{\psi}_-\right)~.
\end{equation}
Since $\Delta(\hat{\psi}_-)=1+m<\frac{3}{2}$ and $\Delta(\chi_+)=\frac{1}{2}$, this coupling is relevant by power counting. The equation of motion for $\chi_+$ yields $h\hat{\psi}_-=-\partial_{\bar z}\chi_+$, and we find the exact propagator
\begin{equation}
    \langle \chi_+(p)\chi_+^\dagger(-p)\rangle=\frac{-i p_z}{|p|^2+c_m h^2|p|^{2m+1}}\approx \begin{dcases}
        \frac{-i p_z}{|p|^2}~,&\text{for}~|p|\gg h^{\frac{2}{1-2m}}~;\\
        \frac{-i p_z}{ c_m h^2|p|^{2m+1}}~,&\text{for}~|p|\ll h^{\frac{2}{1-2m}}~,
    \end{dcases}
\end{equation}
where $c_m\equiv \pi \Gamma(\frac{1}{2}-m)/\Gamma(\frac{3}{2}+m)$, and $p=(p_z,p_{\bar z})$ denotes the momentum along the defect plane. At low energies, the coupling \eqref{eq_amb coupling} drives the scaling dimension of the Weyl spinor $\chi_{+}$ from its free value to $\Delta(\chi_+)=1-m$. Moreover, the deformed near-boundary expansion of the spinor field $\psi$ takes the form
\begin{equation}
\mathtoolsset{multlined-width=0.9\displaywidth}
\begin{multlined}
\psi(\rho,z,\bar z)
=
-h\sqrt{\frac{2\pi}{1+2m}}\,
\rho^{1-m}
\begin{pmatrix}
\chi_+(z,\bar z) \\0
\end{pmatrix}\hfill\\
\hfill-\frac{1}{h}\sqrt{\frac{1+2m}{2\pi}}\,
\rho^{1+m}
\begin{pmatrix}
0 \\
\partial_{\bar z}\chi_+(z,\bar z)
\end{pmatrix}
+O(\rho^{2-m})~.
\end{multlined}
\end{equation}
For large $h$, the near-boundary expansion of the Dirac spinor $\psi$ is dominated by the term proportional to $\chi_+$. We therefore identify the IR fixed point of the RG flow triggered by the deformation \eqref{eq_amb coupling} with the alternative boundary condition \eqref{eq_alt quantization}, with $\chi_+$ playing the role of $\hat\psi_+$.

Similarly, we can couple the spinor field $\psi$ obeying the alternative boundary condition \eqref{eq_alt quantization} to the chiral edge modes of the TQFT $[U(1)_{-1}]^2$, which are pumped by shifting $\alpha\to\alpha-1$. For a fixed monodromy condition \eqref{eq_monodromy condition}, there exists a family of DCFTs obtained by stacking the invertible TQFTs $[U(1)_{+1}]^2$ and $[U(1)_{-1}]^2$ onto the topological operator \eqref{eq_topo operator}. In the free Dirac fermion theory, coupling Kaluza--Klein modes to the TQFT edge modes allows us to switch their boundary conditions between \eqref{eq_std quantization} and \eqref{eq_alt quantization}, provided that the corresponding DCFTs are unitary.

This raises the question of what the minimally chiral DCFTs are, provided that such a notion can be properly defined. In Sections~\ref{sec_stable twsit defect} and~\ref{sec_paired twsit defect}, we consider two continuous families of DCFTs that cover every monodromy $\exp{(2\pi i \alpha \gamma_5)}$ with gravitational anomalies in the range $|k_{\mathrm{g}}|\leq 1$.

\subsection{Stable twist defects}
\label{sec_stable twsit defect}

Given the monodromy condition \eqref{eq_monodromy condition}, we first consider twist defects whose gravitational anomaly satisfies $k_{\mathrm g} = 2\alpha \bmod{2}$. By continuously varying $\alpha$, one can engineer them from defects with trivial monodromy $\exp{(2\pi i \alpha \gamma_5)}=+1$ and $k_{\mathrm g}=0$, e.g., the trivial defect. 

In this section, we discuss generalized free DCFTs that are continuously connected to the trivial defect; see also \cite{Copetti:2026ncv}. For every monodromy $\exp{(2\pi i \alpha \gamma_5)}$, we choose the DCFT branch
\begin{equation}
\label{eq_stable DCFT branch}
    k_{\mathrm g} = 2\alpha~,~~\text{for}~-\frac{1}{2}\leq \alpha \leq \frac{1}{2}~,
\end{equation}
and refer to the defects in this family as stable twist defects. Operators localized on the stable twist defects are spanned by products and descendants of single-particle defect Weyl spinors. These 2d Weyl spinors are determined by the equation of motion for the Kaluza--Klein modes of the field $\Psi$. See Appendix \ref{sec_QED on H3xS1} for detailed calculations. Table \ref{tab_stable modes} lists the quantum numbers of the single-particle DCFT operators on the branch~\eqref{eq_stable DCFT branch}.

\begin{table}[t]
  \centering
  \renewcommand{\arraystretch}{1.4}
  \setlength{\tabcolsep}{10pt}
  \begin{tabularx}{\textwidth}{c|YYY}
    defect spinors                     & $\ell$         & $Q_{\mathrm{a}}$ & $\Delta$       \\
    \hline
    $\hat\psi^{(r)}_{\mathrm{L};+}$    & $r-\alpha$     & $-1$             & $1+r-\alpha$   \\
    $\hat\psi^{(-r)}_{\mathrm{R};+}$   & $\alpha-r$     & $+1$             & $1+r-\alpha$   \\
    $\hat\psi^{(r)}_{\mathrm{R};-}$    & $r+\alpha$     & $+1$             & $1+r+\alpha$   \\
    $\hat\psi^{(-r)}_{\mathrm{L};-}$   & $-r-\alpha$    & $-1$             & $1+r+\alpha$   \\
  \end{tabularx}
  \caption{Single-particle operators for the stable twist defects. Here and in Table \ref{tab_paired modes}, $\ell$ denotes the spin under rotations in the transverse plane, $Q_{\mathrm{a}}$ is the charge under the global $U(1)_{\mathrm a}$ symmetry, and $\Delta$ is the scaling dimension. The Kaluza--Klein mode number takes values in the positive half-integers, i.e., $r\in \mathbb N+\frac{1}{2}$.}
  \label{tab_stable modes}
\end{table}

Stable twist defects preserve the $SO(2)$ transverse rotation symmetry, the $U(1)$ global symmetries \eqref{eq_U(1) global symm}, and the charge conjugation symmetry $\mathcal{C}$ :
\begin{equation}
\label{eq_charge conj symm}
    \mathcal{C}~:~~\gamma_\mu\to-\gamma_\mu^{\mathrm T}~,~~\mathrm{s.t.}~J_{\mathrm v}\to -J_{\mathrm v}~,~J_{\mathrm a}\to J_{\mathrm a}~.
\end{equation}
Following \cite{Wetterich:2010ni}, we define Euclidean time reversal $\mathcal{T}$ by
\begin{equation}
\label{eq_time reversal symm}
    \mathcal{T}~:~~(\gamma_z,\gamma_{\bar z},\gamma_\rho, \gamma_\theta)\to -(\gamma_{\bar z}^{\mathrm T},\gamma_z^{\mathrm T},\gamma_\rho^{\mathrm T}, \gamma_\theta^{\mathrm T})~,~~\mathrm{s.t.}~ J_{\mathrm v}\to -\tau^* J_{\mathrm v}~,~~J_{\mathrm a}\to -\tau^*J_{\mathrm a}~,
\end{equation}
where $\tau^*$ denotes the pullback by $\tau:~(z,\bar z,\rho, \theta)\to (\bar z,z,\rho, \theta)$. Time reversal maps the stable twist defect with parameter $\alpha$ to the one with $-\alpha$, and in particular exchanges the two DCFTs at $\alpha=\pm \frac{1}{2}$ with the same monodromy $\exp{(\pm \pi i \gamma_5)}=-1$.

The two DCFTs at $\alpha=\pm \frac{1}{2}$ are related by stacking invertible TQFTs on the operator~\eqref{eq_topo operator} and coupling the defect to the chiral edge modes. For example, coupling the stable twist defect at $\alpha=-\frac{1}{2}$ to the edge modes of the TQFT $[U(1)_{+1}]^2$ in~\eqref{eq_defect inflow action} drives it to the stable twist defect at $\alpha=+\frac{1}{2}$, as we explained in Section~\ref{sec_stacking invertible TQFT}. By analytic continuation, we can extend the DCFTs in Table~\ref{tab_stable modes} to the range $|\alpha|\leq 1$. The defects with $\frac{1}{2}\leq \alpha \leq 1$ are then related to those with $-\frac{1}{2}\leq \alpha \leq 0$ by stacking the TQFT $[U(1)_{+1}]^2$ and coupling to its edge modes. In particular, the stable twist defects at $\alpha=\pm 1$ reduce to the trivial defect with two decoupled co-propagating 2d Weyl fermions.

Apart from the identity, all Lorentz-invariant operators localized on the stable twist defect with $|\alpha|\leq \frac{1}{2}$ have scaling dimension $\Delta\geq 3$. These operators are all irrelevant in the IR, hence the name \emph{stable}. Note the following Lorentz-invariant operators with $\Delta=3$ :
\begin{equation}
    (\hat \psi_{\mathrm L;+}^{(1/2)})^{\dagger }\hat \psi_{\mathrm L;-}^{(-1/2)}~,~~(\hat \psi_{\mathrm R;+}^{(-1/2)})^{\dagger }\hat \psi_{\mathrm R;-}^{(1/2)}~.
\end{equation}
These operators are neutral under the global $U(1)$ symmetries \eqref{eq_U(1) global symm} and have transverse spin $\ell=\pm 1$. They are the displacement operators \cite{McAvity:1995zd, Liendo:2012hy, Jensen:2015swa}, whose scaling dimension is protected by the Ward identity.

Twist defects leave imprints on physical observables away from their location at $\rho=0$. In particular, we investigate the vacuum expectation values of the global symmetry currents \eqref{eq_U(1) global symm} and the stress-energy tensor. Since the Cartesian components of the currents have scaling dimensions $\Delta(J_{\mathrm{v};\,\mu})=\Delta(J_{\mathrm{a};\,\mu})=3$, their 1-point functions fall off as  $\langle J_{\mathrm{v};\,\mu}\rangle\sim \langle J_{\mathrm{a};\,\mu}\rangle\sim\rho^{-3}$. Lorentz invariance along the defect forbids the $z$ and $\bar z$ components of the currents from acquiring nonzero vacuum expectation values, while current conservation rules out the $\rho$ component, leaving only the $\theta$ component. We therefore write
\begin{equation}
\label{eq_CJs def}
    \langle J_{\mathrm{v}}\rangle=
    C_{J_{\mathrm{v}}}\,\frac{d\theta}{\rho^2}~,~~\mathrm{and}~~\langle J_{\mathrm{a}}\rangle=
    C_{J_{\mathrm{a}}}\,\frac{d\theta}{\rho^2}~.
\end{equation}
Since the stable twist defects preserve charge conjugation symmetry $\mathcal{C}$ \eqref{eq_charge conj symm}, the vacuum expectation value of the vector current vanishes, $C_{J_{\mathrm{v}}}^{\mathrm{stable}}=0$. For the axial current, on the other hand, we find
\begin{equation}
    C_{J_{\mathrm{a}}}^{\mathrm{stable}}=\frac{\alpha-\alpha^{3}}{3\pi^{2}}~.
\end{equation}
See Appendix \ref{sec_defect 1pt funct}. For twist defects associated with continuous global symmetries, the defect Weyl anomaly $b$ can be conveniently computed from the 1-point function of the corresponding current~\cite{Bianchi:2021snj}. For the stable twist defects \eqref{eq_stable DCFT branch}, we find
\begin{equation}
    b_{\mathrm{stable}}=12\pi^2\int_0^{\alpha} d\tilde{\alpha}\, C_{J_{\mathrm{a}}}^{\mathrm{stable}}(\tilde{\alpha})=2\alpha^2-\alpha^4~.
\end{equation}

\begin{figure}[htb]
    \centering
    \begin{subfigure}{0.49\textwidth}
  \includegraphics[width=\linewidth]{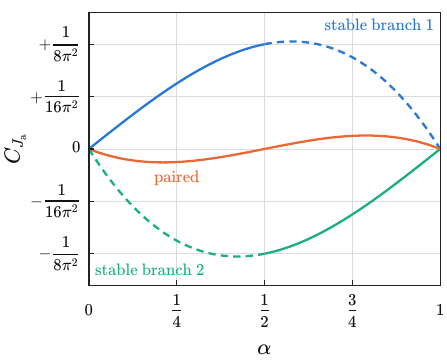}
\end{subfigure}
\begin{subfigure}{0.49\textwidth}
  \includegraphics[width=\linewidth]{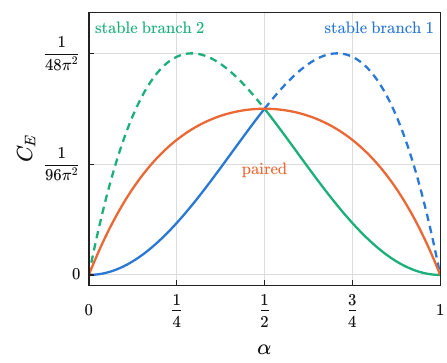}
\end{subfigure}
    \caption{Vacuum expectation values in the presence of the $U(1)_{\mathrm a}$ twist defects. For stable twist defects, solid curves mark the range in~\eqref{eq_stable DCFT branch}, and dashed curves represent analytic continuations beyond it. The stable twist defects with $-1\leq\alpha\leq 0$ are shifted by $\alpha\to\alpha+1$; equivalently, the green curves show the branch $k_{\mathrm{g}}=2\alpha-2$ for $0\leq\alpha\leq 1$.}
    \label{pic_vevs}
\end{figure}

A similar analysis applies to the stress-energy tensor $T_{\mu\nu}$. Using classical scale invariance and conservation of $T_{\mu\nu}$, we parametrize its vacuum expectation values as
\begin{equation}
\label{eq_vev CTCE}
    \langle T_{\rho\rho}\rangle=-\frac{C_{E}+C_T}{\rho^4}~,~~\langle T_{z\bar{z}}\rangle=-\frac{C_{E}}{2\rho^4}~,~~\langle T_{\theta\theta}\rangle=\frac{3(C_E+C_T)}{\rho^2}~.
\end{equation}
Here, $C_E$ represents the vacuum energy density induced by the defect, while $C_T\sim \langle T^{\mu}{}_\mu\rangle$ measures the trace. Conformal invariance of the free massless Dirac fermion implies that $C_T=0$. For the vacuum energy density of the stable twist defects, we find
\begin{equation}
    C_{E}^{\mathrm{stable}}=\frac{\alpha^2-\alpha^4}{12\pi^2}~.
\end{equation}
Figure \ref{pic_vevs} shows these vacuum expectation values as functions of $\alpha$.

We close this section with a puzzle. The monodromy $\exp{(\pm \pi i \gamma_5)}=-1$ is invariant under time reversal $\mathcal{T}$, yet the two stable twist defects with this monodromy have gravitational anomalies $k_{\mathrm g}=\pm 1$ and break $\mathcal{T}$. One can reach the same monodromy by continuously varying a localized $U(1)_{\mathrm{v}}$ background flux, which keeps $k_{\mathrm g}=0$ throughout. Indeed, codimension-2 defects with monodromy $-1$ and $k_{\mathrm g}=0$ exist and support a defect conformal manifold \cite{Bianchi:2021snj}. What are these twist defects?

\subsection{Paired twist defects}
\label{sec_paired twsit defect}

The $k_{\mathrm{g}}=0$ defect with monodromy $-1$ belongs to the class of twist defects whose gravitational anomaly satisfies $k_{\mathrm g}=2\alpha-1 \bmod{2}$. Continuously varying $\alpha$ connects them to defects with trivial monodromy $+1$ and $k_{\mathrm{g}}=\pm 1$, e.g., chiral edge modes of the TQFT $U(1)_{\pm 1}$ stacked on the trivial defect.

As in Section \ref{sec_stable twsit defect}, we discuss generalized free DCFTs and choose a branch covering every monodromy $\exp{(2\pi i \alpha \gamma_5)}$:
\begin{equation}
\label{eq_paired DCFT branch}
    k_{\mathrm g} = 2\alpha-1~,~~\text{for}~0\leq \alpha \leq 1~.
\end{equation}
Defects in this family can be constructed by stacking the TQFT $U(1)_{-1}$ on the operator~\eqref{eq_topo operator} and coupling its chiral edge mode to the stable twist defect at the same $\alpha$. We refer to them as paired twist defects.

Paired twist defects differ from stable twist defects in their lowest-lying single-particle operators. For the stable twist defects in Table~\ref{tab_stable modes}, the lightest defect operators are two left-handed Weyl spinors for $\alpha>0$ and two right-handed Weyl spinors for $\alpha<0$. For the paired twist defects, the lowest-lying defect operators include a left-handed Weyl spinor $\hat{\lambda}_+$ and a right-handed Weyl spinor $\hat{\lambda}_-$, hence the name \emph{paired}. These defect spinors have the scaling dimensions
\begin{equation}
    \Delta(\hat{\lambda}_+)=\frac{3}{2}-\alpha~,~~\Delta(\hat{\lambda}_-)=\frac{1}{2}+\alpha~.
\end{equation}
The paired spinors give rise to exactly marginal, Lorentz-invariant defect operators. Specifically, the two marginal operators $\hat{\lambda}_+^\dagger \hat \lambda_-$ and $\hat{\lambda}_-^\dagger \hat \lambda_+$ are neutral under the $U(1)_{\mathrm v}$ global symmetry and generate a defect conformal manifold $S^2$. We choose spherical coordinates $0\leq \uptheta \leq \pi$ and $\upphi \sim \upphi +2\pi$ on the conformal manifold, such that the Zamolodchikov metric reads
\begin{equation}
\label{eq_conformal manifold S2}
    (ds)^2=\frac{\alpha(1-\alpha)}{2\pi^2}\big((d\uptheta)^2+\sin^2 \uptheta(d\upphi)^2\big)~.
\end{equation}
See Equation \eqref{eq_Zamolodchikov_metric} in Appendix \ref{sec_QED on H3xS1} for details.

\begin{table}[h]
  \centering
  \renewcommand{\arraystretch}{1.4}
  \setlength{\tabcolsep}{10pt}
  \begin{tabular}{c|c|ccc}
    DCFTs on the conformal manifold & lightest spinor & $\ell$ & $Q_{\mathrm{a}}$ & $\Delta$ \\
    \hline
    \multirow{2}{*}{$\uptheta=0$} & $\hat\lambda_{+}$ & $\tfrac12-\alpha$ & $-1$ & $\tfrac32-\alpha$ \\
    & $\hat\lambda_{-}$ & $\alpha-\tfrac12$ & $+1$ & $\tfrac12+\alpha$ \\
    \hline
    \multirow{2}{*}{$\uptheta=\pi$} & $\hat\lambda_{+}$ & $\alpha-\tfrac12$ & $+1$ & $\tfrac32-\alpha$ \\
    & $\hat\lambda_{-}$ & $\tfrac12-\alpha$ & $-1$ & $\tfrac12+\alpha$ \\
  \end{tabular}
  \caption{The lowest-lying single-particle operators for the paired twist defects.}
  \label{tab_paired modes}
\end{table}

The DCFTs at the poles $\uptheta=0$ and $\uptheta=\pi$ of the $S^2$ conformal manifold preserve the $SO(2)$ transverse rotation symmetry and the $U(1)$ global symmetries \eqref{eq_U(1) global symm}. Table \ref{tab_paired modes} lists the quantum numbers of the defect spinors $\hat{\lambda}_+$ and $\hat{\lambda}_-$ at these poles. Away from the poles, the marginal deformations $\hat{\lambda}_+^\dagger \hat \lambda_-$ and $\hat{\lambda}_-^\dagger \hat \lambda_+$ break the transverse rotation symmetry and $U(1)_{\mathrm a}$ to a combination of the two. The orbits of $U(1)_{\mathrm a}$ on the conformal manifold are circles of constant $\uptheta$. At $\alpha=\frac{1}{2}$, all DCFTs on the conformal manifold preserve the transverse rotation symmetry.

\begin{figure}[htb]
    \centering
  \includegraphics[width=\linewidth]{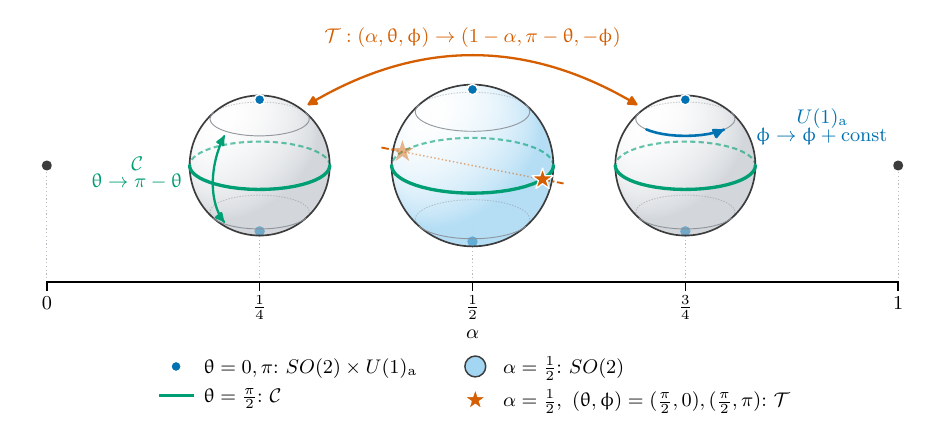}
    \caption{Symmetries of the paired twist defects. The defect conformal manifolds are shown as spheres of radius $R_{\mathrm{Z}}\sim \sqrt{\alpha (1-\alpha)}$, which shrink to points at $\alpha=0,1$. Colored loci mark DCFTs preserving the indicated symmetries.}
    \label{pic_cm symm}
\end{figure}

Charge conjugation \eqref{eq_charge conj symm} acts on the parameter $\alpha$ and on the coordinates $(\uptheta,\upphi)$ of the conformal manifold as
\begin{equation}
    \mathcal{C}~:~~(\alpha,\uptheta,\upphi)\to (\alpha,\pi-\uptheta,\upphi)~.
\end{equation}
The DCFTs on the equator $\uptheta=\frac{\pi}{2}$ therefore preserve the charge conjugation symmetry $\mathcal{C}$. Time reversal \eqref{eq_time reversal symm}, on the other hand, acts on $\alpha$, $\uptheta$, and $\upphi$ as
\begin{equation}
    \mathcal{T}~:~~(\alpha,\uptheta,\upphi)\to (1-\alpha,\pi-\uptheta,-\upphi)~.
\end{equation}
At $\alpha=\frac{1}{2}$, the two DCFTs at the antipodal points $(\uptheta,\upphi)=(\frac{\pi}{2},0)$ and $(\frac{\pi}{2},\pi)$ on the equator preserve the time-reversal symmetry $\mathcal{T}$. Any other DCFT on the equator at $\alpha=\frac{1}{2}$ preserves a different but equivalent time-reversal symmetry, obtained by conjugating $\mathcal{T}$ with a $U(1)_\mathrm{a}$ rotation. Figure \ref{pic_cm symm} summarizes the symmetries of the conformal manifolds \eqref{eq_conformal manifold S2} in the range $0\leq \alpha \leq1$.

\begin{figure}[htb]
    \centering
  \includegraphics[width=0.6\linewidth]{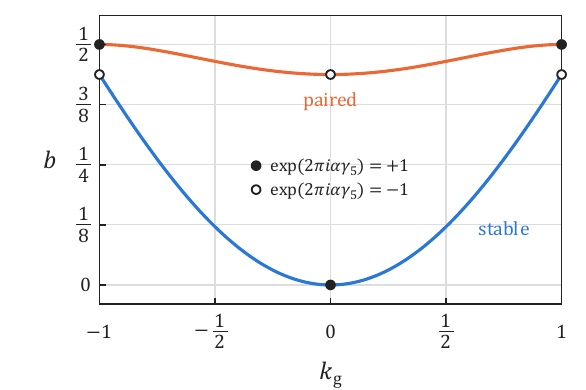}
    \caption{Weyl anomaly versus gravitational anomaly of the chiral twist defects in the free Dirac fermion theory.}
    \label{pic_bkg}
\end{figure}

For the paired twist defects, the vacuum expectation values of the global symmetry currents are given by
\begin{equation}
    C_{J_{\mathrm{v}}}^{\mathrm{paired}}=-\frac{\alpha(1-\alpha)}{2\pi^2}\cos \uptheta~,~~\mathrm{and}~~C_{J_{\mathrm{a}}}^{\mathrm{paired}}=-\frac{\alpha(1-\alpha)(1-2\alpha)}{6\pi^2}~.
\end{equation}
See Appendix \ref{sec_defect 1pt funct} for details. By the $b$-theorem~\cite{Jensen:2015swa, Wang:2020xkc, Shachar:2024ubf}, all points on the $S^2$ defect conformal manifold share the same Weyl anomaly $b$. Since the paired twist defect at $\alpha=0$ reduces to the trivial defect with a decoupled 2d Weyl fermion, which contributes $b=\frac{1}{2}$, we find
\begin{equation}
    b_{\mathrm{paired}}=\frac{1}{2}+12\pi^2\int_0^{\alpha} d\tilde{\alpha}\,C_{J_{\mathrm{a}}}^{\mathrm{paired}}(\tilde{\alpha})=\frac{1}{2}-\alpha^2(1-\alpha)^2~.
\end{equation}
See Figure \ref{pic_bkg}. The vacuum energy densities induced by paired twist defects are given by
\begin{equation}
    C_{E}^{\mathrm{paired}}=\frac{\alpha(1-\alpha)(\alpha^2-\alpha+1)}{12\pi^2}~.
\end{equation}
At fixed $\alpha$, the 1-point functions $C_{J_{\mathrm{a}}}^{\mathrm{paired}}$ and $C_{E}^{\mathrm{paired}}$ are constant over the twist defect conformal manifold $S^2$. 

A nonzero $C_{J_\mathrm{v}}^\mathrm{paired}$ physically indicates that, in the presence of the twist defect, electrons and positrons in the vacuum have equal densities but circulate around the defect with different drift velocities. In QED, the electromagnetic attraction between electrons and positrons tends to bind them, thereby destabilizing such vacua. We examine this mechanism in Section~\ref{sec_chiral twist defects in QED}. 

\section{Gauging the $U(1)_{\mathrm{v}}$ symmetry}
\label{sec_coupling to U(1)}

In the remainder of this paper, we define and study chiral twist defects in massless QED. The QED action on a four-dimensional Euclidean manifold $M_4$ reads
\begin{equation}
\label{eq_QED action}
    S_{\mathrm{QED}} = \int d^4x \sqrt{g}\, \Big(\frac{1}{4e^2}F_{\mu\nu}F^{\mu\nu}+\bar\Psi (\slashed{\nabla}_{M_4}-i\gamma^\mu A_\mu) \Psi\Big)~,
\end{equation}
where $A=A_\mu dx^\mu$ is a dynamical $U(1)$ gauge field with $F=dA$ its field strength 2-form, and $e>0$ denotes the gauge coupling. As in Section~\ref{sec_free theory}, we work in flat space, $M_4=\mathbb{R}^4$, and take the codimension-2 defect to be supported on a plane $\mathbb{R}^2\subset\mathbb{R}^4$.

It is instructive to first review the gauge sector of~\eqref{eq_QED action} on its own, in particular the surface defects it admits; see also~\cite{Bianchi:2021snj, Herzog:2022jqv, Fraser-Taliente:2024lea}. More generally, we consider the free Maxwell theory with a topological term parametrized by the electromagnetic angle $\tilde \theta\sim \tilde \theta+2\pi$~:
\begin{equation}
\label{eq_free Maxwell action}
    S_{\mathrm{Maxwell}}=\frac{1}{4e^2}\int d^4x \sqrt{g}\, F_{\mu\nu}F^{\mu\nu}+\frac{i\tilde \theta}{8\pi^2}\int_{M_4} F\wedge F~.
\end{equation}
This theory has electric and magnetic 1-form global symmetries $U(1)_{\mathrm{e}}\times U(1)_{\mathrm{m}}$, with the conserved currents
\begin{equation}
\begin{aligned}
    U(1)_{\mathrm{e}}~:&~~J_{\mathrm{e}}=-\frac{1}{e^2}F+\frac{\tilde \theta}{4\pi^2}\star F~;\\
    U(1)_{\mathrm{m}}~:&~~J_{\mathrm{m}}=-\frac{1}{2\pi}\star F~.
\end{aligned}
\end{equation}
The 1-form symmetry charges enclosed by an oriented 2-cycle $M_2\subset M_4$ are given by
\begin{equation}
    Q_{\mathrm e}=\int _{M_2}\star J_{\mathrm e}\in \mathbb{Z}~,~~\text{and}~~Q_{\mathrm m}=\int _{M_2}\star J_{\mathrm m}\in \mathbb{Z}~.
\end{equation}
Integrality of the magnetic charge $Q_{\mathrm m}$ is also known as the Dirac quantization condition.

In the free Maxwell theory~\eqref{eq_free Maxwell action}, Gukov--Witten surface defects~\cite{Gukov:2006jk, Bianchi:2021snj} are defined as deformations of the trivial defect on $M_2$ by the defect action
\begin{equation}
\label{eq_GW defect}
    S_{\mathrm{defect}}=2\pi i\int _{M_2} \Big(\upeta \star J_{\mathrm e}+\tilde \upeta \star J_{\mathrm m}\Big)~,
\end{equation}
where $\upeta\sim \upeta+1$ and $\tilde \upeta \sim \tilde \upeta+1$. Both deformations are exactly marginal, giving rise to a $T^2$ conformal manifold with the Zamolodchikov metric 
\begin{equation}
    (ds)^2
    = \frac{4}{e^2}(d\upeta)^2
    + \frac{e^2}{\pi^2}
      \Big(d\tilde{\upeta}
            - \frac{\tilde{\theta}}{2\pi}\,d\upeta\Big)^2~.
\end{equation}
From the 2d defect viewpoint, this $T^2$ is the orbit of the trivial defect under the $(-1)$-form symmetries \cite{Aloni:2024jpb}. The Gukov--Witten surface defects \eqref{eq_GW defect} are topological; they are invisible to local operators but can be detected by Wilson and 't~Hooft loops that link them. For loops on an oriented 1-cycle $M_1$ whose linking number with $M_2$ is $+1$, we find the expectation values
\begin{equation}
\label{eq_upeta holonomy}
    \left \langle \exp{\Big(i\oint_{M_1} A\Big)}\right\rangle=e^{2\pi i\upeta}~,~~\mathrm{and}~~\left \langle \exp{\Big(i\oint_{M_1} \tilde A\Big)}\right\rangle=e^{2\pi i\tilde \upeta}~,
\end{equation}
where $\tilde A$ is the dual $U(1)$ gauge field, with $d\tilde A= -2\pi \star J_{\mathrm{e}}$.

In QED, the electric symmetry $U(1)_{\mathrm{e}}$ is explicitly broken by the Dirac fermion, while the magnetic symmetry $U(1)_{\mathrm{m}}$ remains preserved. We assume that the twist defects preserve $U(1)_{\mathrm{m}}$ as well, i.e., that no dynamical magnetic monopoles are localized on the defect. Under this assumption, the $\tilde{\upeta}$-deformation remains exactly marginal and moves the twist defects along an orbit of the magnetic $(-1)$-form symmetry. Equivalently, turning on $\tilde{\upeta}$ stacks a 2d topological defect onto the twist defect. Since this leaves the local dynamics unchanged, we set $\tilde{\upeta}=0$ in what follows. The $\upeta$-deformation, on the other hand, can trigger non-trivial defect RG flows, as we will discuss in Section~\ref{sec_chiral twist defects in QED}.

The electromagnetic angle $\tilde \theta$ can be removed by a field redefinition of the Dirac fermion in QED, so we have omitted the topological term from the action~\eqref{eq_QED action}. For planar defects embedded in $\mathbb R^4$ with the metric \eqref{eq_R4 metric}, we define the defect operator $ \hat{B}$ and the corresponding deformation by
\begin{equation}
\label{eq_defect mag field}
    \hat{B}(z,\bar z)\equiv \frac{1}{e^2}\lim_{\rho\to 0^+} \rho^{-1} F_{\rho \theta}(z,\bar z, \rho,\theta)~,~~S_{\mathrm{defect}}=-2\pi \upeta\int dz d \bar z \, \hat B~.
\end{equation}
In Lorentzian signature, with the surface defect extended along the time direction, $\hat{B}$ is the magnetic field component along the spatial direction of the defect.

\subsection{Non-invertible chiral symmetry}

Following~\cite{Choi:2022jqy, Cordova:2022ieu}, we now review the non-invertible chiral symmetry of massless QED and discuss the kinematics of the associated twist defects. Although the axial global symmetry $U(1)_{\mathrm{a}}$ of the free Dirac fermion remains a classical symmetry of the action \eqref{eq_QED action}, it is broken by the Adler--Bell--Jackiw anomaly \cite{Adler:1969gk, Bell:1969ts} at the quantum level. With the dynamical $U(1)$ gauge field, the conservation equation for the axial current $J_{\mathrm{a}}$ is modified to
\begin{equation}
\label{eq_ABJ anomaly}
    d \star J_{\mathrm{a}}=\frac{1}{4\pi^2}F\wedge F~.
\end{equation}
The conserved-current multiplet of the free theory recombines with $F\wedge F$ into a long multiplet. At two loops, the axial current $J_{\mathrm{a}}$ acquires an anomalous dimension~\cite{Adler:1969gk}~:
\begin{equation}
\label{eq_axial analmous dim}
    \Delta(J_{\mathrm a;\,\mu})=3+\frac{3e^4}{32\pi^4}+O(e^6)~.
\end{equation}

Since $F\wedge F=d(A\wedge dA)$ locally, we can naively generalize the $U(1)_{\mathrm a}$ symmetry operator~\eqref{eq_topo operator} on a 3-manifold $M_3$ to
\begin{equation}
\label{eq_naive topo op}
    ``~D_{\alpha}=\exp \Big[ \int_{M_3} \Big(2\pi i \alpha\star J_{\mathrm{a}} -\frac{i \alpha}{2\pi}A\wedge dA\Big)\Big]~"~.
\end{equation}
The Chern-Simons level in \eqref{eq_naive topo op} is generally not an integer, so the naive operator is not gauge invariant. We define the non-invertible chiral symmetry operator for rational values of $\alpha$ :
\begin{equation}
    \alpha=\frac{q}{2N}\in \mathbb{Q}~,~\mathrm{with}~q,N\in \mathbb N^+~,~q<N~,~\mathrm{and}~\gcd(q,N)=1~.
\end{equation}
The gauge-invariant topological operator in massless QED takes the form \footnote{Refs.~\cite{Cordova:2022ieu, Choi:2022jqy} use the notation $\mathcal{D}_{\frac{q}{N}}$ for our $D_{\frac{q}{2N}}$. We adopt the convention in \eqref{eq_noninvert topo op} to make its relation to \eqref{eq_topo operator} more explicit.}
\begin{equation}
\label{eq_noninvert topo op}
    D_{\frac{q}{2N}}=\exp \Big[  \int_{M_3} \Big(\frac{q \pi i}{N}\star J_{\mathrm{a}} +\mathcal{A}^{N,q}[dA/N]\Big)\Big]~,
\end{equation}
where $\mathcal{A}^{N,q}$ is the minimal 3-dimensional TQFT that has a $\mathbb{Z}_N$ 1-form symmetry with an 't Hooft anomaly labeled by $q$~\cite{Hsin:2018vcg}. The TQFT $\mathcal{A}^{N,q}$ couples to the 2-form field strength $dA/N$. For example,
\begin{equation}
    \mathcal{A}^{N,1}[dA/N]=\frac{iN}{4\pi}\,a\wedge da+\frac{i}{2\pi}\,a\wedge dA~,
\end{equation}
where $a$ is a dynamical $U(1)$ gauge field supported on $M_3$.

On a closed 3-manifold $M_3$, the topological operator \eqref{eq_noninvert topo op} remains invariant under charge conjugation \eqref{eq_charge conj symm}~:
\begin{equation}
    \mathcal{C}~:~~D_{\frac{q}{2N}} \to D_{\frac{q}{2N}}~.
\end{equation}
Euclidean time reversal \eqref{eq_time reversal symm} maps the topological operator to its orientation reversal,
\begin{equation}
\label{eq_orientation reverse}
    \mathcal{T}~:~~D_{\frac{q}{2N}} \to (D_{\frac{q}{2N}})^\dagger=\exp \Big[ -\int_{M_3} \Big(\frac{q \pi i}{N}\star J_{\mathrm{a}} +\mathcal{A}^{N,q}[dA/N]\Big)\Big]~.
\end{equation}
For invertible symmetries implemented by unitary operators, such as $U_{\alpha}$ in~\eqref{eq_topo operator}, the Hermitian conjugate is the inverse, $U_{\alpha}\times (U_\alpha)^\dagger=1$.  In contrast, fusing the operator \eqref{eq_noninvert topo op} with its Hermitian conjugate gives
\begin{equation}
\label{eq_noninvert fusion rule}
    D_{\frac{q}{2N}}\times (D_{\frac{q}{2N}})^\dagger=\exp{\Big[\frac{i}{4\pi}\int_{M_3}
        \Big( N a\wedge da - N\bar a\wedge d\bar a
              + 2(a-\bar a)\wedge dA \Big)\Big]}~,
\end{equation}
where $a$ and $\Bar{a}$ are dynamical $U(1)$ gauge fields supported on $M_3$. The right-hand side of \eqref{eq_noninvert fusion rule} reduces to the identity operator for $N=1$, while it is identified as the condensation defect \cite{Gaiotto:2019xmp, Roumpedakis:2022aik} for $N>1$.

When supported on a manifold $M_3$ with boundary, the TQFT $\mathcal{A}^{N,q}$ gives rise to chiral edge modes localized on the boundary $\partial M_3$. The gravitational Chern--Simons term on the worldvolume of the topological operator \eqref{eq_noninvert topo op} receives two contributions \cite{DelZotto:2026mni}:
\begin{equation}
\label{eq_noninvert grav}
    S_{\mathrm{grav}}=\frac{i}{96\pi}
    \Big(\frac{q}{N}-c^{N,q}\Big)\int_{M_3}\tr{
    \omega\wedge d\omega+\frac{2}{3}\omega\wedge \omega \wedge \omega}~,
\end{equation}
where $c^{N,q}$ denotes the chiral central charge of $\mathcal{A}^{N,q}$. Recall from Section~\ref{sec_free theory} that, for a given monodromy $\exp(2\pi i \alpha  \gamma_5)$, the integer part of the gravitational anomaly suffers from an ambiguity due to stacking with the invertible TQFTs $U(1)_{\pm 1}$. In what follows, we stack copies of $U(1)_{\pm 1}$ onto the topological operator \eqref{eq_noninvert topo op} so that the $c^{N,q}$ term in \eqref{eq_noninvert grav} is cancelled and the total gravitational anomaly $k_{\mathrm{g}}$ satisfies $|k_{\mathrm{g}}|\leq 1$.

Note that cancelling the gravitational anomaly of $\mathcal{A}^{N,q}$ with copies of $U(1)_{\pm 1}$ does not imply that we can gap out its chiral edge modes. The resulting TQFT admits a gapped boundary if and only if $\mathcal{A}^{N,q}$ has a fermionic Lagrangian subgroup \cite{Levin:2013gaa, Barkeshli:2013jaa}, i.e., a subgroup of anyons with trivial mutual braiding. Such a subgroup exists when $N$ is a perfect square:
\begin{equation}
    N=n^2~,~~\mathrm{with}~~n\in \mathbb{N}^+~,
\end{equation}
which we assume from now on. The parameters $\alpha = \frac{q}{2n^2}$ form a dense subset of $[0,\frac{1}{2}]$. The twist defects bounding the topological operators \eqref{eq_noninvert topo op} therefore realize the monodromy condition \eqref{eq_monodromy condition} for $\alpha$ arbitrarily close to any value in $[0,\frac{1}{2}]$, whereas their orientation reversals realize other monodromies.

\subsection{Separation of scales}

Massless QED is not conformal. As one of the early results of quantum field theory, the beta function of the gauge coupling is given by \cite{Gell-Mann:1954yli}~:
\begin{equation}
    -\upbeta(e^2)=-\frac{e^4}{6\pi^2}-\frac{e^6}{32\pi^4}+O(e^8)~.
\end{equation}
At energy scales far below the Landau pole $\Lambda_{\mathrm{L}}$, $e\ll 1$ and the RG flow becomes logarithmic.\footnote{In nature, the gauge coupling $e$ stops running at scales below the electron mass ($\approx 0.511~\mathrm{MeV}$) and takes the value $e^2/4\pi \approx 1/137$.} We assume that the characteristic scale of the twist defect, denoted by $\upmu$, satisfies
\begin{equation}
    \upmu \ll \Lambda_{\mathrm{L}}~.
\end{equation}
With this separation of scales, the defect RG flows decouple from the running of the gauge coupling $e$ at one loop; see \cite{Aharony:2022ntz, Aharony:2023amq} for a similar treatment of line defects in QED. In Section \ref{sec_chiral twist defects in QED}, we treat the gauge coupling $e$ as a constant perturbative parameter and search for fixed points of the twist defect RG flows. This approximation is valid as long as the range of scales $\delta\ln\upmu$ spanned by the defect RG flows satisfies
\begin{equation}
    \left|\delta\ln\upmu\right|\ll \ln\frac{\Lambda_{\mathrm{L}}}{\upmu}\sim\frac{6\pi^2}{e^2}~,
\end{equation}
a window of scales that is exponentially large in $e^{-2}$ for $e\ll 1$.

\section{Chiral twist defects in massless QED}
\label{sec_chiral twist defects in QED}

We now turn to the dynamics of chiral twist defects in massless QED. These codimension-2 defects arise as the boundaries of the non-invertible chiral symmetry operator \eqref{eq_noninvert topo op} stacked with copies of the invertible TQFT $U(1)_{\pm 1}$. We consider flat Euclidean space $\mathbb{R}^4$ with the metric \eqref{eq_R4 metric} and let the non-invertible chiral symmetry operator end on the 2d surface at $\rho=0$. In the presence of this operator, the equations of motion imply that the Dirac field $\Psi$ obeys the monodromy condition \eqref{eq_monodromy condition} with $\alpha=\frac{q}{2n^2}$, whereas the field strength $F$ remains single-valued around the defect:
\begin{equation}
F(z, \bar{z},\rho,\theta+2\pi)=F(z, \bar{z},\rho,\theta)~.
\end{equation}

We gap out the edge modes of the TQFT $\mathcal{A}^{n^2,q}$ and focus on the chiral twist defects whose gravitational anomaly satisfies $|k_{\mathrm{g}}|\leq 1$. We define the \emph{stable} and \emph{paired} twist defects in massless QED by their counterparts in the free Dirac fermion theory, with perturbative corrections in the gauge coupling $e\ll 1$. For every monodromy $\exp{(2\pi i  \alpha \gamma_5)}$, it follows from the gravitational anomaly inflow action \eqref{eq_noninvert grav} that
\begin{equation}
\begin{aligned}
    \text{stable twist defect}~:&~~k_{\mathrm{g}}=2\alpha~,&&\text{for}~-\frac{1}{2}\leq \alpha \leq \frac{1}{2}~;\\
    \text{paired twist defect}~:&~~k_{\mathrm{g}}=2\alpha-1~,&&\text{for}~0< \alpha <1~.
\end{aligned}
\end{equation}
Here, the stable twist defects in the range $-\frac{1}{2}\leq \alpha <0$ and the paired twist defects in the range $\frac{1}{2}<\alpha <1$ arise as boundaries of the orientation-reversed operator in \eqref{eq_orientation reverse}.

\subsection{Stable twist defects}
\label{sec_QED stable twist defect}

Recall that, in the free Dirac fermion theory, all Lorentz-invariant operators on the stable twist defects other than the identity have scaling dimension $\Delta\geq 3$ and are therefore strongly irrelevant. In the presence of the dynamical $U(1)$ gauge field, the defect magnetic field $\hat{B}$ in \eqref{eq_defect mag field} introduces a nearly marginal coupling $\upeta$. The $\upeta$-deformation triggers defect RG flows in massless QED, which we investigate below.

For convenience, we focus on the stable twist defects with $\alpha\geq 0$, while the range $\alpha \leq 0$ is obtained by the Euclidean time reversal $\mathcal{T}:\alpha\to -\alpha$. As we will see shortly, it is also interesting to extend the defects to the range $0\leq \alpha <1$ by analytic continuation.

The $\upeta$-deformation induces the holonomy \eqref{eq_upeta holonomy} and shifts the scaling dimensions of the defect operators in the fermion sector. For stable twist defects with $0\leq\alpha<1$, normalizability of the spinor modes requires that
\begin{equation}
\label{eq_tree unitary bound}
    |\upeta|< 1-\alpha~.
\end{equation}
When $|\upeta|=1-\alpha$, we find defect operators whose scaling dimensions saturate the unitarity bound, signaling a decoupled sector localized on the defect.

The beta function associated with the $\upeta$-deformation is computed in Appendix~\ref{sec_defect RG flow}; we quote the result here:
\begin{equation}
    -\upbeta(\upeta)=-\frac{e^2}{6\pi^2}\upeta\big( 1-3 \alpha^2-\upeta^2\big)+O(e^4)~.
\end{equation}
The RG flow on the stable twist defects admits the $\mathcal{C}$-symmetric fixed point
\begin{equation}
\label{eq_Csymmetric fixed point}
    \upeta_{\mathrm{fixed}}=0~,
\end{equation}
at which the defect magnetic field has scaling dimension
\begin{equation}
\label{eq_stable mag op dim}
    \Delta(\hat B)=2+\frac{e^2}{6\pi^2}(1-3\alpha^2)+O(e^4)~.
\end{equation}
The electromagnetic interaction thus makes the operator $\hat{B}$ irrelevant for the stable twist defects with $0\leq \alpha \leq \frac{1}{2}$, and for those with $-\frac{1}{2}\leq \alpha \leq 0$ by time reversal $\mathcal{T}$. We conclude that charge conjugation $\mathcal{C}$ emerges as an IR symmetry of the stable twist defects.

\begin{figure}[htb]
    \centering
  \includegraphics[width=0.55\linewidth]{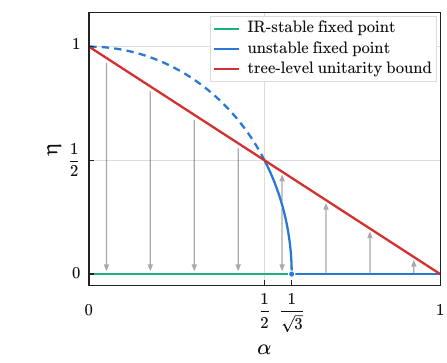}
    \caption{RG flows of $\upeta$ on the stable twist defects for $0\leq\alpha<1$. We have used the tree-level result \eqref{eq_tree unitary bound} for the normalizability condition (red line) and the 1-loop result \eqref{eq_Cbreaking fixed points} for the fixed-point merger (blue point); both receive corrections at $O(e^2)$. The RG flows for $\upeta<0$ follow from charge conjugation $\mathcal{C}:\upeta\to-\upeta$.}
    \label{pic_stable phase}
\end{figure}

On the analytically continued branch, the stable twist defects admit another pair of unitary fixed points
\begin{equation}
\label{eq_Cbreaking fixed points}
    \upeta_{\mathrm{fixed}}=\pm \sqrt{1-3\alpha^2}+O(e^2)~,~~\mathrm{for}~\frac{1}{2}<\alpha <\frac{1}{\sqrt{3}}~.
\end{equation}
At these fixed points, the defect magnetic field has scaling dimension
\begin{equation}
    \Delta(\hat B)=2-\frac{e^2}{3\pi^2}(1-3\alpha^2)+O(e^4)~.
\end{equation}
The two IR-unstable fixed points \eqref{eq_Cbreaking fixed points} map to each other under charge conjugation $\mathcal{C}$. When $\alpha\approx \frac{1}{\sqrt{3}}$, they merge with the $\mathcal{C}$-symmetric fixed point \eqref{eq_Csymmetric fixed point} and destabilize it against the $\upeta$-deformation for $\alpha\gtrsim\frac{1}{\sqrt{3}}$; see Figure \ref{pic_stable phase} for the defect phase diagram.

In massless QED, the vacuum expectation values induced by the stable twist defects receive corrections from the electromagnetic interaction; we compute these corrections at one loop in Appendix~\ref{sec_defect 1pt funct}.

As noted in \eqref{eq_ABJ anomaly}, the local conservation of the axial current $J_{\mathrm{a}}$ is violated by the ABJ anomaly. Nevertheless, the 1-point function of its radial component, $\langle J_{\mathrm{a};\,\rho}\rangle$, remains identically zero in the presence of the stable twist defects. To see this, consider the reflection
\begin{equation}
\label{eq_spatial reflect symm}
    \mathcal{R}~:~~(\gamma_z,\gamma_{\bar z},\gamma_\rho,\gamma_\theta)
    \to 
    (\gamma_z,\gamma_{\bar z},\gamma_\rho,-\gamma_\theta)~,~~\mathrm{s.t.}~~J_{\mathrm{a}}\to -r^*J_{\mathrm{a}}~,
\end{equation}
where  $r^*$ denotes the pullback by
$r:(z,\bar z,\rho,\theta)\mapsto(z,\bar z,\rho,-\theta)$. The stable twist defects are invariant under the reflection $\mathcal{R}$, under which $J_{\mathrm{a};\,\rho}$ is odd and $J_{\mathrm{a};\,\theta}$ is even. We therefore obtain
\begin{equation}
\label{eq_Ja form}
   \langle J_{\mathrm{a}}\rangle=
    C_{J_{\mathrm{a}}}\,\frac{d\theta}{\rho^{\Delta(J_{\mathrm{a};\,\mu})-1}}~,
\end{equation}
where $\Delta(J_{\mathrm{a};\,\mu})$ is given in \eqref{eq_axial analmous dim}. The vacuum expectation value at the fixed point \eqref{eq_Csymmetric fixed point}, as detailed in Appendix \ref{sec_defect 1pt funct}, is given by
\begin{equation}
    C_{J_{\mathrm{a}}}^{\mathrm{stable}}=\frac{\alpha-\alpha^{3}}{3\pi^{2}}+\frac{\alpha+2\alpha^3}{16\pi^4}e^2+O(e^4)~.
\end{equation}
Our analysis also applies to the vacuum expectation value of the stress-energy tensor, whose components are given by \eqref{eq_vev CTCE}. We find that the trace vanishes at one loop:
\begin{equation}
    C_{T}^{\mathrm{stable}}=O(e^4)~,
\end{equation}
while the vacuum energy density in the presence of the stable twist defects reads
\begin{equation}
    C_{E}^{\mathrm{stable}}=\frac{\alpha^2-\alpha^4}{12\pi^2}+\frac{2\alpha^2+3\alpha^4}{96\pi^4}e^2+O(e^4)~.
\end{equation}

\subsection{Paired twist defects}
\label{sec_QED paired twist defect}

Unlike the stable twist defects, the paired twist defects in the free Dirac fermion theory support the defect conformal manifolds given in \eqref{eq_conformal manifold S2} and shown in Figure~\ref{pic_cm symm}. It is natural to ask whether these conformal manifolds persist in massless QED. In this section, we explore the defect RG flows on the paired twist defects and identify their fixed points.

The nearly marginal couplings on the paired twist defects include $0\leq \uptheta\leq \pi$ and $\upphi \sim \upphi+2\pi$ from the fermionic sector and $\upeta$ from the photon sector. We first consider the generic case $0<\uptheta<\pi$, in which the defects break the non-invertible chiral symmetry. In this regime, normalizability of both spinor modes at tree level
requires that
\begin{equation}
\label{eq_paired defect eta bound}
    |\upeta|<\min(\alpha,1-\alpha)~,~~\mathrm{for}~0< \alpha< 1~.
\end{equation}
In the free-theory limit, the $\upeta$-deformation induces the holonomy \eqref{eq_upeta holonomy}, leading to decoupled defect sectors when $|\upeta|=\min(\alpha,1-\alpha)$. At $\alpha=0$ ($\alpha=1$), the paired twist defect in the free Dirac fermion theory by itself factorizes into a trivial defect plus a right-handed (left-handed) 2d Weyl fermion. The constraint \eqref{eq_paired defect eta bound} thus becomes stringent at both ends.

We compute the beta functions for the defect couplings $\uptheta$, $\upphi$, and $\upeta$ in Appendix \ref{sec_defect RG flow}. In particular, we explicitly show that 1-loop corrections do not renormalize $\upphi$ for $0<\uptheta<\pi$. This statement can be strengthened by noting that, for $\alpha\neq \frac{1}{2}$, the defect operator $\hat{\mathcal{O}}_{\upphi}$ associated with $\upphi$ is the tilt operator for the transverse rotation symmetry \cite{Agmon:2020pde, Kravchuk:2024qoh}:
\begin{equation}
\label{eq_rotation tilt}
    \nabla^\mu T_{\mu\theta}=(2\alpha-1)\,\delta_{M_2}(\rho)\,\hat{\mathcal{O}}_{\upphi}~.
\end{equation}
Here, $\delta_{M_2}(\rho)$ is the Dirac delta function in the $(\rho,\theta)$-plane. Since the stress-energy tensor $T_{\mu\nu}$ has a protected scaling dimension $\Delta=4$, the Ward identity \eqref{eq_rotation tilt} implies that
\begin{equation}
\label{eq_tilt op dim}
    \Delta(\hat{\mathcal{O}}_{\upphi})=2~,~\mathrm{for}~0<\uptheta<\pi~.
\end{equation}

\begin{figure}[htb]
    \centering
  \includegraphics[width=0.75\linewidth]{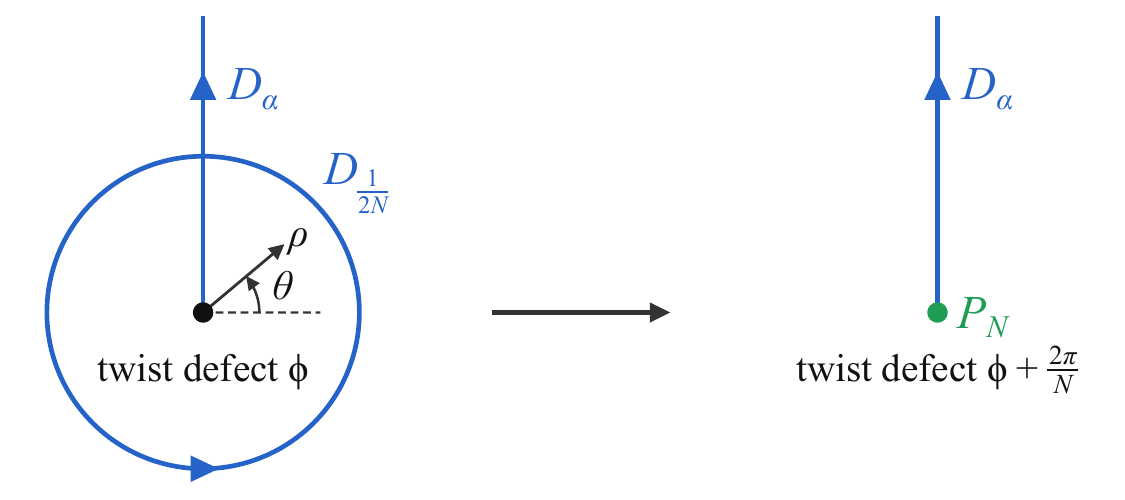}
    \caption{Fusing a non-invertible chiral symmetry operator with the paired twist defect. The topological operators $D_{\alpha}, D_{1/2N}$, and the twist defect extend along the $z$ and $\bar{z}$ directions, transverse to the $(\rho,\theta)$-plane shown in the figure.}
    \label{pic_defect fusion}
\end{figure}

When $\alpha=\frac{1}{2}$, the scaling dimension $\Delta(\hat{\mathcal{O}}_{\upphi})$ is protected neither by global symmetry currents nor by the stress-energy tensor. We note that breaking the non-invertible chiral symmetry on a conformal defect does not necessarily give rise to a tilt operator; see, e.g., \cite{vanBeest:2023dbu}. The non-renormalization argument is more subtle in this case: we fuse the paired twist defect with the non-invertible chiral symmetry operator $D_{1/2N}$, as in Figure~\ref{pic_defect fusion}. This fusion shifts $\upphi \to \upphi+\frac{2\pi}{N}$ and produces a projector $P_N$ on the twist defect plane $M_2$~:
\begin{equation}
\label{eq_projector}
   P_{N}\equiv \frac{1}{N}\sum_{k=1}^N\exp\Big(\frac{ik}{N}\int_{M_2}F\Big)~.
\end{equation}
Taking the integer $N\to \infty$ makes the shift in $\upphi$ infinitesimal, while $P_N$ effectively projects onto field configurations with zero magnetic flux. We assume that the paired twist defect satisfies the global condition~\footnote{For twist defects satisfying $\int_{M_2} F \in 2\pi N\mathbb{Z}$, the non-invertible chiral symmetry guarantees that a continuous beta function $\upbeta(\upphi)$ has at least $2N$ distinct zeros.}
\begin{equation}
\label{eq_marginal condition}
    \int_{M_2}F=0~,
\end{equation}
so that $P_N$ acts as the identity. In Lorentzian signature, where the twist defect extends in time, this condition is satisfied in the absence of magnetic monopoles and provided that the field strength decays sufficiently rapidly at infinity. Since the beta function $\upbeta(\upphi)$ is determined by local dynamics, it is invariant under the infinitesimal shift of $\upphi$, provided the fused defect exists. Under the assumption \eqref{eq_marginal condition}, we conclude that $\upbeta(\upphi)=0$ and that the scaling dimension \eqref{eq_tilt op dim} is exact to all loop orders, including at $\alpha=\frac{1}{2}$.

\begin{figure}[htb]
  \centering
  \begin{subfigure}[t]{0.48\textwidth}
    \vspace{0pt}
    \includegraphics[width=\linewidth]{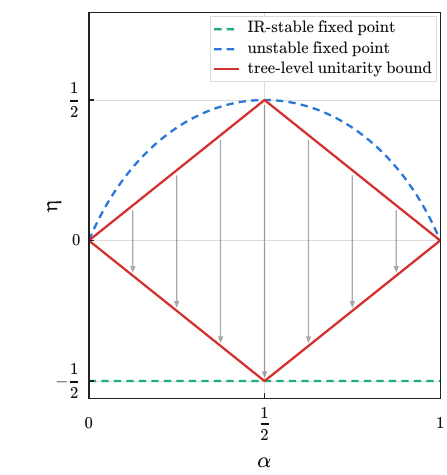}
  \end{subfigure}
  \begin{subfigure}[t]{0.5\textwidth}
    \vspace{0.07\linewidth}
    \includegraphics[width=\linewidth]{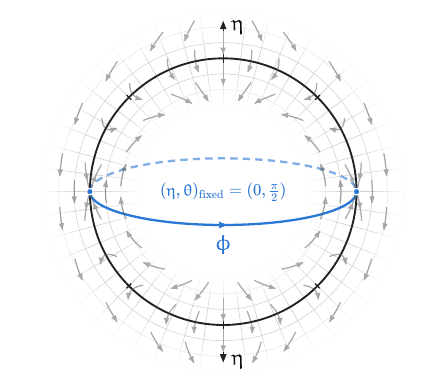}
  \end{subfigure}
  \caption{RG flows on the paired twist defect. Left: flows of the defect coupling $\upeta$ in the regime $0<\uptheta\ll 1$; the red line marks the tree-level normalizability condition \eqref{eq_paired defect eta bound}. Right: flows of the defect couplings $\upeta$ and $\uptheta$ in the regime $|\upeta|\ll 1$.}
  \label{pic_paired defect RG}
\end{figure}

We now turn to the defect couplings $\uptheta$ and $\upeta$. Interestingly, they are associated with non-trivial RG flows already at tree level:
\begin{equation}
    -\upbeta(\uptheta)=2\upeta \sin{\uptheta}+O(e^2)~.
\end{equation}
Therefore, perturbative fixed points are allowed only when either $\sin{\uptheta}\ll 1$ or $|\upeta|\ll1$. In the free Dirac fermion theory, the regime $\sin{\uptheta}\ll 1$ lies near the two poles of the $S^2$ defect conformal manifold, which are exchanged under charge conjugation $\mathcal{C}$. Expanding around the pole at $\uptheta=0$, we find 
\begin{equation}
\label{eq_paired beta functions theta0}
\begin{aligned}
    -\upbeta(\uptheta)={}&2\upeta \sin{\uptheta}+O(e^2\uptheta,\,e^4)~;\\
    -\upbeta(\upeta)={}&\frac{e^2}{12\pi^2}(1+2\upeta)\Big(\upeta(1+\upeta)-3\alpha(1-\alpha)\Big)+O(e^2\uptheta^2,\,e^4)~.
\end{aligned}
\end{equation}
Within the range \eqref{eq_paired defect eta bound}, the defect coupling $\upeta$ keeps decreasing toward the IR; see Figure~\ref{pic_paired defect RG}. 

In the other regime $|\upeta|\ll 1$, we find 
\begin{equation}
\begin{aligned}
    -\upbeta(\uptheta)&=2\upeta \sin{\uptheta}+\frac{e^2}{8\pi^2}
       \Big(H_{\alpha}^{(1)}+H_{1-\alpha}^{(1)}-1\Big)\sin(2\uptheta)+O(e^2\upeta,\,e^4)~;\\
    -\upbeta(\upeta)&=-\frac{e^2}{4\pi^2}\alpha(1-\alpha)\cos\uptheta+O(e^2\upeta,\,e^4)~,
\end{aligned}
\end{equation}
where $H_{\alpha}^{(n)}$ denotes the analytically continued harmonic number of order $n$. The $\mathcal{C}$-symmetric fixed points are given by
\begin{equation}
\label{eq_paired fixed pts}
    (\upeta, \uptheta)_{\mathrm{fixed}}=(0,\frac{\pi}{2})~,
\end{equation}
while $\upphi$ parametrizes an $S^1$ defect conformal manifold; see Figure~\ref{pic_paired defect RG}. At the fixed points \eqref{eq_paired fixed pts}, the defect operator $\hat{\mathcal{O}}_{\uptheta}$ associated with the coupling $\uptheta$ mixes with the magnetic field operator $\hat{B}$. They combine into the scaling operators
\begin{equation}
    \hat{\mathcal{O}}_{\pm}\equiv \hat{\mathcal{O}}_{\uptheta}\pm \sqrt{\frac{\alpha(1-\alpha)}{2}}e\hat{B}+O(e^2)~,
\end{equation}
with the corresponding dimensions
\begin{equation}
\label{eq_paired mag op dim}
    \Delta( \hat{\mathcal{O}}_{\pm})=2\pm \sqrt{2\alpha (1-\alpha)}\frac{e}{2\pi}+O(e^2)~.
\end{equation}
Both defect operators $\hat{\mathcal{O}}_{\pm}$ are odd under charge conjugation $\mathcal{C}$. Note that the relevant operator $\hat{\mathcal{O}}_{-}$ destabilizes the $S^1$ defect conformal manifold \eqref{eq_paired fixed pts} unless $\mathcal{C}$ is a UV symmetry of the paired twist defect.

When $\uptheta=0$ or $\pi$, the left- and right-handed Weyl fermions decouple, and the normalizability condition \eqref{eq_paired defect eta bound} is relaxed to
\begin{equation}
\begin{aligned}
    \left|\upeta+\frac{1}{2}\right| < \min(\alpha,1-\alpha)+\frac{1}{2}~, &&\mathrm{for}~0< \alpha< 1~,~~\uptheta=0~;\\
    \left|\upeta-\frac{1}{2}\right|< \min(\alpha,1-\alpha)+\frac{1}{2}~, &&\mathrm{for}~0< \alpha< 1~,~~\uptheta=\pi~.
\end{aligned}
\end{equation}
At $\uptheta=0$, the defect RG flow preserves the non-invertible chiral symmetry. From \eqref{eq_paired beta functions theta0}, we find that the defect coupling flows to the IR-stable fixed point with $\upeta_{\mathrm{fixed}}=-\frac{1}{2}$. The twist defect at this fixed point has monodromy $-\exp(2\pi i\alpha\gamma_5)$ and gravitational anomaly $k_{\mathrm{g}}=2\alpha-1$; we identify it with the stable twist defect labeled by $\alpha-\frac{1}{2}$. 

More generally, we conjecture that each paired twist defect deformed by $\hat{\mathcal{O}}_-$ flows to the stable twist defect with the same gravitational anomaly; their monodromies differ by a factor of $-1$, which is an element of the $U(1)_{\mathrm{v}}$ gauge group. Since the Weyl anomaly $b$ decreases under defect RG flows triggered by local deformations, this conjecture requires $b_{\mathrm{paired}}>b_{\mathrm{stable}}$ for paired and stable twist defects with the same $k_{\mathrm{g}}$. This inequality indeed holds in the free Dirac fermion theory; see Figure~\ref{pic_bkg}. At $\alpha=\frac{1}{2}$, the gravitational anomaly of the paired twist defect vanishes, so we expect the defect to be screened in the absence of a UV-exact charge conjugation symmetry.

Finally, we consider the vacuum expectation values induced by the paired twist defects at the fixed points \eqref{eq_paired fixed pts}. When $\alpha \neq \frac{1}{2}$, each point on the defect conformal manifold parametrized by $\upphi$ breaks the transverse rotation symmetry, so the vacuum expectation values could a priori depend on the angle $\theta$ around the defect. We now argue that such dependence is ruled out to all loop orders, provided that the global condition \eqref{eq_marginal condition} holds.

Let us fuse the non-invertible chiral symmetry operator $D_{1/2N}$ with the twist defect, as shown in Figure~\ref{pic_defect fusion}, and combine this fusion with the transverse rotation
\begin{equation}
\label{eq_discrete rotation}
    \theta \to \theta+\frac{2\pi }{N(1-2\alpha)}~.
\end{equation}
Provided that the projector \eqref{eq_projector} acts as the identity on the paired twist defect, this combined operation leaves all the defect couplings unchanged and hence defines a residual discrete symmetry of the defect. In particular, the axial current and the stress-energy tensor are both neutral under the non-invertible chiral symmetry, so the combined operation acts on them as a discrete rotation. Taking $N\to \infty$, we find that their vacuum expectation values are invariant under arbitrarily small rotations and must therefore be independent of the $\theta$-coordinate. Moreover, each paired twist defect preserves a spatial reflection symmetry, obtained by combining \eqref{eq_spatial reflect symm} with the operation in \eqref{eq_discrete rotation}. The 1-point function of the axial current $J_{\mathrm{a}}$ thus takes the form \eqref{eq_Ja form}, with a vanishing radial component.

This is indeed what we find at one loop. For the axial current, we obtain 
\begin{equation}
\mathtoolsset{multlined-width=0.9\displaywidth}
\begin{multlined}
C_{J_{\mathrm{a}}}^{\mathrm{paired}}=\frac{\alpha-\alpha^2}{3\pi^2}(\alpha-\frac{1}{2})+ \frac{e^2}{8\pi^4}\Big[(\alpha-\frac{1}{2})\Big(
        1-\alpha+\alpha^2+\frac{1}{2}H_\alpha^{(1)}+\frac{1}{2}H_{1-\alpha}^{(1)}\Big)\hfill\\
        + \frac{\alpha-\alpha^2}{4}\Big(
        H_\alpha^{(2)}-H_{1-\alpha}^{(2)}\Big)\Big]+O(e^4)~.
\end{multlined}
\end{equation}
See Appendix \ref{sec_defect 1pt funct} for details. We compute the vacuum expectation value of the stress-energy tensor using the same method. In particular, the trace vanishes for the paired twist defect 
\begin{equation}
    C_{T}^{\mathrm{paired}}=O(e^4)~,
\end{equation}
as in the case of the stable twist defect. The vacuum energy density induced by the paired twist defects at the fixed points \eqref{eq_paired fixed pts} is given by
\begin{equation}
\mathtoolsset{multlined-width=0.9\displaywidth}
\begin{multlined}
C_E^{\mathrm{paired}}= \frac{\alpha-\alpha^2}
          {12\pi^2}(\alpha^2-\alpha+1)+ \frac{e^2}{96\pi^4}\Big[3\alpha^4-6\alpha^3+8\alpha^2-5\alpha+2\hfill\\
          \hfill+(3\alpha^2-3\alpha+\frac{1}{2})\Big(H_\alpha^{(1)}+H_{1-\alpha}^{(1)}\Big)+(\alpha-\frac{1}{2})(\alpha-\alpha^2)
\Big(H_\alpha^{(2)}-H_{1-\alpha}^{(2)}\Big)\Big]+O(e^4)~.
\end{multlined}
\end{equation}
At $\alpha=\frac{1}{2}$, the vacuum energy density of the paired twist defect is slightly lower than that of the stable twist defect:
\begin{equation}
\left.\left(C_E^{\mathrm{stable}}-C_E^{\mathrm{paired}}\right)
\right|_{\alpha=\frac{1}{2}}
= \frac{e^2}{96\pi^4}(\frac{3}{4}-\ln 2) + O(e^4) >0~.
\end{equation}

\subsection{Discussion and open questions}

We conclude with several open questions.

\paragraph{Twist defects in QCD-like and pion models.} Non-invertible chiral symmetry operators analogous to \eqref{eq_noninvert topo op} can also be defined in (3+1)d QCD-like theories~\cite{Choi:2022jqy, Cordova:2022ieu}. For example, consider two massless color-triplet Dirac fermions with electric charges $+2/3$ and $-1/3$ coupled to $SU(3)\times U(1)$ gauge fields, a simplified model of quarks below the electroweak scale. In this model, the non-invertible chiral symmetry acts on the two fermions by opposite axial rotations. An immediate question concerns the dynamics of the associated chiral twist defects. Below the confinement scale, the non-invertible chiral symmetry acts on the neutral pion as a shift symmetry. It is then natural to ask whether the chiral twist defects survive as fractional vortex strings of the neutral pion in the deep IR.

\paragraph{What state does a twist defect create?} As mentioned in the introduction, a twist defect placed at a fixed time implements a partial symmetry transformation in space. It would be interesting to understand the image of specific states, such as the ground state, under such transformations. In the QCD-like model above, acting on a chosen ground state with a partial chiral transformation shifts the neutral pion field inside the transformed region relative to its exterior. In this case, the twist defect creates a domain wall. It would also be interesting to consider the analogous operator in massive QED, where the non-invertible chiral symmetry is explicitly broken.

\paragraph{Dynamical twist defects.} In this paper, we have treated twist defects as infinitely heavy objects. It is natural to consider defects with finite tension and to ask how their intrinsic dynamics change the physics. For an axion with a small explicit breaking of its shift symmetry, the tension of the axion string is regulated by the axion mass \cite{Preskill:1992ck}. Coupling such strings to QED then potentially provides a physical realization of dynamical chiral twist defects.

\acknowledgments

We thank Clay Córdova, Gabriel Cuomo, Diego García-Sepúlveda, Shu-Heng Shao, and Pok Man Tam for many helpful discussions. SZ is supported by a postdoctoral research fellowship from the Leinweber Institute for Theoretical Physics at the University of Chicago and by the Simons Collaboration on Global Categorical Symmetries.

\disclosure

We used ChatGPT-6.2 Astra (OpenAI) for computations and proofreading, and Claude Opus 5.5 (Anthropic) for producing figures and polishing the language.

\appendix 

\section{QED on $H^3 \times S^1$}
\label{sec_QED on H3xS1}

The physics of a codimension-2 planar defect embedded in $\mathbb{R}^4$ can be conveniently described by formulating the theory on $H^3 \times S^1$ \cite{Giombi:2021uae}. We take the radii of $H^3$ and $S^1$ to be $1$ and $1/\beta$, respectively. 
We use the following coordinate system:
\begin{equation}
(ds)^2=\frac{(d\rho)^2+dzd\bar{z}}{\rho^2}+\frac{(d\theta)^2}{\beta^2}~,
\end{equation}
where $\rho>0$ is the radial coordinate of $H^3$, $(z,\bar{z})$ are the complex coordinates parallel to the defect plane, and $\theta\sim \theta+2\pi$ parametrizes $S^1$. 

We also denote the gamma matrices on $H^3\times S^1$ by $\upgamma^M$, which are explicitly given by the Pauli matrices $\sigma_1$, $\sigma_2$, $\sigma_3$ and the $2\times 2$ identity matrix $\mathbf{1}$:
\begin{equation}
    \upgamma^\rho=\rho\,\sigma_1\otimes \sigma_3~,~~\upgamma^{z}=\rho\,\sigma_1\otimes (\sigma_1+i\sigma_2)~,~~\upgamma^{\bar{z}}=\rho\,\sigma_1\otimes (\sigma_1-i\sigma_2)~,~~\upgamma^\theta=-\beta\,\sigma_2\otimes\mathbf{1}~.
\end{equation}
Correspondingly, the Dirac operator on $H^3\times S^1$ reads
\begin{equation}
\slashed{\nabla}_{H^3\times S^1}=\upgamma^M\partial_M-\frac{1}{\rho} \upgamma^\rho~. 
\end{equation}
In this section, we consider QED on $H^3\times S^1$. The action is given by
\begin{equation}
\label{eq_AdS QED action}
S_{\text{QED}}=\int\frac{d\rho\, dzd\bar z}{\rho^3}\int \frac{d\theta}{\beta}\Big(\frac{1}{4e^2}(F_{MN})^2+\Bar{\Psi}(\slashed{\nabla}_{H^3\times S^1}-i\upgamma^MA_M)\Psi\Big)~,
\end{equation}
where $F_{MN}$ denotes the $U(1)$ field strength, and $\Psi$ is a Dirac fermion field.

\subsection{Kaluza--Klein modes}

We perform the Kaluza--Klein mode expansion along $S^1$. For the $U(1)$ gauge field $A_M$, we impose the periodic boundary condition along the $\theta$-direction. It is convenient to work in the unitary gauge:
\begin{equation}
    \partial_\theta A_\theta=0~.
\end{equation}
We denote the gauge field mode expansion by
\begin{equation}
\label{eq_gauge field KK}
\begin{aligned}
    A_{\mu}(\rho,z,\bar{z},\theta)={}&a_\mu(\rho,z,\bar{z})+\sqrt{\frac{\beta}{2\pi}}\sum_{n\in \mathbb{Z}\setminus\{0\}}e^{in \theta}W_\mu^{(n)}(\rho,z,\bar{z})~;\\
    A_\theta(\rho,z,\bar{z},\theta)={}&\frac{1}{2\pi}\phi(\rho,z,\bar{z})~,
\end{aligned}
\end{equation}
where $a_\mu$ is a $U(1)$ gauge field on $H^3$, and $\phi\sim \phi+2\pi$ is a compact scalar. The fields $W_\mu^{(n)}$ are complex Proca fields on $H^3$, subject to the reality condition $W_\mu^{(-n)}=(W_\mu^{(n)})^*$.

For the Dirac fermion field, we introduce the axial-twisted boundary condition along the $\theta$-direction:
\begin{equation}
    \Psi(\rho,z, \bar{z},\theta+2\pi)=-e^{2\pi i \alpha \upgamma^5}\Psi(\rho,z, \bar{z},\theta)~,~~\text{where}~~\upgamma^5\equiv \frac{i}{4\beta\rho^3}\upgamma^\rho[\upgamma^z,\upgamma^{\bar{z}}]\upgamma^\theta=\sigma_3\otimes \mathbf{1}~.
\end{equation}
The axial holonomy is parametrized by $\alpha\sim \alpha+1$, and we focus on the fundamental domain $0\leq \alpha<1$ below. In terms of 4d Weyl components, the mode expansion of the Dirac fermion reads
\begin{equation}
\label{eq_Dirac fermion KK}
    \Psi(\rho,z,\bar{z},\theta)=\sqrt{\frac{\beta}{2\pi}}\sum_{r\in \mathbb{Z}+\frac{1}{2}} \begin{pmatrix}
 e^{i(r+\alpha)\theta}\psi_{\text{R}}^{(r)}(\rho,z,\bar{z})\\
 e^{i(r-\alpha)\theta}\psi_{\text{L}}^{(r)}(\rho,z,\bar{z})
\end{pmatrix}~.
\end{equation}
We can further decompose the spinor modes into 2d Weyl components as 
\begin{equation}
    \psi_{\text{L}/\text{R}}^{(r)}=\begin{pmatrix}
  \psi_{\text{L}/\text{R};+}^{(r)}\\
  \psi_{\text{L}/\text{R};-}^{(r)}
\end{pmatrix}~,
\end{equation}
where $\psi_{\text{L}/\text{R};\pm}^{(r)}$ carry spin $\pm1/2$ under rotations in the $(z,\bar{z})$ plane.

In dimensional regularization, we generalize the hyperbolic space from $H^3$ to $H^{3+2\epsilon}$ by introducing the evanescent directions $x_i$ with $1\leq i\leq 2\epsilon$. The physical observables are obtained by the analytic continuation $\epsilon\to0$. Substituting \eqref{eq_gauge field KK} and \eqref{eq_Dirac fermion KK} into the QED action \eqref{eq_AdS QED action}, we find
\begin{equation}
\label{eq_QED action dim reg}
\mathtoolsset{multlined-width=0.9\displaywidth}
\begin{multlined}
S_{\text{QED}}=\int\frac{d\rho\, dzd\bar{z}\, d^{2\epsilon}x}{\rho^{3+2\epsilon}}\Big[\frac{\pi}{2\beta e^2}(f_{\mu\nu})^2+\frac{\beta}{4\pi e^2}(\partial_\mu\phi)^2\\
+\frac{1}{e^2}\sum_{n\in \mathbb{N}^+}\Big(\frac{1}{2}|\nabla_\mu W^{(n)}_\nu-\nabla_\nu W^{(n)}_\mu|^2+n^2\beta^2|W_\mu^{(n)}|^2\Big)\\
+\sum_{r\in \mathbb{Z}+\frac{1}{2}}\Bar{\psi}_\text{L}^{(r)}\big(\slashed{\nabla}_{H^{3+2\epsilon}}-i\gamma^\mu a_\mu-\beta(r-\alpha-\frac{\phi}{2\pi})\big)\psi_{\text{L}}^{(r)}\\
+\sum_{r\in \mathbb{Z}+\frac{1}{2}}\Bar{\psi}_\text{R}^{(r)}\big(\slashed{\nabla}_{H^{3+2\epsilon}}-i\gamma^\mu a_\mu+\beta(r+\alpha-\frac{\phi}{2\pi})\big)\psi_{\text{R}}^{(r)}\\
\hfill-i\sqrt{\frac{\beta}{2\pi}}\sum_{\substack{r_1,r_2\in \mathbb{Z}+\frac{1}{2}\\r_1\neq r_2}}\Big(\Bar{\psi}_\text{L}^{(r_1)}\gamma^\mu \psi_\text{L}^{(r_2)}+\Bar{\psi}_\text{R}^{(r_1)}\gamma^\mu \psi_\text{R}^{(r_2)}\Big)W^{(r_1-r_2)}_\mu\Big]~.
\end{multlined}
\end{equation}
In the remainder of this appendix, we collect the propagators for the various Kaluza--Klein modes on $H^{3+2\epsilon}$.

We consider two points $X_1=(\rho_1,z,\bar{z},x_i)$ and $ X_2=(\rho_2,0,0,0)$ on $H^{3+2\epsilon}$, with their cross-ratios given by
\begin{equation}
    \sin{\varphi}\equiv \frac{2\rho_1\rho_2}{\rho_1^2+\rho_2^2+|z|^2+x_i^2}~,~\text{and}~~w\equiv\tan^2{\frac{\varphi}{2}}~.
\end{equation}
In what follows, we use $\langle \dots \rangle_0$ and $\langle \dots \rangle_1$ to denote the tree-level propagator and its 1-loop correction, respectively. We apply the same convention to other quantities, such as scaling dimensions; the meaning should be clear from context.

\subsection{Holonomy mode $\phi$}
\label{app_sec_holonomy mode}

The scalar propagator on hyperbolic space is given in \cite{Burges:1985qq, DHoker:2002nbb}.

Solving the equation of motion for the holonomy mode $\phi$ on $H^{3+2\epsilon}$, we find two branches of solutions, which behave near the boundary as
\begin{equation}
    \phi \sim \rho^0 ~,~~\text{and}~~\phi \sim \rho^{2+2\epsilon}~.
\end{equation}
A generic solution of the mode profile is a linear combination of these two branches. The first branch is normalizable only for $\epsilon < 0$; at $\epsilon = 0$, its norm diverges logarithmically. We therefore impose the boundary condition that selects the second branch, with $\phi \sim \rho^{2+2\epsilon}$. This gives rise to a defect scalar primary $\hat{B}$ with tree-level scaling dimension
\begin{equation}
    \Delta(\hat{B})_0=2~.
\end{equation}

The holonomy mode $\phi$ has a moduli space $S^1$. For convenience, we work in the vacuum $\langle \phi\rangle_0 = 0$ and reach other vacua by turning on boundary deformations. We also introduce the hypergeometric function
\begin{equation}
\label{eq_prop def}
    G_{\Delta}(w)\equiv \frac{\Gamma(\Delta)w^{\frac{\Delta}{2}}}{2\pi^{1+\epsilon}\Gamma\big(\Delta-\epsilon\big)} \,
  \pFq{2}{1}{\Delta,\,1+\epsilon}{\Delta-\epsilon}{w}~,
\end{equation}
in terms of which the $\phi$-field propagator on $H^{3+2\epsilon}$ takes the form
\begin{equation}
\label{eq_AdS scalar prop}
    \langle \phi(X_1)\phi(X_2)\rangle_{0}=\frac{2\pi e^2}{\beta}G_{2+2\epsilon}(w)~.
\end{equation}
For planar defects embedded in $\mathbb{R}^4$, this simplifies to
\begin{equation}
    \langle \phi(X_1)\phi(X_2)\rangle_{0}\big|_{\epsilon=0,\,\beta=1}=\frac{e^2w}{1-w}~.
\end{equation}

In dimensional regularization, we normalize the two-point function of the boundary scalar $\hat{B}$ as
\begin{equation}
    \langle \hat{B}(z,\bar z,x_i)\hat{B}(0,0,0)\rangle_0=\frac{\beta\,\Gamma(2+\epsilon)\Gamma(2+2\epsilon)}{\pi^{2+\epsilon}\Gamma(1+\epsilon)^2e^2(|z|^2+x_i^2)^{2+2\epsilon}}~.
\end{equation}
We consider the boundary deformation
\begin{equation}
    \delta S=-2\pi \upeta\int dzd\bar z\, d^{2\epsilon}x\,  \hat{B}~,
\end{equation}
where $\upeta$ is an exactly marginal coupling in the free theory. Solving the free equation of motion, we find that the deformation shifts the vacuum to
\begin{equation}
\label{eq_holonomy background}
   \langle\phi\rangle_{0}
    =
    2\pi \upeta~.
\end{equation}

\subsection{Massive vector modes $W_\mu^{(n)}$}
\label{app_sec massive vector modes}

The propagators of massive vector fields on hyperbolic spaces can be found in \cite{Allen:1985wd, Naqvi:1999va}. 

For the massive vector mode $W_\mu^{(n)}$ on $H^{3+2\epsilon}$, we define
\begin{equation}
    u_n\equiv \sqrt{\epsilon^2+(n\beta)^2}~.
\end{equation}
The equation of motion has two branches of solutions, which behave near the boundary as
\begin{equation}
    W_\rho^{(n)}\sim \rho^{1+\epsilon-u_n}~,~~\text{and}~~W_\rho^{(n)}\sim \rho^{1+\epsilon+u_n}~.
\end{equation}
The first branch is non-normalizable for $u_n\geq 1$ and is therefore ruled out for defects in $\mathbb{R}^4$ with $\beta=1$. We impose the boundary condition that selects the second branch for all $n$. This choice gives rise to defect vector primaries $\hat{W}_z^{(n)}$ and $\hat{W}_{\bar z}^{(n)}$, with tree-level scaling dimensions
\begin{equation}
    \Delta(\hat{W}_z^{(n)})_0=\Delta(\hat{W}_{\bar z}^{(n)})_0=1+|n|~.
\end{equation}

With the boundary condition chosen above, the $W_\mu^{(n)}$-field propagator on $H^{3+2\epsilon}$ reads
\begin{equation}
\label{eq_AdS massive vector prop}
\mathtoolsset{multlined-width=0.9\displaywidth}
\begin{multlined}
\langle
W_\mu^{(n)}(X_1)W_{\nu}^{(-n)}(X_2)\rangle_0=\frac{e^2}{(2n\beta)^2w^{\frac{3}{2}}(1-w)}\Big\{\hfill\\
\Big[(u_n+1+\epsilon)\Big((u_n-1-\epsilon)(1-w)^2
+(1+w)^2\Big)G_{u_n+1+\epsilon}(w)\\
-2(u_n-\epsilon)w^{\frac{1}{2}}(1+w)G_{u_n+2+\epsilon}(w)\Big]\nabla_{1;\mu}\nabla_{2;\nu}w-\Big[ (u_n+1+\epsilon)\\
\times \Big((u_n-1-\epsilon)(1-w)^3-(w^2+4(1+\epsilon)w-1)(1+w)\Big)G_{u_n+1+\epsilon}(w)\\
\hfill+2(u_n-\epsilon)\sqrt{w}(w^2+4(1+\epsilon)w-1)G_{u_n+2+\epsilon}(w)\Big]\frac{\nabla_{1;\mu}w\,\nabla_{2;\nu}w}{w(1-w)}\Big\}~.
\end{multlined}
\end{equation}
Here, $\nabla_{1;\mu}$ and $\nabla_{2;\nu}$ denote covariant derivatives with respect to $X_1$ and $X_2$, respectively. For planar defects embedded in $\mathbb{R}^4$, this simplifies to
\begin{equation}
\mathtoolsset{multlined-width=0.9\displaywidth}
\begin{multlined}
\langle
W_\mu^{(n)}(X_1)W_{\nu}^{(-n)}(X_2)\rangle_0\big|_{\epsilon=0,\,\beta=1}=\frac{e^2 w^{\frac{n}{2}-1}}{8\pi}\hfill\\
\times\Big[\Big(1+\frac{1+w}{n(1-w)}
+\frac{4w}{n^2(1-w)^2}\Big)\nabla_{1;\mu}\nabla_{2;\nu}w\\
\hfill-
\Big(
\frac{1}{w}
-\frac{w^2+4w-1}{nw(1-w)^2}
-\frac{8w}{n^2(1-w)^3}\Big)\nabla_{1;\mu}w\,\nabla_{2;\nu}w\Big]~.
\end{multlined}
\end{equation}

\subsection{Gauge mode $a_\mu$}
\label{app_sec_gauge mode}

Standard boundary conditions for gauge fields on hyperbolic space include Dirichlet and Neumann conditions; the corresponding propagators are given in \cite{Marolf:2006nd, Ciccone:2024guw, Moga:2025gdy}.

Since we do not expect additional conserved currents localized on the planar defect, the Neumann boundary condition appears to be the natural choice. However, unrestricted boundary fluctuations of the gauge field are incompatible with the variations of the worldvolume Chern-Simons term of the non-invertible axial symmetry operator \cite{Cordova:2022ieu, Choi:2022jqy}. We are therefore motivated to impose a mixed chiral boundary condition
\begin{equation}
\label{eq_chiral bdry cond}
\left.a_z\right|_{\rho=0}=0~,~\lim_{\rho\to 0} \rho^{1-2\epsilon} f_{\rho z}=0~,~\text{and}~~\lim_{\rho\to 0} \rho^{1-2\epsilon} f_{\rho i}=0~.
\end{equation}
We now determine the $a_\mu$-field propagator on $H^{3+2\epsilon}$ subject to this boundary condition.

The chiral boundary condition \eqref{eq_chiral bdry cond} suggests the gauge fixing condition
\begin{equation}
\label{eq_gauge fixing condition}
    a_z=0~,
\end{equation}
which we extend into the bulk of $H^{3+2\epsilon}$. We also denote the rescaled propagators by
\begin{equation}
    \langle a_\mu(X_1)a_\nu(X_2)\rangle_0\equiv\frac{e^2\beta}{2\pi}D_{\mu\nu}(X_1,X_2)~.
\end{equation}
Clearly, $D_{z\mu}=D_{\mu z}=0$ under the prescribed gauge \eqref{eq_gauge fixing condition}. The other components of the propagator $D_{\mu\nu}$ under this gauge satisfy the equations
\begin{subequations}
\label{eq_gauge Green func eqs}
    \begin{align}
    -(
4\partial_z\partial_{\bar z}
+\partial_i^2)D_{\rho\mu}
+2\partial_z\partial_{\rho_1}D_{\bar z\mu}
+\partial_{\rho_1}\partial_iD_{i\mu}
{}&=\frac{\delta(\rho_1-\rho_2)}{\rho_1^{1-2\epsilon}}\delta^2(z)\delta^{2\epsilon}(x_i)\delta^\rho_{\mu}~;\label{eq_gauge Green func eqs 1}\\
2\partial_z\big(
\partial_{\rho_1}+\frac{1-2\epsilon}{\rho_1}
\big)D_{\rho\mu}
+4\partial_z^2D_{\bar z\mu}
+2\partial_z\partial_iD_{i\mu}
{}&=
\frac{\delta(\rho_1-\rho_2)}{\rho_1^{1-2\epsilon}}\delta^2(z)\delta^{2\epsilon}(x_i)\delta^{\bar z}_{\mu}~;\label{eq_gauge Green func eqs 2}\\
-\big(
\partial_{\rho_1}^2
+\frac{1-2\epsilon}{\rho_1}\partial_{\rho_1}
+4\partial_z\partial_{\bar z}
+\partial_j^2
\big)D_{i\mu}
+\partial_i\partial_jD_{j\mu}{}&\notag\\
+\partial_i\big(
\partial_{\rho_1}+\frac{1-2\epsilon}{\rho_1}
\big)D_{\rho\mu}
+2\partial_i\partial_zD_{\bar z\mu}{}&=\frac{\delta(\rho_1-\rho_2)}{\rho_1^{1-2\epsilon}}\delta^2(z)\delta^{2\epsilon}(x_i)\delta^{i}_{\mu}~. \label{eq_gauge Green func eqs 3}
    \end{align}
\end{subequations}
To solve equations \eqref{eq_gauge Green func eqs}, it is useful to note the distributional identity for the Cauchy kernel:
\begin{equation}
    \partial_z\big( \frac{1}{\bar{z}^n}\big)=\frac{(-1)^{n-1}\pi}{\Gamma(n)}\partial_{\bar{z}}^{n-1} \delta^2(z)~.
\end{equation}
It then follows from equation \eqref{eq_gauge Green func eqs 2} that
\begin{equation}
\label{eq_inverse 1}
    \big(
\partial_{\rho_1}+\frac{1-2\epsilon}{\rho_1}
\big)D_{\rho\mu}
+2\partial_zD_{\bar z\mu}
+\partial_iD_{i\mu}=\frac{\delta(\rho_1-\rho_2)}{\rho_1^{1-2\epsilon}}\frac{\delta^{2\epsilon}(x_i)}{2\pi \bar{z}}\delta^{\bar{z}}_\mu~,
\end{equation}
where we have assumed the pole terms in $\bar{z}$ are fixed by the delta function source. Substituting \eqref{eq_inverse 1} into \eqref{eq_gauge Green func eqs 1}, we find the decoupled equation for the radial components 
\begin{equation}
\mathtoolsset{multlined-width=0.9\displaywidth}
\begin{multlined}
\Big(
        -\partial_{\rho_1}^2
        -\frac{1-2\epsilon}{\rho_1}\partial_{\rho_1}
       +\frac{1-2\epsilon}{\rho_1^2} -4\partial_z\partial_{\bar z}
        -\partial_i^2\Big)D_{\rho\mu}\hfill\\
        \hfill=\frac{\delta(\rho_1-\rho_2)}{\rho_1^{1-2\epsilon}}\delta^2(z)\delta^{2\epsilon}(x_i)\delta^\rho_{\mu}-\partial_{\rho_1}
    \Big(\frac{\delta(\rho_1-\rho_2)}{\rho_1^{1-2\epsilon}}\Big)\frac{\delta^{2\epsilon}(x_i)}{2\pi \bar z}\delta^{\bar z}_\mu~.
\end{multlined}
\end{equation}
Similarly, substituting \eqref{eq_inverse 1} into \eqref{eq_gauge Green func eqs 3}, we obtain the decoupled equation for the evanescent components:
\begin{equation}
\mathtoolsset{multlined-width=0.9\displaywidth}
\begin{multlined}
\Big(-\partial_{\rho_1}^2
        -\frac{1-2\epsilon}{\rho_1}\partial_{\rho_1}
        -4\partial_z\partial_{\bar z}
        -\partial_j^2
    \Big)D_{i\mu}\hfill\\
    \hfill=\frac{\delta(\rho_1-\rho_2)}{\rho_1^{1-2\epsilon}}\delta^2(z)\delta^{2\epsilon}(x_i)\delta^i_{\mu}-\partial_i\big(\delta^{2\epsilon}(x_j)\big)
        \frac{\delta(\rho_1-\rho_2)}{2\pi\rho_1^{1-2\epsilon}\bar z}\delta^{\bar z}_\mu~.
        \end{multlined}
\end{equation}

To express the solutions to \eqref{eq_gauge Green func eqs} in a compact form, we introduce
\begin{equation}
    w_0\equiv \left. w\right|_{z=0}~.
\end{equation}
For the propagator between radial and evanescent components of the gauge field, we find
\begin{equation}
\label{app_eq_a prop 1}
    D_{\rho\rho}=\frac{G_2(w)}{\rho_1\rho_2}~,~~D_{ij}=\delta_{ij}\frac{G_1(w)}{\rho_1\rho_2}~,~~D_{\rho i}=D_{i\rho}=0~.
\end{equation}
Likewise, the propagators between the radial and antiholomorphic components take the form
\begin{equation}
\label{app_eq_a prop 2}
    \begin{aligned}
        D_{\rho \bar{z}}={}&\big(\frac{1+w}{2\rho_1\sqrt{w}}-\frac{1}{\rho_2}\big)\frac{G_1(w)}{\bar{z}}-\big(\frac{1+w_0}{2\rho_1\sqrt{w_0}}-\frac{1}{\rho_2}\big)\frac{G_1(w_0)}{\bar{z}}~;\\
        D_{\bar{z}\rho}={}&\big(\frac{1+w_0}{2\rho_2\sqrt{w_0}}-\frac{1}{\rho_1}\big)\frac{G_1(w_0)}{\bar{z}}-\big(\frac{1+w}{2\rho_2\sqrt{w}}-\frac{1}{\rho_1}\big)\frac{G_1(w)}{\bar{z}}~.
    \end{aligned}
\end{equation}
For the mixed propagators involving the anti-holomorphic and evanescent components, we find
\begin{equation}
\label{app_eq_a prop 3}
D_{i\bar z}=D_{\bar z i}
=
\frac{x_i}{\rho_1\rho_2\bar z}
\big(G_1(w_0)-G_1(w)\big)~.
\end{equation}
Finally, the component with two anti-holomorphic indices is
\begin{equation}
\label{app_eq_a prop 4}
\mathtoolsset{multlined-width=0.9\displaywidth}
\begin{multlined}
D_{\bar z\bar z}
=\frac{1}{4{\bar{z}}^2\pi^{1+\epsilon}\Gamma\big(1-\epsilon\big)}\Big(\ln{\frac{w_0}{w}}+\frac{2\epsilon w_0}{1-\epsilon}\pFq{3}{2}{1,1,1+\epsilon}{2,2-\epsilon}{w_0}\hfill\\
\hfill-\frac{2\epsilon w}{1-\epsilon}\pFq{3}{2}{1,1,\,1+\epsilon}{2,2-\epsilon}{w}\Big)
-\frac{z}{\bar{z}}\frac{G_1(w)}{\rho_1\rho_2}
~.
\end{multlined}
\end{equation}
For planar defects embedded in $\mathbb{R}^4$, these propagators simplify to 
\begin{equation}
\label{eq_gauge field prop physical}
    \begin{aligned}
        \left. D_{\rho\rho}\right|_{\epsilon=0}={}&\frac{1}{2\pi \rho_1\rho_2}\frac{w}{1-w}~;\\
        \left.D_{\rho \bar{z}}\right|_{\epsilon=0}={}&\frac{1}{4\pi\rho_1 \bar{z}}\Big(\sgn{\rho_1-\rho_2}+\frac{1+w}{1-w}-\frac{\rho_1}{\rho_2}\frac{2\sqrt{w}}{1-w}\Big)~;\\
       \left. D_{\bar{z}\rho}\right|_{\epsilon=0}={}&\frac{1}{4\pi\rho_2 \bar{z}}\Big(\sgn{\rho_1-\rho_2}-\frac{1+w}{1-w}+\frac{\rho_2}{\rho_1}\frac{2\sqrt{w}}{1-w}\Big)~;\\
        \left.D_{\bar{z}\bar{z}}\right|_{\epsilon=0}={}&-\frac{1}{2\pi \bar{z}^2}\Big(\frac{1}{2}\ln{w}+\left |\ln{\frac{\rho_1}{\rho_2}}\right|+\frac{1+w}{1-w}-\frac{\rho_1^2+\rho_2^2}{\rho_1\rho_2}\frac{\sqrt{w}}{1-w}\Big)~.
    \end{aligned}
\end{equation}

Notably, the propagators \eqref{app_eq_a prop 1}--\eqref{app_eq_a prop 4} coincide with those for Neumann boundary conditions in the gauge \eqref{eq_gauge fixing condition}. As far as the dimensionally regularized loop computations in the following sections are concerned, we can equivalently use the Neumann boundary propagators in the Fried-Yennie gauge \cite{Fried:1958zz, Yennie:1961ad}:
\begin{equation}
\label{eq_gauge mode NFY prop}
    D_{\mu\nu}^{\mathrm{N,FY}}=\frac{(1+2\epsilon)(1-w)}{8\epsilon w^{3/2}}\,G_1(w)
\Big(
\nabla_{1;\mu}\nabla_{2;\nu}w
-\frac{\nabla_{1;\mu}w\,\nabla_{2;\nu}w}{w}
\Big)-\frac{\nabla_{1;\mu}w\,\nabla_{2;\nu}w}
{16\pi^{1+\epsilon}\Gamma(1-\epsilon)w^2}~.
\end{equation}
With the chiral boundary condition \eqref{eq_chiral bdry cond}, the gauge mode has the same bulk dynamics on $H^3$ as with the Neumann boundary condition. The two setups differ only at the boundary. Specifically, the chiral boundary condition \eqref{eq_chiral bdry cond} allows two branches of equation-of-motion solutions of the anti-holomorphic component $a_{\bar z}$. Near the boundary of $H^{3+2\epsilon}$, these branches scale as
\begin{equation}
    a_{\bar{z}}\sim \rho^0\hat{a}_{\bar z} \quad\text{and}\quad a_{\bar z}\sim \rho^{2\epsilon}\hat{J}_{\bar z}~,
\end{equation}
where $\hat{a}_{\bar z}$ denotes the boundary gauge field and $\hat{J}_{\bar z}$ is the $U(1)$ boundary chiral current. The level of the $U(1)$ current is fixed by the Chern--Simons term in the worldvolume action of the non-invertible axial symmetry operator \cite{Cordova:2022ieu, Choi:2022jqy}, which we discuss in the main text.

In 4-dimensional free Maxwell theories, currents localized on a surface defect decouple from the bulk gauge field \cite{Herzog:2022jqv}. The bulk gauge mode $a_\mu$ couples to the defect operators built from the 2-form field strength $d\hat{a}$ of the boundary gauge field. For $\epsilon=0$, we denote the pseudo-scalar primary on the planar defect by $\hat{f}\equiv \hat f_{z\bar z}$. Its scaling dimension is protected by the magnetic 1-form symmetry:
\begin{equation}
    \Delta(\hat{f})=2~.
\end{equation}
We also normalize the 2-point function of the $\hat{f}$ operator as
\begin{equation}
    \langle \hat{f}(z,\bar{z})\hat{f}(0,0)\rangle=\frac{e^2}{4\pi^2|z|^4}~.
\end{equation}
With this normalization, the bulk-to-boundary OPE of the field strength on $H^3$ reads
\begin{equation}
\begin{aligned}
    f_{z\bar{z}}={}&\hat{f}-\rho^2 \partial_{z}\partial_{\bar{z}}\hat{f}+O(\rho^4)~;\\
    f_{\rho z}={}&\rho \partial_z \hat{f}-\frac{\rho^3}{2}\partial_z^2\partial_{\bar{z}}\hat{f}+O(\rho^5)~;\\
    f_{\rho \bar{z}}={}&-\rho \partial_{\bar{z}} \hat{f}+\frac{\rho^3}{2}\partial_z\partial_{\bar{z}}^2\hat{f}+O(\rho^5)~.
\end{aligned}
\end{equation}

\subsection{Massive spinor modes $\psi_{\mathrm L}^{(r)}$, $\psi_{\mathrm R}^{(r)}$}
\label{app_sec massive spinor modes}

Next, we turn to the Dirac spinor fields on hyperbolic spaces; see also \cite{Mueck:1998iz, Kawano:1999au}.

For simplicity, we focus on the left-handed spinor modes $\psi^{(r)}_\text{L}$. Solving the Dirac equation on $H^{3+2\epsilon}$, we find two branches of solutions,
\begin{equation}
\label{eq_app_2 branch}
    \psi^{(r)}_\text{L}\sim \rho^{1+\epsilon-\beta|r-\alpha|}
    \qquad\text{and}\qquad
    \psi^{(r)}_\text{L}\sim \rho^{1+\epsilon+\beta|r-\alpha|}~.
\end{equation}
The first branch is normalizable only for $\beta|r-\alpha|<\frac{1}{2}$. For defects in $\mathbb{R}^4$, where $\beta=1$, at most one mode $\psi^{(r)}_\text{L}$ admits a normalizable profile given by a linear superposition of both branches. For $0<\alpha<1$, this mode is $\psi^{(1/2)}_\text{L}$, which we discuss in Section~\ref{app_sec massless spinor modes}.

Near the planar defect, each 3-dimensional Dirac spinor $\psi^{(r)}_\text{L}$ decomposes into 2-dimensional Weyl spinors. We denote the defect operators carrying spins $\pm 1/2$ under rotations of the defect plane by $\hat \psi_{\text{L};\pm}^{(r)}$, and normalize their two-point functions as
\begin{equation}
\label{eq_app_defect spinor norm}
\begin{aligned}
    \langle (\hat \psi_{\text{L};+}^{(r)}(z,\bar z))^\dagger \hat\psi_{\text{L};+}^{(r)}(0,0)\rangle={}&\frac{\sqrt{\bar z/z}}{|z|^{2\Delta(\hat \psi_{\text{L};+}^{(r)})}}~;\\
    \langle (\hat \psi_{\text{L};-}^{(r)}(z,\bar z))^\dagger \hat \psi_{\text{L};-}^{(r)}(0,0)\rangle={}&\frac{\sqrt{z/\bar z}}{|z|^{2\Delta(\hat \psi_{\text{L};-}^{(r)})}}~.
\end{aligned}
\end{equation}
This normalization in turn fixes the bulk-to-boundary OPE of $\psi^{(r)}_\text{L}$ on $H^3$. The OPE in the free-field limit is given by 
\begin{equation}
    \psi_{\mathrm L}^{(r)}(\rho,z,\bar z)
=\sqrt{\frac{2|r-\alpha|+1}{2\pi}}\rho^{1+|r-\alpha|}\begin{pmatrix} \frac{1+s}{2}\hat\psi^{(r)}_{\mathrm L;+}(z,\bar{z})\\ \frac{1-s}{2}\hat\psi^{(r)}_{\mathrm L;-}(z,\bar{z})
\end{pmatrix}+O(\rho^{2+|r-\alpha|})~,
\end{equation}
where we have introduced the shorthand
\begin{equation}
    s\equiv \sgn{r}~.
\end{equation}
Each mode $\psi^{(r)}_\text{L}$ with $r\neq \frac{1}{2}$ gives rise to only one defect Weyl spinor, whose tree-level scaling dimension is
\begin{equation}
\label{eq_app_spinor modes rneq1/2 tree}
\begin{aligned}
    \Delta(\hat\psi_{\text{L};+}^{(r)})_0={}&1+r-\alpha~,~~\text{for}~~r>\frac{1}{2}~;\\
    \Delta(\hat\psi_{\text{L};-}^{(r)})_0={}&1+\alpha-r~,~~\text{for}~~r<\frac{1}{2}~.
\end{aligned}
\end{equation}

We introduce the rescaled gamma matrices $\upsigma^\mu \equiv \gamma^\mu/\rho$, in terms of which the propagator of the left-handed spinor mode $\psi^{(r)}_\text{L}$ with $r\neq \frac{1}{2}$ is given by
\begin{equation}
\label{eq_AdS massive spinor prop L}
\mathtoolsset{multlined-width=0.9\displaywidth}
\begin{multlined}
\langle \psi_\text{L}^{(r)} (X_1)\bar{\psi}_\text{L}^{(r)}(X_2)\rangle_0=-s\sqrt{\frac{\rho_1}{\rho_2}}\Big\{ (\beta|r-\alpha|+\frac{1}{2}+\epsilon)G_{\beta|r-\alpha|+\frac{1}{2}+\epsilon}(w)\hfill\\
\times \Big[\frac{\mathbf{1}+s\upsigma^\rho}{2}-\frac{(1-\sqrt{w})^2\upsigma^\rho+s(1+\sqrt{w})^2\mathbf{1}}{4w(1-w)}\rho_2 \upsigma^\mu \nabla_{2;\mu}w\Big]+(\beta|r-\alpha|-\frac{1}{2}-\epsilon)\\
\times G_{\beta|r-\alpha|+\frac{3}{2}+\epsilon}(w)\Big[ \frac{\mathbf{1}-s \upsigma^\rho}{2}-\frac{(1-\sqrt{w})^2\upsigma^\rho-s(1+\sqrt{w})^2\mathbf{1}}{4w(1-w)}\rho_2 \upsigma^\mu \nabla_{2;\mu}w\Big]\Big\}~.
\end{multlined}
\end{equation}

The analysis of the right-handed spinor modes $\psi^{(r)}_\text{R}$ proceeds analogously. For the mode $\psi^{(-1/2)}_\text{R}$ in the fundamental domain $0<\alpha<1$, both branches of solutions to the Dirac equation are normalizable, and we defer this case to Section~\ref{app_sec massless spinor modes}. For each mode $\psi^{(r)}_\text{R}$ with $r\neq -\frac{1}{2}$, the normalizable branch on $H^3$ gives rise to a single defect Weyl spinor, whose tree-level scaling dimension is
\begin{equation}
\begin{aligned}
    \Delta(\hat\psi_{\text{R};-}^{(r)})_0={}&1+r+\alpha~,~~\text{for}~~r>-\frac{1}{2}~;\\
    \Delta(\hat\psi_{\text{R};+}^{(r)})_0={}&1-r-\alpha~,~~\text{for}~~r<-\frac{1}{2}~.
\end{aligned}
\end{equation}
With such boundary conditions, the propagators of the right-handed modes are related to those of the left-handed modes by
\begin{equation}
\label{eq_AdS massive spinor prop R}
    \langle \psi_\text{R}^{(r)} (X_1)\bar{\psi}_\text{R}^{(r)}(X_2)\rangle_0=\langle \psi_\text{L}^{(-r)} (X_1)\bar{\psi}_\text{L}^{(-r)}(X_2)\rangle_0~.
\end{equation}

\subsection{Spinor modes $\psi_{\mathrm L}^{(1/2)}$, $\psi_{\mathrm R}^{(-1/2)}$}
\label{app_sec massless spinor modes}
Finally, we consider the spinor modes $\psi_{\mathrm L}^{(1/2)}$ and $\psi_{\mathrm R}^{(-1/2)}$. For stable twist defects, we take the second branch of \eqref{eq_app_2 branch} for both modes. In the range $0\leq \alpha\leq \frac{1}{2}$, the corresponding spinor propagators are given by \eqref{eq_AdS massive spinor prop L} and \eqref{eq_AdS massive spinor prop R}, respectively. At tree level, the bulk-to-boundary OPE of $\psi_{\mathrm L}^{(1/2)}$ contains a single Weyl-spinor primary, $\hat{\psi}^{(1/2)}_{\mathrm L;+}$. Similarly, the OPE of $\psi_{\mathrm R}^{(-1/2)}$ contains $\hat{\psi}^{(-1/2)}_{\mathrm R;+}$. Their scaling dimensions are
\begin{equation}
\label{eq_stabel defect branch 1}
    \Delta(\hat{\psi}^{(1/2)}_{\mathrm L;+})_0=\Delta(\hat{\psi}^{(-1/2)}_{\mathrm R;+})_0=\frac{3}{2}-\alpha~.
\end{equation}
The propagators and defect spinors for $\frac{1}{2}\leq \alpha \leq 1$ follow from these by time-reversal. In particular, we find  
\begin{equation}
\label{eq_stabel defect branch 2}
\Delta(\hat{\psi}^{(1/2)}_{\mathrm L;-})_0=\Delta(\hat{\psi}^{(-1/2)}_{\mathrm R;-})_0=\frac{1}{2}+\alpha~.
\end{equation}
At $\alpha=\frac{1}{2}$, both \eqref{eq_stabel defect branch 1} and \eqref{eq_stabel defect branch 2} define consistent DCFTs in the free theory. As we explain in Section~\ref{sec_stacking invertible TQFT}, these DCFTs are related by stacking with the invertible TQFTs $[U(1)_{\pm1}]^2$ and coupling to their edge modes.

For paired twist defects, we take the first branch of \eqref{eq_app_2 branch} for one mode and the second branch for the other. We then mix the two branches by an $SU(2)$ transformation. Parametrizing the linear combination by $0\leq \uptheta \leq \pi$ and $\upphi \sim \upphi +2\pi $, we find the mixed propagators
\begin{equation}
\label{eq_AdS mixed spinor prop}
\mathtoolsset{multlined-width=0.9\displaywidth}
\begin{multlined}
\phantom{=}\begin{pmatrix}
\langle \psi_\text{L}^{(\frac{1}{2})}(X_1)
\bar{\psi}_\text{L}^{(\frac{1}{2})}(X_2)\rangle_0
&
\langle \psi_\text{L}^{(\frac{1}{2})}(X_1)
\bar{\psi}_\text{R}^{(-\frac{1}{2})}(X_2)\rangle_0
\\
\langle \psi_\text{R}^{(-\frac{1}{2})}(X_1)
\bar{\psi}_\text{L}^{(\frac{1}{2})}(X_2)\rangle_0
&
\langle \psi_\text{R}^{(-\frac{1}{2})}(X_1)
\bar{\psi}_\text{R}^{(-\frac{1}{2})}(X_2)\rangle_0
\end{pmatrix}\hfill
\\
=-\frac{1}{2}\sqrt{\frac{\rho_1}{\rho_2}}\begin{pmatrix}
1&0\\
0&1
\end{pmatrix}\otimes \Big\{\Big(\beta(\frac{1}{2}-\alpha)+\frac{1}{2}+\epsilon\Big)\Big(
G_{\frac{1}{2}+\epsilon+\beta(\frac{1}{2}-\alpha)}(w)
\hfill\\
\hfill+
G_{\frac{3}{2}+\epsilon-\beta(\frac{1}{2}-\alpha)}(w)\Big) \Big[
\frac{\mathbf{1}+\upsigma^\rho}{2}-\frac{(1-\sqrt{w})^2\upsigma^\rho
+(1+\sqrt{w})^2\mathbf{1}}{4w(1-w)}
\rho_2\upsigma^\mu\nabla_{2;\mu}w
\Big]\\
\phantom{=}+\Big(\beta(\frac{1}{2}-\alpha)-\frac{1}{2}-\epsilon\Big)
\Big(
G_{\frac{3}{2}+\epsilon+\beta(\frac{1}{2}-\alpha)}(w)
+
G_{\frac{1}{2}+\epsilon-\beta(\frac{1}{2}-\alpha)}(w)
\Big)\hfill\\
\hfill\times\Big[
\frac{\mathbf{1}-\upsigma^\rho}{2}
-\frac{(1-\sqrt{w})^2\upsigma^\rho
-(1+\sqrt{w})^2\mathbf{1}}{4w(1-w)}
\rho_2\upsigma^\mu\nabla_{2;\mu}w
\Big]\Big\}\\
\phantom{=}-\frac{1}{2}\sqrt{\frac{\rho_1}{\rho_2}}\begin{pmatrix}
\cos{\uptheta}& e^{i \upphi}\sin{\uptheta}\\
e^{-i \upphi}\sin{\uptheta}&-\cos{\uptheta}
\end{pmatrix}\otimes \Big\{\Big(\beta(\frac{1}{2}-\alpha)+\frac{1}{2}+\epsilon\Big)\Big(
G_{\frac{1}{2}+\epsilon+\beta(\frac{1}{2}-\alpha)}(w)
\hfill\\
\hfill-
G_{\frac{3}{2}+\epsilon-\beta(\frac{1}{2}-\alpha)}(w)\Big)\Big[
\frac{\mathbf{1}+\upsigma^\rho}{2}-\frac{(1-\sqrt{w})^2\upsigma^\rho
+(1+\sqrt{w})^2\mathbf{1}}{4w(1-w)}
\rho_2\upsigma^\mu\nabla_{2;\mu}w
\Big]\\
\phantom{=}+\Big(\beta(\frac{1}{2}-\alpha)-\frac{1}{2}-\epsilon\Big)
\Big(
G_{\frac{3}{2}+\epsilon+\beta(\frac{1}{2}-\alpha)}(w)
-
G_{\frac{1}{2}+\epsilon-\beta(\frac{1}{2}-\alpha)}(w)
\Big)\hfill\\
\hfill\times\Big[
\frac{\mathbf{1}-\upsigma^\rho}{2}
-\frac{(1-\sqrt{w})^2\upsigma^\rho
-(1+\sqrt{w})^2\mathbf{1}}{4w(1-w)}
\rho_2\upsigma^\mu\nabla_{2;\mu}w
\Big]\Big\}~.
\end{multlined}
\end{equation}
For generic values of $\alpha$, $\uptheta$, and $\upphi$, the boundary condition associated with this propagator breaks the transverse rotation symmetry and the non-invertible axial symmetry. Both symmetries are preserved when $\uptheta=0$ or $\uptheta=\pi$. Additionally, the transverse rotation symmetry is preserved at $\alpha=\frac{1}{2}$ for all $\uptheta$ and $\upphi$.

We denote the spinor primaries of paired twist defects in $\mathbb{R}^4$ by $\hat{\lambda}_+$ and $\hat{\lambda}_-$. At tree level, their scaling dimensions can be read off from the propagator \eqref{eq_AdS mixed spinor prop}:
\begin{equation}
    \Delta(\hat{\lambda}_+)_0=\frac{3}{2}-\alpha~,~~ \Delta(\hat{\lambda}_-)_0=\frac{1}{2}+\alpha~.
\end{equation}
Correspondingly, the bulk-to-boundary OPEs for the spinor modes $\psi_{\mathrm L}^{(1/2)}$ and $\psi_{\mathrm R}^{(-1/2)}$ on $H^3$ take the form
\begin{equation}
\label{eq_mixed_spinor_BOE}
\begin{aligned}
\psi_{\mathrm L}^{(1/2)}(\rho,z,\bar z)
&=\frac{1}{\sqrt{\pi}}\begin{pmatrix}
\rho^{\frac32-\alpha}\sqrt{1-\alpha}\cos\frac{\uptheta}{2}\,
\hat{\lambda}_+(z,\bar z)+O(\rho^{\frac32+\alpha})
\\
-\rho^{\frac12+\alpha}e^{i\upphi}\sqrt{\alpha}\sin\frac{\uptheta}{2}\,
\hat{\lambda}_-(z,\bar z)+O(\rho^{\frac52-\alpha})
\end{pmatrix}~;
\\
\psi_{\mathrm R}^{(-1/2)}(\rho,z,\bar z)
&=\frac{1}{\sqrt{\pi}}\begin{pmatrix}
\rho^{\frac32-\alpha}e^{-i\upphi}\sqrt{1-\alpha}\sin\frac{\uptheta}{2}\,
\hat{\lambda}_+(z,\bar z)+O(\rho^{\frac32+\alpha})
\\
\rho^{\frac12+\alpha}\sqrt{\alpha}\cos\frac{\uptheta}{2}\,
\hat{\lambda}_-(z,\bar z)+O(\rho^{\frac52-\alpha})
\end{pmatrix}~,
\end{aligned}
\end{equation}
where each spinor mode decomposes into Weyl spinors of both chiralities near the boundary.

In the free theory, the mixing parameters $\uptheta$ and $\upphi$ serve as polar and azimuthal angles on a defect conformal manifold $S^2$, with the corresponding marginal operators given by $\hat{\lambda}_+^\dagger \hat \lambda_-$ and $\hat{\lambda}_-^\dagger \hat \lambda_+$. We now compute the Zamolodchikov metric on the conformal manifold in the dimensionally regularized scheme. We define the variational terms of the paired twist defect action
\begin{equation}
\label{eq_marginal variation terms}
\delta S=\int dz d\bar z\,d^{2\epsilon}x\,
\big(\delta\uptheta\,\hat {\mathcal O}_{\uptheta}
+\delta\upphi\,\hat {\mathcal O}_{\upphi}\big)~.
\end{equation}
Here, $\hat{\mathcal O}_{\uptheta}$ and $\hat{\mathcal O}_{\upphi}$ are linear combinations of the operators $\hat{\lambda}_+^\dagger \hat \lambda_-$ and $\hat{\lambda}_-^\dagger \hat \lambda_+$. It is convenient to normalize the two-point functions of these marginal operators by
\begin{equation}
\langle
(\hat\lambda_+^\dagger\hat\lambda_-)(z,\bar z,x_i)
(\hat\lambda_-^\dagger\hat\lambda_+)(0,0,0)\rangle_0=\frac{1}{(|z|^2+x_i^2)^{2+2\epsilon}}~.
\end{equation}
We determine $\hat{\mathcal O}_{\uptheta}$ and $\hat{\mathcal O}_{\upphi}$ by differentiating the propagator \eqref{eq_AdS mixed spinor prop} with respect to $\uptheta$ and $\upphi$, and matching the result to the correlation function with insertions of the variational terms in \eqref{eq_marginal variation terms}. We find that
\begin{subequations}
\begin{align}
\hat {\mathcal O}_{\uptheta}
&=-\frac{R_{\mathrm{Z}}}{\sqrt{2}}
\big(
e^{i\upphi}\hat\lambda_+^\dagger\hat\lambda_-
+e^{-i\upphi}\hat\lambda_-^\dagger\hat\lambda_+
\big)~;\label{eq_marginal 1}\\
\hat {\mathcal O}_{\upphi}
&=-\frac{i R_{\mathrm{Z}}}{\sqrt{2}}\sin\uptheta\,
\big(
e^{i\upphi}\hat\lambda_+^\dagger\hat\lambda_-
-e^{-i\upphi}\hat\lambda_-^\dagger\hat\lambda_+
\big)~,\label{eq_marginal 2}
\end{align}
\end{subequations}
where the overall coefficient is given by
\begin{equation}
\label{eq_RZ}
    R_{\mathrm{Z}}=\frac{1}{\pi^{1+\epsilon}}\sqrt{\frac{
\Gamma\big(\frac32+\epsilon+\beta(\frac12-\alpha)\big)
\Gamma\big(\frac32+\epsilon-\beta(\frac12-\alpha)\big)}
{2
\Gamma\big(\frac12+\beta(\frac12-\alpha)\big)
\Gamma\big(\frac12-\beta(\frac12-\alpha)\big)}}~.
\end{equation}
$R_{\mathrm{Z}}$ is interpreted as the radius of the $S^2$ conformal manifold, so that the Zamolodchikov metric reads
\begin{equation}
\label{eq_Zamolodchikov_metric}
(ds)^2
=R_{\mathrm Z}^2
\big((d\uptheta)^2+\sin^2\uptheta\,(d\upphi)^2\big)~.
\end{equation}

\section{Defect 1-point functions}
\label{sec_defect 1pt funct}

To understand how $\text{QED}$ responds to the presence of the defect, we examine the vacuum expectation values of various operators in the bulk. Equivalently, we study the 1-point functions of these operators on $H^3\times S^1$.

We start with the axial current operator, whose conservation is violated by the ABJ anomaly. On $H^3\times S^1$, this operator is defined by
\begin{equation}
    J_{\mathrm{a}}{}^{M}\equiv -i \bar{\Psi}\gamma^5\gamma^{M}\Psi~.
\end{equation}

The isometries of $\partial H^3$ require the vacuum expectation values of $J_{\mathrm{a}}{}^z$ and $J_{\mathrm{a}}{}^{\bar{z}}$ to vanish. As we explain in Section~\ref{sec_chiral twist defects in QED}, the reflection symmetry further forbids a nonzero vacuum expectation value of $J_{\mathrm{a}}{}^\rho$, leaving a single potentially nonzero 1-point function:
\begin{equation}
\label{eq_CJ def}
    C_{J_\mathrm{a}}\equiv\langle J_{\mathrm{a},\,\theta}\rangle=\frac{1}{2\pi}\lim_{\epsilon\to 0}\sum_{r\in \mathbb{Z}+\frac{1}{2}}\Big(\langle \bar{\psi}^{(r)}_{\text{L}}\psi_\text{L}^{(r)}\rangle+\langle \bar{\psi}^{(r)}_{\text{R}}\psi_\text{R}^{(r)}\rangle\Big)~.
\end{equation}
The tree-level value of $C_{J_\mathrm{a}}$, which we denote by $C_{J_\mathrm{a};\,0}$, can be computed using the spinor mode propagators in Sections \ref{app_sec massive spinor modes} and \ref{app_sec massless spinor modes}.

For stable twist defects, the coincident-point limit of the propagator \eqref{eq_AdS massive spinor prop L} yields
\begin{equation}
\mathtoolsset{multlined-width=0.9\displaywidth}
\begin{multlined}
\langle \bar{\psi}_{\text{L}}^{(r)}\psi_{\text{L}}^{(r)} \rangle_0=\frac{2s}
{(4\pi)^{\frac32+\epsilon}}
\frac{\Gamma\big(-\frac12-\epsilon\big)\Gamma\big(\beta |r-\alpha|+\frac32+\epsilon\big)}{\Gamma\big(\beta |r-\alpha|-\frac12-\epsilon\big)}\hfill\\
\phantom{\langle \bar{\psi}_{\text{L}}^{(r)}\psi_{\text{L}}^{(r)} \rangle_0}=-\frac{s}{2\pi }\Big[\big(\beta^2+O(\epsilon)\big)|r-\alpha|^{2+2\epsilon}-\big(\frac{1}{4}+O(\epsilon)\big)|r-\alpha|^{2\epsilon}\hfill\\
\hfill -\big(\frac{17\epsilon}{480\beta^2}+O(\epsilon^2)\big)|r-\alpha|^{2\epsilon-2}+O(\epsilon|r-\alpha|^{2\epsilon-4})\Big]~, 
\end{multlined}
\end{equation}
whereas those of the right-handed spinor propagators follow from \eqref{eq_AdS massive spinor prop R}. Summing over the Kaluza--Klein modes $r\in\mathbb{Z}+\frac{1}{2}$ with zeta-function regularization, we obtain
\begin{equation}
\label{eq_CJ0 stable}
C_{J_\mathrm{a};\,0}^{\mathrm{stable}}=\frac{\alpha}{12\pi^{2}}
\big(3+\beta^{2}(1-4\alpha^{2})\big)~.
\end{equation}
For paired twist defects, we instead take the coincident-point limit of the mixed propagator \eqref{eq_AdS mixed spinor prop}:
\begin{equation}
\label{eq_mixed coincident pt}
\begin{pmatrix}
\langle \bar \psi_\text{L}^{(\frac{1}{2})}
\psi_\text{L}^{(\frac{1}{2})}\rangle_0
&
\langle \bar \psi_\text{L}^{(\frac{1}{2})}
\psi_\text{R}^{(-\frac{1}{2})}\rangle_0
\\
\langle \bar \psi_\text{R}^{(-\frac{1}{2})}
\psi_\text{L}^{(\frac{1}{2})}\rangle_0
&
\langle \bar \psi_\text{R}^{(-\frac{1}{2})}
\psi_\text{R}^{(-\frac{1}{2})}\rangle_0
\end{pmatrix}=\frac{1-\beta^2(1-2\alpha)^2}{8\pi}
\begin{pmatrix}
\cos\uptheta & e^{-i\upphi}\sin\uptheta \\
e^{i\upphi}\sin\uptheta & -\cos\uptheta
\end{pmatrix}
+O(\epsilon)~.
\end{equation}
In contrast to the stable case, $\langle \bar \psi_\text{L}^{(1/2)}\psi_\text{L}^{(1/2)}\rangle_0$ and $\langle \bar \psi_\text{R}^{(-1/2)}\psi_\text{R}^{(-1/2)}\rangle_0$ cancel each other, so we find
\begin{equation}
\label{eq_CJ0 paired}
C_{J_\mathrm{a};\,0}^{\mathrm{paired}}=\frac{1-2\alpha}{24\pi^2}
\big(\beta^2(4\alpha^2-4\alpha+3)-3\big)~.
\end{equation}

We next consider the stress-energy tensor $T_{MN}$ on $H^3\times S^1$. As in \eqref{eq_vev CTCE}, the nonvanishing components of $\langle T_{MN}\rangle$ can be parametrized as
\begin{equation}
\label{eq_CTCE def}
    \langle T_{\rho\rho}\rangle=-\frac{C_E+C_T}{\rho^2}~,~~\langle T_{z\bar{z}}\rangle=-\frac{C_{E}}{2\rho^2}~,~~\langle T_{\theta\theta}\rangle=\frac{3(C_E+C_T)}{\beta^2}~.
\end{equation}
We denote their tree-level values by $C_{E;\,0}$ and $C_{T;\,0}$, respectively. The trace anomaly $C_{T;\,0}$ is determined by the geometric responses of free theories to the background Weyl tensors and Euler density. Both of these geometric quantities vanish on $H^3\times S^1$, and we conclude 
\begin{equation}
\label{eq_tree level trace}
    C_{T;\,0}=0~.
\end{equation}

Using the Kaluza-Klein mode expansion, we find 
\begin{equation}
\label{eq_T KK expansion}
\mathtoolsset{multlined-width=0.9\displaywidth}
\begin{multlined}
C_T+C_E=\frac{\beta^2}{6\pi}\lim_{\epsilon\to 0}\Big[ \frac{2\beta}{e^2}\big(\sum_{n\in \mathbb{N}^+}
    n^2\langle W_\mu^{(-n)}W^{(n)\mu}\rangle\big)\hfill\\
    \hfill-\sum_{r\in \mathbb{Z}+\frac{1}{2}}\big((r-\alpha)\langle\bar{\psi}_\text{L}^{(r)}\psi_\text{L}^{(r)}\rangle\big)+\sum_{r\in \mathbb{Z}+\frac{1}{2}}\big((r+\alpha)\langle\bar{\psi}_\text{R}^{(r)}\psi_\text{R}^{(r)}\rangle\big)\Big]~.
\end{multlined}
\end{equation}
Given \eqref{eq_tree level trace}, we can compute the tree-level energy density $C_{E;\,0}$ from the coincident-point limits of the propagators in Sections~\ref{app_sec massive vector modes}, \ref{app_sec massive spinor modes} and~\ref{app_sec massless spinor modes}. For the massive vector modes $W_\mu^{(n)}$, we find
\begin{equation}
\mathtoolsset{multlined-width=0.9\displaywidth}
\begin{multlined}
        \langle W_\mu^{(-n)}W^{(n)\mu}\rangle_0
    =\frac{2(1+\epsilon)e^2}
    {(4\pi)^{\frac32+\epsilon}}(u_n^2-(1+\epsilon)^2)
    \frac{\Gamma\big(-\frac12-\epsilon\big)\Gamma\big(u_n+\epsilon\big)}
    {\Gamma\big(u_n+1-\epsilon\big)}\hfill\\
  \phantom{\langle W_\mu^{(-n)}W^{(n)\mu}\rangle_0}  =-\frac{e^2}{2\pi}
\Big[
        \big(\beta+O(\epsilon)\big)n^{1+2\epsilon}
        -\big(\frac{1}{\beta}+O(\epsilon)\big)n^{2\epsilon-1}
        \hfill\\
        \hfill+\big(\frac{11\epsilon}{60\beta^3}+O(\epsilon^2)\big)n^{2\epsilon-3}+O(\epsilon n^{2\epsilon-5})\Big]~.
\end{multlined}
\end{equation}
It follows from zeta-function regularization that
\begin{equation}
\label{eq_CE0 stable}
    C_{E;\,0}^{\mathrm{stable}}=-\frac{1}{12\pi^2}
\Big[
\beta^4\Big(\alpha^4-\frac{\alpha^2}{2}+\frac{11}{240}\Big)
-\frac{\beta^2}{2}\Big(\alpha^2-\frac{5}{12}\Big)
-\frac{61}{240}
\Big]~,
\end{equation}
and correspondingly
\begin{equation}
\label{eq_CE0 paired}
    C_{E;\,0}^{\mathrm{paired}}=-\frac{1}{12\pi^2}\Big[
\beta^4\Big(\alpha^4-2\alpha^3+\frac{5}{2}\alpha^2
-\frac{3}{2}\alpha+\frac{71}{240}\Big)-\frac{\beta^2}{2}\Big(\alpha^2-\alpha+\frac{1}{12}\Big)
-\frac{61}{240}\Big]~.
\end{equation}

\begin{figure}[thb]
\centering
\includegraphics[width=1\textwidth]{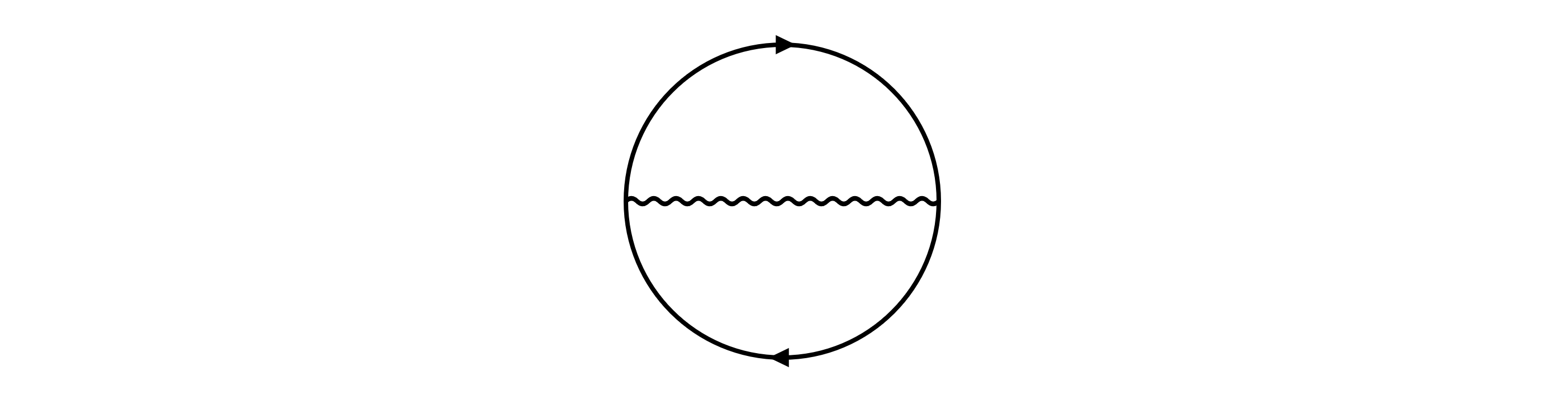}
  \caption{\label{pic_sunset}The sunset Feynman diagram.} 
\end{figure}

In the rest of this appendix, we compute the 1-loop corrections to the vacuum expectation values defined in \eqref{eq_CJ def} and \eqref{eq_CTCE def}. These corrections are given by the sunset diagrams in Figure~\ref{pic_sunset}.

\subsection{Stable twist defects}

Let us start with the stable twist defects at the fixed point $\upeta=0$. We denote the sum of the dimensionally regularized sunset integrals by
\begin{equation}
\label{eq_complete sunset intergral def}
    \Sigma\equiv 2\lim_{\epsilon\to 0}\sum_{r\in \mathbb{Z}+\frac{1}{2}}\Big(\Sigma_{\phi}^{(r)}+\Sigma_{a}^{(r)}+\sum_{n \in \mathbb{N}^+}\Sigma_{W^{(n)}}^{(r)}\Big)+\Sigma_{\mathrm{ct}}~.
\end{equation}
Here, $\Sigma_{\phi}^{(r)}$ denotes the contribution from the exchange of the holonomy mode $\phi$, with the left-handed spinor mode $\psi_{\mathrm L}^{(r)}$ running in the loop. Likewise, $\Sigma_{a}^{(r)}$ and $\Sigma_{W^{(n)}}^{(r)}$ denote the corresponding contributions from the exchange of the gauge mode $a_\mu$ and the massive vector mode $W_{\mu}^{(n)}$, respectively. For the stable twist defects, \eqref{eq_AdS massive spinor prop R} relates the right-handed propagators to the left-handed ones. We have accounted for both spinor modes by including the factor of $2$ in \eqref{eq_complete sunset intergral def}. Finally, $\Sigma_{\mathrm{ct}}$ denotes the counterterm contribution on $H^3\times S^1$ \cite{Hung:2014npa, Herzog:2015ioa}, which we specify below.

We first examine the channel mediated by the holonomy mode $\phi$ introduced in Section \ref{app_sec_holonomy mode}. The corresponding sunset Feynman integrals for the left-handed spinor modes are given by
\begin{equation}
\label{eq_phi sunset def}
\mathtoolsset{multlined-width=0.9\displaywidth}
\begin{multlined}
    \Sigma_{\phi}^{(r)}\equiv \frac{\beta^2}{8\pi^2}\int d^{3+2\epsilon}X_2\,\langle \phi(X_1)\phi(X_2)\rangle_{0}\hfill\\
    \hfill\times \tr{\langle \psi_\text{L}^{(r)} (X_1)\bar{\psi}_\text{L}^{(r)}(X_2)\rangle_0\,\langle \psi_\text{L}^{(r)} (X_2)\bar{\psi}_\text{L}^{(r)}(X_1)\rangle_0}~.
\end{multlined}
\end{equation}
We evaluate this integral using the Källén--Lehmann representation on $H^{3+2\epsilon}$ \cite{Fitzpatrick:2010zm, Fitzpatrick:2011hu, Cacciatori:2024zbe}. The result admits a closed-form expression in terms of the generalized hypergeometric function ${}_3F_2$ and the digamma function $\bmpsi$ as
\begin{equation}
\label{eq_phi sunset result 1}
\mathtoolsset{multlined-width=0.9\displaywidth}
\begin{multlined}
    \Sigma_{\phi}^{(r)}=-\frac{2e^2 \beta}
{(4\pi)^{4+2\epsilon}}\Gamma\big(-\frac12-\epsilon\big)^2
\frac{\Gamma\big(\beta|r-\alpha|+\frac32+\epsilon\big)}{\Gamma\big(\beta|r-\alpha|-\frac12-\epsilon\big)}\hfill\\
\phantom{\Sigma_{\mathrm L;\phi}^{(r)}=}\times \Big\{\frac{
\Gamma\big(\beta|r-\alpha|+\frac32+\epsilon\big)}{2(1+2\epsilon)\Gamma\big(\beta|r-\alpha|+\frac12-\epsilon\big)}\hfill\\
\hfill\times \Big[\pFq{3}{2}
{1,1,-1-2\epsilon}
{\beta|r-\alpha|+\frac12-\epsilon,-2\epsilon}
{1}
-
\pFq{3}{2}
{1,-1-2\epsilon,-1-2\epsilon}
{\beta|r-\alpha|+\frac12-\epsilon,-2\epsilon}
{1}\Big]\\
+\Gamma\big(2+2\epsilon\big)
\Big[
\bmpsi\big(\beta|r-\alpha|+\frac32+\epsilon\big)
-
\bmpsi\big(\beta|r-\alpha|-\frac12-\epsilon\big)
\Big]\Big\}~.
\end{multlined}
\end{equation}
We introduce the shorthand
\begin{equation}
    g_a(x)\equiv 2\bmpsi(x+a)-2\ln{x}=\frac{2a-1}{x}+\frac{a-a^2-\frac{1}{6}}{x^2}+O(x^{-3})~,
\end{equation}
such that the expansion of \eqref{eq_phi sunset result 1} around $\epsilon=0$ reads
\begin{equation}
\label{eq_phi sunset limit}
\mathtoolsset{multlined-width=0.9\displaywidth}
\begin{multlined}
    \Sigma_{\phi}^{(r)}=-\frac{e^2\beta}
{32\pi^3}(\beta|r-\alpha|)^{4\epsilon}\Big\{\Big(\beta^2|r-\alpha|^2-\frac{1}{4}\Big) \Big[\frac{1}{2\epsilon}+g_{\frac{1}{2}}\big(\beta|r-\alpha|\big)+\gamma_E
\hfill\\
-\ln\pi-\frac32+\epsilon\Big(g_{\frac{1}{2}}\big(\beta|r-\alpha|\big)+\gamma_E-\ln\pi-\frac32\Big)^2+\frac{\epsilon}{4}(\pi^2+7)\Big]-1\\
\hfill-2\epsilon\Big(g_{\frac{1}{2}}\big(\beta|r-\alpha|\big)+\gamma_E-\ln\pi-\frac12\Big)+O(\epsilon^2)\Big\}\\
\phantom{\Sigma_\phi^{(r)}=}-\frac{e^2\beta}
{16\pi^3} (\beta|r-\alpha|)^{2\epsilon}\Big\{\beta|r-\alpha|+\epsilon\Big[\beta|r-\alpha|g_{\frac{1}{2}}\big(\beta|r-\alpha|\big)\hfill\\
-2\beta|r-\alpha|(\ln{\pi}+1)+\Big(\beta^2|r-\alpha|^2-\frac{1}{4}\Big)\bmpsi^{(1)}\big(\beta|r-\alpha|+\frac{1}{2}\big)\Big]+O(\epsilon^2)\Big\}~.
\end{multlined}
\end{equation}

The gauge-mode channel of the sunset integral for the spinor modes $\psi_{\mathrm L}^{(r)}$ is given by
\begin{equation}
\label{eq_a sunset def}
\mathtoolsset{multlined-width=0.9\displaywidth}
\begin{multlined}
    \Sigma_{a}^{(r)}\equiv -\frac{1}{2}\int d^{3+2\epsilon}X_2\,\langle a_\mu(X_1)a_\nu(X_2)\rangle_{0}\hfill\\
    \hfill\times\rho_1\rho_2\,\tr{\upsigma^\mu\,\langle \psi_\text{L}^{(r)} (X_1)\bar{\psi}_\text{L}^{(r)}(X_2)\rangle_0\,\upsigma^\nu\, \langle \psi_\text{L}^{(r)} (X_2)\bar{\psi}_\text{L}^{(r)}(X_1)\rangle_0}~.
\end{multlined}
\end{equation}
For the purpose of evaluating this integral, the propagators \eqref{app_eq_a prop 1}--\eqref{app_eq_a prop 4} and \eqref{eq_gauge mode NFY prop} are equivalent. Using \eqref{eq_gauge mode NFY prop} for simplicity, we find that 
\begin{equation}
\label{eq_a sunset result}
\mathtoolsset{multlined-width=0.9\displaywidth}
\begin{multlined}
    \Sigma_{ a}^{(r)}=\frac{e^2\beta}
{2^{\frac{5}{2}}(2\pi)^{\frac72+2\epsilon}}
\frac{\Gamma\big(-\frac12-\epsilon\big)\Gamma\big(\beta|r-\alpha|+\frac12+\epsilon\big)}
{\Gamma\big(1-\epsilon\big)\Gamma\big(\beta|r-\alpha|+\frac12-\epsilon\big)}\hfill\\
\times \Big\{-2\epsilon\beta|r-\alpha|
+\Big(
\beta^2|r-\alpha|^2
-\big(\frac12+\epsilon\big)^2\Big)\times \Big[ \bmpsi\big(
\beta|r-\alpha|+\frac12+\epsilon
\big)\\
-\bmpsi\big(
\beta|r-\alpha|+\frac12-\epsilon
\big)+(1+\epsilon)\Gamma\big(-2\epsilon\big)
\frac{\Gamma\big(\beta|r-\alpha|+\frac12+\epsilon\big)}
{\Gamma\big(\beta|r-\alpha|+\frac12-\epsilon\big)}\Big]\Big\}~.
\end{multlined}
\end{equation}
Expanding \eqref{eq_a sunset result} around $\epsilon=0$, we obtain
\begin{equation}
\label{eq_a sunset limit}
\mathtoolsset{multlined-width=0.9\displaywidth}
\begin{multlined}
   \Sigma_{a}^{(r)}=\frac{e^2\beta }
{32\pi^3}(\beta|r-\alpha|)^{4\epsilon}\Big\{\Big(\beta^2|r-\alpha|^2-\frac14\Big)\Big[\frac{1}{2\epsilon}
+g_{\frac{1}{2}}\big(\beta|r-\alpha|\big)
+\gamma_E-\ln\pi-\frac12\\
+\epsilon\Big(
g_{\frac{1}{2}}\big(\beta|r-\alpha|\big)
+\gamma_E-\ln\pi-\frac12
\Big)^2+\frac{\epsilon}{4}(\pi^2+3)\Big]-\frac12\\
\hfill-\epsilon\Big(
g_{\frac{1}{2}}\big(\beta|r-\alpha|\big)
+\gamma_E-\ln\pi\Big)
+O(\epsilon^2)\Big\}\\
\phantom{\Sigma_\phi^{(r)}=}+
\frac{e^2\beta }
{16\pi^3}(\beta|r-\alpha|)^{2\epsilon}\Big\{\epsilon\Big[\beta|r-\alpha|
\hfill\\
\hfill-\Big(\beta^2|r-\alpha|^2-\frac14\Big)
\bmpsi^{(1)}\big(
\beta|r-\alpha|+\frac12
\big)\Big]+O(\epsilon^2)\Big\}~.\\
\end{multlined}
\end{equation}
Interestingly, the $1/\epsilon$-pole term in \eqref{eq_phi sunset limit}  cancels with that of \eqref{eq_a sunset limit}~:
\begin{equation}
\label{eq_cancel}
\mathtoolsset{multlined-width=0.9\displaywidth}
\begin{multlined}
\Sigma_{\phi}^{(r)}+\Sigma_{a}^{(r)}=\frac{e^2\beta}{32\pi^3}
\big(\beta|r-\alpha|\big)^{4\epsilon}\Big\{
\Big(\beta^2|r-\alpha|^2+\frac14\Big)\hfill\\
\hfill\times \Big[1+2\epsilon\Big(
g_{\frac12}\bigl(\beta|r-\alpha|\bigr)
+\gamma_E-\ln\pi-\frac32\Big)\Big]
+\frac{\epsilon}{2}
+O(\epsilon^2)
\Big\}\\
-
\frac{e^2\beta}{16\pi^3}
\big(\beta|r-\alpha|\big)^{2\epsilon}
\Big\{
\beta|r-\alpha|
\Big[1+\epsilon\Big(
g_{\frac12}\big(\beta|r-\alpha|\big)
-2\ln\pi-3
\Big)\Big]\\
+2\epsilon
\Big(\beta^2|r-\alpha|^2-\frac14\Big)
\bmpsi^{(1)}\!\big(\beta|r-\alpha|+\frac12\big)
+O(\epsilon^2)
\Big\}~.
\end{multlined}
\end{equation}

Next, we turn to the channel mediated by the massive vector mode $W_{\mu}^{(n)}$ introduced in Section~\ref{app_sec massive vector modes}. For each $n\in \mathbb{N}^+$, the interaction vertices in \eqref{eq_QED action dim reg} couple the spinor mode $\psi_{\mathrm{L}}^{(r)}$ to the modes $\psi_{\mathrm{L}}^{(r+n)}$ and $\psi_{\mathrm{L}}^{(r-n)}$. The corresponding sunset integral reads
\begin{equation}
\label{eq_W sunset def}
\mathtoolsset{multlined-width=0.9\displaywidth}
\begin{multlined}
\Sigma_{W^{(n)}}^{(r)}=-\frac{\beta}{4\pi}
\int d^{3+2\epsilon}X_2\,
\langle W_\mu^{(n)}(X_1)W_\nu^{(-n)}(X_2)\rangle_0\hfill\\
\times\rho_1\rho_2\,\Big[
\tr{\upsigma^\mu\langle\psi_{\mathrm L}^{(r)}(X_1)\bar\psi_{\mathrm L}^{(r)}(X_2)\rangle_0\,
\upsigma^\nu\langle\psi_{\mathrm L}^{(r+n)}(X_2)\bar\psi_{\mathrm L}^{(r+n)}(X_1)\rangle_0}\\
\hfill+\tr{\upsigma^\mu\langle\psi_{\mathrm L}^{(r)}(X_1)\bar\psi_{\mathrm L}^{(r)}(X_2)\rangle_0\,
\upsigma^\nu\langle\psi_{\mathrm L}^{(r-n)}(X_2)\bar\psi_{\mathrm L}^{(r-n)}(X_1)\rangle_0}\Big]~.
\end{multlined}
\end{equation}
The integrand in \eqref{eq_W sunset def} can be expanded in powers of $w$ and $(1-w)$ and integrated term by term, with each term yielding an Euler beta function. To our knowledge, this integral does not admit a closed form. We can nevertheless expand the integral around $\epsilon=0$. For $n<|r|$, we obtain
\begin{equation}
\label{eq_W sunset n<r}
\mathtoolsset{multlined-width=0.9\displaywidth}
\begin{multlined}
\Sigma_{W^{(n)}}^{(r)}
=\frac{e^2\beta}{16\pi^3}(\beta|r-\alpha|)^{4\epsilon}
\Big\{
\big(\beta^2|r-\alpha|^2+\frac14\big)
\Big[1+2\epsilon\big(
g_{\frac12}\big(\beta|r-\alpha|\big)+\gamma_E-\ln\pi
\big)\Big]\hfill\\
+\epsilon\Big(\beta^2|r-\alpha|^2+\frac14\Big)
\Big[\bmpsi\big(\beta(|r-\alpha|+n)+\tfrac12\big)+\bmpsi\big(\beta(|r-\alpha|-n)+\tfrac12\big)\\
-2\bmpsi\big(\beta|r-\alpha|+\tfrac12\big)\Big]-\epsilon\Big(3\beta^2|r-\alpha|^2+\frac14\Big)+\epsilon\beta^2 n|r-\alpha|\\
\times\Big[\bmpsi\big(\beta(|r-\alpha|+n)+\tfrac12\big)
-\bmpsi\big(\beta(|r-\alpha|-n)+\tfrac12\big)\Big]
+O(\epsilon^2)\Big\}\\
\phantom{\Sigma_{W^{(n)}}^{(r)}
=}+\frac{e^2\beta}{16\pi^3}(\beta^2 n|r-\alpha|)^{2\epsilon}
\Big\{
\epsilon\Big(\beta^2|r-\alpha|^2+\frac14\Big)
\Big[\bmpsi\big(\beta(|r-\alpha|+n)+\tfrac12\big)\hfill\\
-\bmpsi\big(\beta(|r-\alpha|-n)+\tfrac12\big)\Big]
+\epsilon\beta^2 n|r-\alpha|
\Big[\bmpsi\big(\beta(|r-\alpha|+n)+\tfrac12\big)\\
+\bmpsi\big(\beta(|r-\alpha|-n)+\tfrac12\big)
-2\bmpsi\big(\beta|r-\alpha|+\tfrac12\big)-2\Big]
+O(\epsilon^2)\Big\}~.
\end{multlined}
\end{equation}
For $n>|r|$, on the other hand, we find
\begin{equation}
\label{eq_W sunset n>r}
\mathtoolsset{multlined-width=0.9\displaywidth}
\begin{multlined}
\Sigma_{W^{(n)}}^{(r)}
=\frac{e^2\beta}{16\pi^3}(n\beta)^{4\epsilon}
\Big\{
\Big(\beta^2|r-\alpha|^2+\frac14\Big)
\Big[1+2\epsilon\Big(g_0(n\beta)+\frac{1}{2n\beta}
+\gamma_E-\ln\pi\Big)\Big]\hfill\\
+\epsilon\Big(\beta^2|r-\alpha|^2+\frac14\Big)
\Big[\bmpsi\big(\beta(n+|r-\alpha|)+\tfrac12\big)
+\bmpsi\big(\beta(n-|r-\alpha|)+\tfrac12\big)\\
-2\bmpsi(n\beta)\Big]+\frac{\epsilon}{(n\beta)^2}\Big(\beta^2|r-\alpha|^2+\frac{(n\beta)^2}{2}-\frac14-4\beta^4n^2|r-\alpha|^2-(n\beta)^4\Big)\\
+\epsilon\beta^2 n|r-\alpha|
\Big[\bmpsi\big(\beta(n+|r-\alpha|)+\tfrac12\big)
-\bmpsi\big(\beta(n-|r-\alpha|)+\tfrac12\big)\Big]
+O(\epsilon^2)\Big\}\\
+\frac{e^2\beta}{16\pi^3}(\beta^2 n|r-\alpha|)^{2\epsilon}
\Big\{
\epsilon\Big(\beta^2|r-\alpha|^2+\frac14\Big)
\Big[\bmpsi\big(\beta(n+|r-\alpha|)+\tfrac12\big)\\
-\bmpsi\big(\beta(n-|r-\alpha|)+\tfrac12\big)\Big]+\epsilon\beta^2 n|r-\alpha|
\Big[\bmpsi\big(\beta(n+|r-\alpha|)+\tfrac12\big)\\
\hfill+\bmpsi\big(\beta(n-|r-\alpha|)+\tfrac12\big)
-2\bmpsi(n\beta)-\frac{1}{n\beta}-\frac{1}{(n\beta)^2}\Big]
+O(\epsilon^2)\Big\}~.
\end{multlined}
\end{equation}
Combining \eqref{eq_cancel}, \eqref{eq_W sunset n<r}, and \eqref{eq_W sunset n>r} with zeta-function regularization, we arrive at
\begin{equation}
\label{eq_Sigma without ct}
\mathtoolsset{multlined-width=0.9\displaywidth}
\begin{multlined}
   2\lim_{\epsilon\to 0}\sum_{r\in \mathbb{Z}+\frac{1}{2}}\Big(\Sigma_{\phi}^{(r)}+\Sigma_{a}^{(r)}+\sum_{n \in \mathbb{N}^+}\Sigma_{W^{(n)}}^{(r)}\Big)\\
   \hfill=\frac{e^2}{8\pi^3}
\Big[
\beta^3\Big(\frac{\alpha^4}{2}-\frac{\alpha^2}{4}+\frac{5}{288}\Big)
+\beta^2\Big(\alpha^2-\frac{1}{12}\Big)
-\frac{\beta}{4}\Big(\alpha^2-\frac{7}{36}\Big)
-\frac{7}{12}+\frac{29}{288\beta}
\Big]~.
\end{multlined}
\end{equation}

Finally, we consider the 1-loop contribution from local curvature counterterms.
The isometry of $H^3\times S^1$ indicates that the local geometrical
invariants are constant, and that their integrals are proportional to the volume
of $H^3\times S^1$. In \eqref{eq_complete sunset intergral def}, we integrated over the point $X_2\in H^3$ while keeping the other point $X_1$ fixed. The counterterm contribution per unit volume of $H^3$ therefore gives
\begin{equation}
    \Sigma_{\mathrm{ct}}\propto \vol{S^1}=\frac{2\pi}{\beta}~,
\end{equation}
with a coefficient independent of $\alpha$. For reasons that will become clear shortly, we choose $\Sigma_{\mathrm{ct}}$ such that
\begin{equation}
\label{eq_sigma result}
    \Sigma=\frac{e^2}{8\pi^3}
\Big[
\beta^3\Big(\frac{\alpha^4}{2}-\frac{\alpha^2}{4}+\frac{5}{288}\Big)
+\beta^2\Big(\alpha^2-\frac{1}{12}\Big)
-\frac{\beta}{4}\Big(\alpha^2-\frac{7}{36}\Big)
-\frac{7}{12}-\frac{19}{288\beta}
\Big]~.
\end{equation}

The 1-loop corrections to the vacuum expectation values follow from derivatives of the dimensionally regularized sunset integral $\Sigma$. We first note that $\Sigma$ has no $1/\epsilon$ pole, so the trace of the stress-energy tensor receives no contribution at this order:
\begin{equation}
    C_{T;\,1}^{\mathrm{stable}}=0~.
\end{equation}
Differentiating $\Sigma$ with respect to $\alpha$ at fixed $\beta$ gives the 1-loop
correction to the axial current \eqref{eq_CJ def}~:
\begin{equation}
    C_{J_{\mathrm a};\,1}^{\mathrm{stable}}
    =\frac{1}{2\pi\beta}\partial_\alpha\Sigma
    =\frac{e^2\alpha}{32\pi^4}
    \Big(\beta^2(4\alpha^2-1)+4\beta-1\Big)~.
\end{equation}
Similarly, varying $\beta$ at fixed $\alpha$ gives the 1-loop correction
to the energy density \eqref{eq_CTCE def}~:
\begin{equation}
\mathtoolsset{multlined-width=0.9\displaywidth}
\begin{multlined}
    C_{E;\, 1}^{\mathrm{stable}}
    =\frac{\beta^2}{6\pi}\partial_\beta\Sigma
    =\frac{e^2}{48\pi^4}
    \Big[3\beta^4\Big(\frac{\alpha^4}{2}-\frac{\alpha^2}{4}
    +\frac{5}{288}\Big)\hfill\\
    \hfill
    +2\beta^3\Big(\alpha^2-\frac{1}{12}\Big)
    -\frac{\beta^2}{4}\Big(\alpha^2-\frac{7}{36}\Big)+\frac{19}{288}\Big]~.
\end{multlined}
\end{equation}
Our choice of $\Sigma_{\mathrm{ct}}$ ensures that $C_{E;\, 1}^{\mathrm{stable}}=0$ when $\alpha=0$ and $\beta=1$, as required for the trivial defect in flat space.

\subsection{Paired twist defects}

We now turn to the paired twist defects, for which the propagators between the spinor modes $\psi_{\mathrm{L}}^{(1/2)}$ and $\psi_{\mathrm{R}}^{(-1/2)}$ are given by \eqref{eq_AdS mixed spinor prop}. When $\uptheta=0$ or $\uptheta=\pi$, the left-handed and right-handed spinor modes remain decoupled. In these cases, the sunset Feynman integrals can be conveniently computed by averaging \eqref{eq_sigma result} with its analytically continued branch. We denote the sunset Feynman integrals for the paired twist defects by $\tilde{\Sigma}$ and find
\begin{equation}
\mathtoolsset{multlined-width=0.9\displaywidth}
\begin{multlined}
    \tilde{\Sigma}\big|_{\uptheta=0,\pi}=\frac{1}{2}\Big(\Sigma(\alpha)+\Sigma(\alpha-1)\Big)=\frac{e^2}{8\pi^3}\Big[\beta^3\Big(\frac{\alpha^4}{2} - \alpha^3 + \frac{5\alpha^2}{4}
    - \frac{3\alpha}{4} + \frac{41}{288}\Big)\hfill\\
    \hfill+ \beta^2\Big(\alpha^2 - \alpha + \frac{5}{12}\Big)- \frac{\beta}{4}\Big(\alpha^2 - \alpha + \frac{11}{36}\Big)
- \frac{7}{12} - \frac{19}{288\beta}\Big]~.
\end{multlined}
\end{equation}

For the defect couplings $0<\uptheta <\pi$, we compute the mixed sunset integral in the holonomy mode channel:
\begin{equation}
\label{eq_RG mix loop}
\mathtoolsset{multlined-width=0.9\displaywidth}
\begin{multlined}
    \Sigma_{\mathrm{LR}}\equiv \frac{\beta^2}{8\pi^2}\int d^{3+2\epsilon}X_2\,\langle \phi(X_1)\phi(X_2)\rangle_{0}\hfill\\
    \hfill\times \tr{\langle \psi_\text{L}^{(\frac{1}{2})} (X_1)\bar{\psi}_\text{R}^{(-\frac{1}{2})}(X_2)\rangle_0\,\langle \psi_\text{R}^{(-\frac{1}{2})} (X_2)\bar{\psi}_\text{L}^{(\frac{1}{2})}(X_1)\rangle_0}~.
\end{multlined}
\end{equation}
This integral admits a closed form in terms of the generalized hypergeometric functions ${}_3F_2$ and ${}_4F_3$~:
\begin{equation}
\mathtoolsset{multlined-width=0.9\displaywidth}
\begin{multlined}
    \Sigma_{\mathrm{LR}}=\frac{e^2\beta\sin^2\uptheta \cos^2\big(\pi\beta(\tfrac12-\alpha)\big)}{(4\pi)^{4+2\epsilon}\Gamma\big(\frac32+\epsilon\big)^2}\Gamma\big(\frac32+\epsilon+\beta(\tfrac12-\alpha)\big)^2\Gamma\big(\frac32+\epsilon-\beta(\frac12-\alpha)\big)^2
\hfill\\
 \phantom{ \Sigma_{\mathrm{LR}}=}\times \Big\{\frac{\Gamma\big(2+2\epsilon\big)
  \Gamma\big(\frac12+\beta(\frac12-\alpha)\big)
  \Gamma\big(\frac32+\epsilon-\beta(\frac12-\alpha)\big)
  }{
  (1+\epsilon)\Gamma\big(\tfrac52+2\epsilon-\beta(\frac12-\alpha)\big)\Gamma\big(\frac32+\epsilon+\beta(\frac12-\alpha)\big)}\hfill\\
  \hfill\times\pFq{3}{2}
  {1+\epsilon,\;1+\epsilon,\;
   \tfrac32+\epsilon-\beta\left(\tfrac12-\alpha\right)}
  {2+\epsilon,\;
   \tfrac52+2\epsilon-\beta\left(\tfrac12-\alpha\right)}
  {1}\\
  \phantom{ \Sigma_{\mathrm{LR}}=}-
\frac{1}{
  2(\frac12+\beta(\frac12-\alpha))
   (\frac32+\epsilon+\beta(\frac12-\alpha))
}\hfill\\
\hfill\times \pFq{4}{3}
  {1,\;
   \tfrac32+\epsilon+\beta\left(\tfrac12-\alpha\right),\;
   \tfrac32+\epsilon+\beta\left(\tfrac12-\alpha\right),\;
   2+\epsilon}
  {\tfrac52+\epsilon+\beta\left(\tfrac12-\alpha\right),\;
   \tfrac32+\beta\left(\tfrac12-\alpha\right),\;
   3+2\epsilon}
  {1}\Big\}\\
  \phantom{ \Sigma_{\mathrm{LR}}}=\frac{e^2\beta\sin^2\uptheta}{256\pi^3}
\Big(1-\beta^2(1-2\alpha)^2\Big)
\Big(
    H^{(1)}_{\tfrac12+\beta(\tfrac12-\alpha)}
    +H^{(1)}_{\tfrac12-\beta(\tfrac12-\alpha)}-1
\Big)+O(\epsilon)~.\hfill\\  
\end{multlined}
\end{equation}
In \eqref{eq_QED action dim reg}, the interaction vertices coupling the holonomy mode to the left-handed and right-handed spinor modes come with opposite signs, while those of the gauge mode and the massive vector mode come with the same sign. A bit of linear algebra shows that $\tilde{\Sigma}$ depends on $\uptheta$ only through $\Sigma_{\mathrm{LR}}$:
\begin{equation}
    \tilde{\Sigma}=\frac{1}{2}\Big(\Sigma(\alpha)+\Sigma(\alpha-1)\Big)-4 \lim_{\epsilon\to 0}\Sigma_{\mathrm{LR}}~.
\end{equation}
For the $\mathcal{C}$-symmetric fixed point, where $\uptheta=\frac{\pi}{2}$, we find 
\begin{equation}
\mathtoolsset{multlined-width=0.9\displaywidth}
\begin{multlined}
    \Tilde{\Sigma}\big|_{\uptheta=\frac{\pi}{2}}=\frac{e^2}{8\pi^3}\Big[\beta^3\Big(\frac{\alpha^4}{2} - \alpha^3 + \frac{5\alpha^2}{4}
    - \frac{3\alpha}{4} + \frac{41}{288}\Big)\hfill\\
         + \beta^2\Big(\alpha^2 - \alpha + \frac{5}{12}\Big)- \frac{\beta}{4}\Big(\alpha^2 - \alpha + \frac{11}{36}\Big)
- \frac{7}{12} - \frac{19}{288\beta} \\
    \hfill-\frac{\beta}{8}\Big(1-\beta^2(1-2\alpha)^2\Big)\Big(
        H^{(1)}_{\frac{1}{2}+\beta(\frac{1}{2}-\alpha)}
        +  H^{(1)}_{\frac{1}{2}-\beta(\frac{1}{2}-\alpha)}
        - 1\Big)\Big]~.
\end{multlined}
\end{equation}

Since the sunset Feynman integral associated with the paired twist defects is free of the $1/\epsilon$ pole, the 1-loop correction to the trace of the stress-energy tensor vanishes:
\begin{equation}
    C_{T;\,1}^{\mathrm{paired}}=0~.
\end{equation}
We also compute the 1-loop correction to the axial current:
\begin{equation}
\mathtoolsset{multlined-width=0.9\displaywidth}
\begin{multlined}
    C_{J_{\mathrm a};\,1}^{\mathrm{paired}}
    =\frac{1}{2\pi\beta}\partial_\alpha\Tilde{\Sigma}\big|_{\uptheta=\frac{\pi}{2}}=\frac{e^2}{16\pi^4}\Big[
   \beta^2\Big(
       2\alpha^3 - 3\alpha^2 + \frac{3\alpha}{2} - \frac14\Big)
  \hfill\\
    + \beta(2\alpha-1)- \frac{2\alpha-1}{4} + \frac{\beta^2}{2}(2\alpha-1)
   \Big(H_{\frac12+\beta(\frac12-\alpha)}^{(1)}
       + H_{\frac12-\beta(\frac12-\alpha)}^{(1)}\Big)\\
       + \frac{\beta}{8}\Big(1-\beta^2(1-2\alpha)^2\Big)
   \Big(
       H_{\frac12-\beta(\frac12-\alpha)}^{(2)}
       - H_{\frac12+\beta(\frac12-\alpha)}^{(2)}
   \Big)\Big]~.
\end{multlined}
\end{equation}
Similarly, we find the 1-loop correction to the energy density:
\begin{equation}
\mathtoolsset{multlined-width=0.9\displaywidth}
\begin{multlined}
    C_{E;\, 1}^{\mathrm{paired}}
    =\frac{\beta^2}{6\pi}\partial_\beta\Tilde{\Sigma}\big|_{\uptheta=\frac{\pi}{2}}= \frac{e^2}{48\pi^4}\Big[
   3\beta^4\Big(
       \frac{\alpha^4}{2} - \alpha^3 + \frac{3\alpha^2}{4}
       - \frac{\alpha}{4} + \frac{5}{288}\Big)\\
       + 2\beta^3\Big(\alpha^2-\alpha+\frac{5}{12}\Big)
   - \frac{\beta^2}{4}\Big(\alpha^2-\alpha-\frac{7}{36}\Big)
   + \frac{19}{288}\\
     - \frac{\beta^2}{8}\Big(1-3\beta^2(1-2\alpha)^2\Big)
   \Big(
       H_{\frac12+\beta(\frac12-\alpha)}^{(1)}
       + H_{\frac12-\beta(\frac12-\alpha)}^{(1)}
   \Big)\\
   + \frac{\beta^3}{16}(2\alpha-1)\Big(1-\beta^2(1-2\alpha)^2\Big)
   \Big(H_{\frac12-\beta(\frac12-\alpha)}^{(2)}
       - H_{\frac12+\beta(\frac12-\alpha)}^{(2)}\Big)\Big]~.
\end{multlined}
\end{equation}

\section{Defect RG flows}
\label{sec_defect RG flow}

In this appendix, we compute the beta functions of the defect couplings and identify the fixed points of the twist defect RG flows. For the stable twist defects of Section~\ref{sec_QED stable twist defect}, the only nearly marginal defect coupling is $\upeta$. For the paired twist defects of Section~\ref{sec_QED paired twist defect}, the leading RG flows instead involve $\upeta$, $\uptheta$, and potentially $\upphi$. Below, we discuss these two cases separately.

\subsection{Stable twist defects}

For stable twist defects, the RG equation for the defect coupling $\upeta$ can be derived from the bulk 1-point function of the holonomy mode $\phi$ and its tadpole corrections. To leading order in $e^2$ and around $\upeta=0$, the $\phi$-field couples to the vector current of the spinor modes :
\begin{equation}
    \nabla^2  \langle \phi \rangle=e^2\sum_{r\in \mathbb{Z}+\frac{1}{2}}\Big(\langle \Bar{\psi}_{\mathrm{L}}^{(r)}\psi_{\mathrm{L}}^{(r)}\rangle_0-\langle \Bar{\psi}_{\mathrm{R}}^{(r)}\psi_{\mathrm{R}}^{(r)}\rangle_0\Big)+O(e^2 \upeta ,e^4)~.
\end{equation}
The leading term vanishes for the stable twist defects, as follows from \eqref{eq_AdS massive spinor prop R}. At finite $\upeta$, the spinor modes propagate in the holonomy background \eqref{eq_holonomy background}, which shifts their Dirac masses. We find
\begin{equation}
\label{eq_app_eom holonomy bg}
    \nabla^2  \langle \phi \rangle= e^2\sum_{n\in \mathbb{N}}\frac{\upeta^n}{n!}\partial_{\alpha}^n\sum_{r\in \mathbb{Z}+\frac{1}{2}}\Big(\langle \Bar{\psi}_{\mathrm{L}}^{(r)}\psi_{\mathrm{L}}^{(r)}\rangle_0-(-1)^n\langle \Bar{\psi}_{\mathrm{R}}^{(r)}\psi_{\mathrm{R}}^{(r)}\rangle_0\Big)+O(e^4)~.
\end{equation}
This expansion is valid as long as the spinor mode profiles remain normalizable in the shifted background. For $\beta=1$, normalizability on the DCFT branch \eqref{eq_stabel defect branch 1} requires
\begin{equation}
    |\upeta|<1-\alpha~.
\end{equation}
For $0\leq\alpha<\frac{1}{2}$, this range contains a full period $-\frac{1}{2}\leq\upeta\leq\frac{1}{2}$, so that continuously deforming $\upeta$ covers every holonomy $\exp(2\pi i \upeta )$. For $\frac{1}{2}\leq\alpha<1$, on the continuation of the same branch, this bound is saturated at $|\upeta|=1-\alpha$ within a period.

Assuming that the profile $\langle \phi\rangle$ is independent of the transverse coordinates, the equation of motion \eqref{eq_app_eom holonomy bg} gives a term logarithmic in $\rho$, which diverges toward the boundary of the hyperbolic space:
\begin{equation}
\label{eq_stable RG background}
    \langle \phi \rangle=2\pi \upeta- \frac{\pi e^2}{1+\epsilon}\,\ln{(\rho \upmu)}\sum_{n\in \mathbb{N}}\frac{\upeta^{2n+1}}{(2n+1)!}\partial_{\alpha}^{2n+1}C_{J_{\mathrm{a}};\,0}^{\mathrm{stable}}+O(e^4)~,
\end{equation}
where $\upmu$ is the renormalization scale, and $C_{J_{\mathrm{a}};\,0}^{\mathrm{stable}}$ is the dimensionally regularized 1-point function of the axial current defined in \eqref{eq_CJ def}. 

We obtain the beta function of $\upeta$ by requiring the profile $\langle\phi\rangle$ to be independent of the renormalization scale $\upmu$. We write
\begin{equation}
\label{eq_beta func def}
    \upbeta(\upeta)\equiv\frac{\partial \upeta}{\partial \ln{\upmu}}=\upbeta_0(\upeta)+\upbeta_1(\upeta)+O(\epsilon,e^4)~,
\end{equation}
where $\upbeta_0\sim e^0$ denotes the tree-level contribution and $\upbeta_1\sim e^2$ the 1-loop part.  At order $e^0$, differentiating \eqref{eq_stable RG background} with respect to $\ln\upmu$ gives
\begin{equation}
    \frac{\partial \langle\phi\rangle}{\partial \ln{\upmu}}=0~\Rightarrow ~ \upbeta_0(\upeta)=0~,
\end{equation}
and at order $e^2$, it gives
\begin{equation}
    \upbeta_1(\upeta)=\frac{e^2\,\upeta}{24\pi^2}\Big(3+\beta^2(1-12\alpha^2-4\upeta^2)\Big)~.
\end{equation}

\subsection{Paired twist defects}

We now turn to the RG equations of the defect couplings $\upeta$, $\uptheta$, and $\upphi$ for paired twist defects. Intriguingly, the defect couplings already run at tree level. To see this, consider the free field equations of motion in the holonomy background \eqref{eq_holonomy background}:
\begin{equation}
\label{eq_RG eom 1}
\begin{aligned}
    \big(\slashed{\nabla}_{H^3}
    -\beta(\tfrac12-\alpha-\upeta)\big)
    \psi_{\mathrm{L}}^{(\frac{1}{2})} &= 0~;\\
    \big(\slashed{\nabla}_{H^3}
    -\beta(\tfrac12-\alpha+\upeta)\big)
    \psi_{\mathrm{R}}^{(-\frac{1}{2})} &= 0~.
\end{aligned}
\end{equation}
We impose the mixed boundary condition for the spinor modes $\psi_{\mathrm{L}}^{(1/2)}$ and $\psi_{\mathrm{R}}^{(-1/2)}$ at the cutoff surface $\rho=1/\upmu$~:
\begin{equation}
\label{eq_RG eom 2}
\begin{aligned}
    (1+\upsigma^\rho)\Big(
        \cos\frac{\uptheta}{2}\,\psi_{\mathrm{R}}^{(-1/2)}
        -e^{-i\upphi}\sin\frac{\uptheta}{2}\,\psi_{\mathrm{L}}^{(1/2)}
    \Big) &= 0~,\\
    (1-\upsigma^\rho)\Big(
        \cos\frac{\uptheta}{2}\,\psi_{\mathrm{L}}^{(1/2)}
        +e^{i\upphi}\sin\frac{\uptheta}{2}\,\psi_{\mathrm{R}}^{(-1/2)}
    \Big)&= 0~.
\end{aligned}
\end{equation}
For $\upeta=0$, taking $\upmu\to\infty$ recovers the mixed conformal boundary condition of Section~\ref{app_sec massless spinor modes}, where $0\leq \uptheta\leq \pi$ and $\upphi \sim \upphi +2\pi$. With the $\upeta$-deformation, the leading behavior of the spinor modes  with $0<\uptheta <\pi$ near $\partial H^3$ becomes
\begin{equation}
\label{eq_2spinor modes}
    \psi_{\mathrm{L}}^{(\frac{1}{2})}\sim \rho^{1-\beta |\frac{1}{2}-\alpha -\upeta|}~,~~\psi_{\mathrm{R}}^{(-\frac{1}{2})}\sim \rho^{1-\beta |\frac{1}{2}-\alpha +\upeta|}~.
\end{equation}
For $\beta=1$, these spinor modes remain normalizable as long as
\begin{equation}
\label{eq_paired tree uni bound}
    |\upeta|<\min(\alpha,1-\alpha)~,
\end{equation}
which is the tree-level normalizability condition mentioned in Section~\ref{sec_chiral twist defects in QED}. Since the two spinor modes in \eqref{eq_2spinor modes} have different scaling behavior near $\partial H^3$, the mixing angle $\uptheta$ runs as we take $\upmu \to \infty$. Assuming that the spinor mode profiles are independent of the directions parallel to $\partial H^3$, we solve \eqref{eq_RG eom 1} with the boundary condition \eqref{eq_RG eom 2} and find
\begin{equation}
    (1+\upsigma^\rho)\psi_{\mathrm{R}}^{(-1/2)}(\rho)
    = e^{-i\upphi}(\rho\upmu)^{2\beta\upeta}
      \tan\frac{\uptheta}{2}\,
      (1+\upsigma^\rho)\psi_{\mathrm{L}}^{(1/2)}(\rho)~.
\end{equation}
The RG equation then follows from requiring the mixed boundary condition \eqref{eq_RG eom 2} to be independent of the cutoff scale $\upmu$: 
\begin{equation}
    \frac{\partial}{\partial \ln{\upmu}}\Big(e^{-i\upphi}\upmu^{2\beta\upeta}
      \tan\frac{\uptheta}{2}\Big)=0~.
\end{equation}
As in \eqref{eq_beta func def}, we denote the tree-level beta functions by $\upbeta_0(\upeta)$, $\upbeta_0(\upphi)$, and $\upbeta_0(\uptheta)$. Since the beta functions cannot depend explicitly on $\upmu$, we obtain
\begin{equation}
\label{eq_paired beta functions}
\upbeta_0(\upeta)=0~,~\upbeta_0(\upphi)=0~,~\mathrm{and}~\upbeta_0(\uptheta)=-2\beta \upeta \sin{\uptheta}~.
\end{equation}

The full beta functions receive loop corrections at $O(e^2)$. Since the non-invertible chiral symmetry of massless QED has no associated conserved current, it is not obvious that the parameter $\upphi$ remains marginal once these corrections are included. Nevertheless, we show that $\upphi$ does not run at one loop. From \eqref{eq_mixed coincident pt}, the phase of the chiral condensate reads
\begin{equation}
     \langle \Bar{\psi}^{(\frac{1}{2})}_{\mathrm{L}}\psi_{\mathrm{R}}^{(-\frac{1}{2})}\rangle_0\propto e^{-i \upphi}~,
\end{equation}
which continues to hold in the presence of the $\upeta$-deformation. In the 1-loop exchange diagram, the product of the three spinor propagators carries either a single factor of $e^{-i\upphi}$ or the product $e^{-i\upphi}e^{+i\upphi}e^{-i\upphi}$. After factoring out $e^{-i\upphi}$, the reality of the 1-loop integral follows from the combined $\mathcal{C}\mathcal{R}$ symmetry of \eqref{eq_charge conj symm} and \eqref{eq_spatial reflect symm} at $\upphi=0$, and so 
\begin{equation}
    \langle \Bar{\psi}^{(\frac{1}{2})}_{\mathrm{L}}\psi_{\mathrm{R}}^{(-\frac{1}{2})}\rangle_1\propto e^{-i \upphi}~.
\end{equation}
Therefore, the 1-loop corrections do not renormalize $\upphi$, and we obtain
    \begin{equation}
    \upbeta_1(\upphi)=0~.
\end{equation}
For the other two defect couplings, the tree-level results \eqref{eq_paired beta functions} imply that perturbative fixed points of the RG flows on the paired twist defects require either $\sin\uptheta\ll1$ or $|\upeta|\ll1$. We first consider $\sin\uptheta\ll1$, which corresponds to the vicinity of the poles of the defect conformal manifold $S^2$ in the free Dirac fermion theory. 

We take $\uptheta\ll1$; the case $\pi-\uptheta\ll1$ follows by charge conjugation $\mathcal{C}$. At $\uptheta=0$, the defect RG flow preserves the chirality of the spinor modes, i.e., it does not mix $\psi^{(1/2)}_{\mathrm{ L}}$ with $\psi^{(-1/2)}_{\mathrm{ R}}$. The beta function for the mixing parameter $\uptheta$ vanishes at the point $\uptheta=0$ and, for $\uptheta\ll 1$, 
\begin{equation}
    \upbeta_1(\uptheta)=O(\uptheta)~.
\end{equation}
Solving \eqref{eq_app_eom holonomy bg} for the paired twist defects, we find the profile of the holonomy mode
\begin{equation}
\mathtoolsset{multlined-width=0.9\displaywidth}
\begin{multlined}
\langle \phi \rangle=2\pi \upeta- \frac{\pi e^2}{1+\epsilon}\,\ln{(\rho \upmu)}\sum_{n\in \mathbb{N}}\frac{\upeta^{2n+1}}{(2n+1)!}\partial_{\alpha}^{2n+1}C_{J_{\mathrm{a}};\,0}^{\mathrm{paired}}\hfill\\
-\frac{e^2}{2+2\epsilon}\ln{(\rho \upmu)}\sum_{n \in \mathbb{N}}\frac{\upeta^{2n}}{(2n)!}\partial_\alpha^{2n}\Big(\langle \Bar{\psi}_{\mathrm{L}}^{(\frac{1}{2})}\psi_{\mathrm{L}}^{(\frac{1}{2})}\rangle_0-\langle \Bar{\psi}_{\mathrm{R}}^{(-\frac{1}{2})}\psi_{\mathrm{R}}^{(-\frac{1}{2})}\rangle_0\Big)+O(e^2\uptheta^2,\,e^4)~,
\end{multlined}
\end{equation}
where the dimensionally regularized 1-point functions are evaluated at $\uptheta=0$. Corrections to the holonomy profile at higher orders in $\uptheta$ come from insertions of the mixing operator \eqref{eq_marginal 1} in the background \eqref{eq_holonomy background}. The term with a single mixing insertion vanishes, so the first correction is $O(\uptheta^2)$. Requiring $\langle\phi\rangle$ to be independent of the renormalization scale $\upmu$, we obtain
\begin{equation}
     \upbeta_1(\upeta)=\frac{e^2}{24\pi^2}(\upeta+\frac{1}{2})\Big[3+\beta^2\big(
               1-12(\alpha-\frac{1}{2})^2
                -4(\upeta+\frac{1}{2})^2\big)\Big]+O(\uptheta^2)~.
\end{equation}

Next, we consider $|\upeta|\ll 1$. The corresponding profile of the holonomy mode is
\begin{equation}
\langle \phi \rangle=2\pi \upeta-\frac{e^2}{2+2\epsilon}\ln{(\rho \upmu)}\Big(\langle \Bar{\psi}_{\mathrm{L}}^{(\frac{1}{2})}\psi_{\mathrm{L}}^{(\frac{1}{2})}\rangle_0-\langle \Bar{\psi}_{\mathrm{R}}^{(-\frac{1}{2})}\psi_{\mathrm{R}}^{(-\frac{1}{2})}\rangle_0\Big)+O(e^2\upeta,\,e^4)~,
\end{equation}
where the dimensionally regularized 1-point functions are now evaluated at arbitrary $0\leq \uptheta \leq \pi$. The 1-loop beta function for $\upeta$ in this regime reads
\begin{equation}
    \upbeta_1(\upeta)=\frac{e^2}{16\pi^2}
       \Big(1-\beta^2(1-2\alpha)^2\Big)\cos\uptheta+O(\upeta)~.
\end{equation}

To determine the beta function of the defect coupling $\uptheta$, we differentiate $\Sigma_{\mathrm{LR}}$ in \eqref{eq_RG mix loop} with respect to $\uptheta$. This inserts the boundary operator $\hat {\mathcal O}_{\uptheta}$ into the loop integral. In $\Sigma_{\mathrm{LR}}$, we have kept one interaction vertex fixed at $X_1$ and integrated the other one over the hyperbolic space $H^{3+2\epsilon}$. Denoting by $K(X)$ the correlation function between the bulk vertex at $X=(\rho,z,\bar{z},x_i)$ and the boundary insertion at $\Tilde{X}=(0,0,0,0)$, we can write the loop integral as
\begin{equation}
    \partial_{\uptheta}\Sigma_{\mathrm{LR}}=-\frac{1}{4}\int d^{2\epsilon}x\, dz d\bar{z}\, K(X)~.
\end{equation}
Here, the functional form of $K(X)$ is fixed by the isometry of $H^{3+2\epsilon}$, with its overall normalization determined by $\partial_{\uptheta}\Sigma_{\mathrm{LR}}$. We find
\begin{equation}
    K(X)=-\frac{4\Gamma(2+2\epsilon)}
            {\pi^{1+\epsilon}\Gamma(1+\epsilon)}
      \,\partial_{\uptheta}\Sigma_{\mathrm{LR}}
      \left(\frac{\rho}{\rho^2+|z|^2+x_i^2}\right)^{2+2\epsilon}~.
\end{equation}
We now take the interaction vertex near the boundary $\partial H^{3+2\epsilon}$, where the bulk-to-boundary OPE gives
\begin{equation}
\label{eq_RG OPE}
    K(X)=-\frac{4\Gamma(2+2\epsilon)\partial_{\uptheta}\Sigma_{\mathrm{LR}}}
            {\pi^{1+\epsilon}\Gamma(1+\epsilon)R_{\rm Z}^{2}}
      \rho^{2+2\epsilon}\langle \hat {\mathcal O}_{\uptheta}(z,\bar{z},x_i)
                   \hat {\mathcal O}_{\uptheta}(0,0,0) \rangle_0 +O(\rho^{3+2\epsilon})~,
\end{equation}
where $R_{\mathrm{Z}}$ denotes the norm of the operator $\hat{\mathcal{O}}_{\uptheta}$ and is given by \eqref{eq_RZ}. As we change the boundary cutoff from $\upmu$ to $\upmu+\delta \upmu$, the boundary RG flow is generated by integrating the interaction vertices over the shell $(\upmu+\delta \upmu)^{-1}\leq \rho\leq \upmu^{-1}$. By \eqref{eq_RG OPE}, this integration produces the boundary deformation
\begin{equation}
    \delta \uptheta  \int d^{2\epsilon}x\, dz d\bar{z}\, \hat{\mathcal{O}}_{\uptheta}=\int_{\mathrm{shell}}\frac{d\rho\, dzd\bar{z}\, d^{2\epsilon}x}{\rho^{3+2\epsilon}}\Big(-\frac{4\Gamma(2+2\epsilon)\partial_{\uptheta}\Sigma_{\mathrm{LR}}}
            {\pi^{1+\epsilon}\Gamma(1+\epsilon)R_{\rm Z}^{2}}
      \rho^{2+2\epsilon}\hat{\mathcal{O}}_{\uptheta}\Big)~.
\end{equation}
We thus obtain the 1-loop beta function in the Wilsonian RG picture:
\begin{equation}
    \left. \upbeta_1(\uptheta)\right|_{\upeta=0}=\lim_{\epsilon\to 0}\frac{\delta\uptheta}{\delta \ln{\upmu}}=-4\lim_{\epsilon\to 0}\Big(\frac{\Gamma(2+2\epsilon)\partial_{\uptheta}\Sigma_{\mathrm{LR}}}
            {\pi^{1+\epsilon}\Gamma(1+\epsilon)R_{\rm Z}^{2}}\Big)~.
\end{equation}
Explicitly, we find
\begin{equation}
    \upbeta_1(\uptheta)=-\frac{e^2\beta}{8\pi^2}
       \Big(H^{(1)}_{\frac{1}{2}+\beta(\frac{1}{2}-\alpha)}+H^{(1)}_{\frac{1}{2}-\beta(\frac{1}{2}-\alpha)}-1\Big)\sin(2\uptheta)+O(\upeta)~.
\end{equation}

\bibliography{ref}
\bibliographystyle{JHEP.bst}

\end{document}